\documentclass[pdflatex,sn-mathphys-num]{sn-jnl}

\usepackage{graphicx}%
\usepackage{multirow}%
\usepackage{amsmath,amssymb,amsfonts}%
\usepackage{amsthm}%
\usepackage{mathrsfs}%
\usepackage[title]{appendix}%
\usepackage{xcolor}%
\usepackage{textcomp}%
\usepackage{manyfoot}%
\usepackage{booktabs}%
\usepackage{algorithm}%
\usepackage{algorithmicx}%
\usepackage{algpseudocode}%
\usepackage{listings}%

\usepackage{makecell}

\theoremstyle{thmstyleone}

\theoremstyle{thmstyletwo}

\theoremstyle{thmstylethree}

\begin{document}

\title[Structure-revealing sample-assisted curve recovery]{Structure-revealing sample-assisted curve recovery}

\author*[1]{\fnm{Veronika} \sur{Šmajserová}}
\email{veronika.smajserova@upol.cz}

\author[1]{\fnm{Jitka} \sur{Machalová}}
\email{jitka.machalova@upol.cz}

\author[2]{\fnm{Alessandra} \sur{Menafoglio}}
\email{alessandra.menafoglio@polimi.it}

\author[3]{\fnm{David} \sur{Kraus}}
\email{david.kraus@mail.muni.cz}

\affil[1]{
    \orgdiv{Department of Mathematical Analysis and 
    Applications of Mathematics},
    \orgname{Palacký University Olomouc},
    \orgaddress{
        \city{Olomouc},
        \country{Czech Republic}
    }
}

\affil[2]{
    \orgdiv{Department of Mathematics},
    \orgname{Politecnico di Milano},
    \orgaddress{
        \city{Milan},
        \country{Italy}
    }
}

\affil[3]{
    \orgdiv{Department of Mathematics and Statistics},
    \orgname{Masaryk University},
    \orgaddress{
        \city{Brno},
        \country{Czech Republic}
    }
}

\abstract{
Partially observed functional data frequently arise in applications where smooth trajectories contain substantial missing regions due to sensor failures, irregular sampling, or invalid recording periods. Recovering these regions while preserving a smooth and interpretable functional representation remains challenging.

We propose a two-stage sample-assisted reconstruction framework combining ridge reconstruction with spline-based smoothing. Missing regions are first predicted by ridge reconstruction using the mean and covariance structure estimated from the whole functional sample. Completed trajectories are then represented by weighted spline models incorporating reconstruction uncertainty through trajectory-specific reliability weights. The framework includes standard, periodic, and trend-seasonality mixed-effects smooth models and allows non-negativity constraints. We also investigate common spline basis construction and compare equally spaced and quantile-based knots.

The methodology is evaluated in a simulation study involving four functional structures under equidistant and non-equidistant observation grids. Variants incorporating preliminary ridge reconstruction attain the lowest median reconstruction error in seven of eight dataset-by-grid comparisons, with the largest improvements when missing regions contain structure that is difficult to infer from the observed part of an individual trajectory alone. Quantile-based knot placement provides no systematic advantage over equally spaced knots.

The method is further illustrated on accelerometry data with naturally occurring missing segments. Non-negative periodic mixed-effects smoothing provides the lowest and most stable reconstruction errors, while the additional improvement obtained from preliminary ridge reconstruction is small. Overall, combining sample-level information with structure-adapted spline smoothing and reconstruction uncertainty can improve the recovery of partially observed functional trajectories.
}


\maketitle

%%%%%%%%%%%%%%%%%%%%%%%%%%%%%%%%%%%%%%%%%%%%%%%%%%%%%%%%%%%%%%%

\section{Introduction}

%%%%%%%%%%%%%%%%%%%%%%%%%%%%%%%%%%%%%%%%%%%%%%%%%%%%%%%%%%%%%%%

Functional data analysis provides a natural framework for observations that can be viewed as realizations of random functions defined on a continuous domain, such as time or space \cite{Ramsay2005, Kokoszka17}. This perspective is particularly relevant in biomedical monitoring, environmental studies, wearable sensing, and longitudinal behavioral research, where individual records are often represented as smooth trajectories evolving over time or space.

In practice, however, functional trajectories are often available only on subsets of their domain. This situation arises both in sparse or irregular sampling settings \cite{Yao2005} and in incomplete functional samples, where entire segments of individual curves may be unobserved \cite{Kraus2015, Kneip2020}. Such gaps may result from sensor failures, temporary device removal, or periods that have to be discarded as invalid. Unlike isolated missing measurements, they often occur as contiguous blocks and may cover substantial parts of the domain.

Covariance-based reconstruction methods can exploit information from the whole functional sample to predict the unobserved segments of partially observed curves. In particular, ridge reconstruction provides a flexible framework for completing incomplete functional observations by borrowing information from the estimated mean and covariance structure of the sample \cite{Kraus2015}. 
\cite{OfnerHoermann2025} propose a related reconstruction approach based on approximate factor models, which can also incorporate covariate information. Their method reconstructs missing functional fragments from discrete, noisy measurements while separating the underlying signal from measurement noise, without requiring preliminary smoothing.

While these approaches exploit sample-level information to recover missing functional segments, neither explicitly targets a structure-adapted spline representation of the reconstructed trajectories that accounts for features such as periodicity or trend--seasonality.

Spline-based smoothing methods provide a complementary perspective. Penalized splines, originally introduced by Eilers and Marx \cite{Eilers1996} and later developed into a broad practical smoothing framework \cite{Eilers2021}, are widely used in functional data analysis because they combine flexibility, computational efficiency, and interpretable smooth representations. Closely related mixed-effects formulations of spline smoothing provide an alternative framework in which the amount of smoothing can be estimated through variance components  \cite{Ruppert2003, Gu2013}. Extensions allowing prediction or smoothing in the presence of missing values have also been developed within penalized regression and P-spline frameworks \cite{Carballo2021}. Reconstruction and smoothing, however, are typically treated as separate tasks. A curve completed by a covariance-based reconstruction method is not automatically accompanied by a smooth, structure-adapted functional representation, and the uncertainty associated with the reconstructed parts is not automatically reflected in the subsequent smoothing procedure.

In this work, we propose a two-stage reconstruction and smoothing framework for partially observed functional data. First, missing functional segments are predicted by ridge reconstruction, which exploits the mean and covariance structure estimated from the whole functional sample \cite{Kraus2015}. The resulting completed trajectories are then represented using weighted spline-based smooth models. The weights are constructed from the estimated reconstruction uncertainty, so that less reliable reconstructed regions have reduced influence during the smoothing step, following the principles of weighted functional data analysis \cite{Bortolotti2024}.

The framework includes several structure-adapted spline formulations. Besides standard P-spline and mixed-effects smooth models, we consider extensions designed to account for cyclic or seasonal structure, including a trend--seasonality decomposition based on modulated spline components \cite{Eilers2008}. We also investigate the construction of a common spline basis shared across the whole functional sample. In particular, we consider both standard equally spaced knot sequences for uniformly observed data and non-equidistant knot constructions for non-uniform observation grids.

The methodology is motivated in particular by accelerometry data, where daily activity profiles may exhibit repeated cyclic patterns and alternating periods of low and high activity, while missing observations may occur in contiguous segments due to device removal or invalid recording periods. When such segments are sufficiently long, reconstruction based solely on the observed portion of an individual trajectory may become unreliable, motivating the use of information shared across trajectories. In the ACC dataset considered in this study, approximately 70\% of the trajectories contain missing observations, although the overall proportion of missing values is relatively low and only a smaller subset of trajectories exhibits more extensive missing regions. Nevertheless, the proposed framework is not restricted to this application and can be applied more generally to partially observed functional data. 

The paper is organized as follows. Section~\ref{sec:background} summarizes the methodological background, and Section~\ref{sec:methodology} introduces the proposed framework. The simulation study is presented in Section~\ref{sec:simulation}, while Section~\ref{sec:real_data_application} illustrates the methodology on real accelerometry data. Sections~\ref{sec:discussion} and~\ref{sec:conclusion} provide the discussion and concluding remarks.

%%%%%%%%%%%%%%%%%%%%%%%%%%%%%%%%%%%%%%%%%%%%%%%%%%%%%%%%%%%%%%%

\section{Methodological background}
\label{sec:background}

%%%%%%%%%%%%%%%%%%%%%%%%%%%%%%%%%%%%%%%%%%%%%%%%%%%%%%%%%%%%%%%

This section recalls the methodological tools used in the subsequent development. We begin with spline-based smoothing and mixed-effects smooth models for estimating individual trajectories observed at discrete points, followed by a review of ridge reconstruction for partially observed functional data. The former provides a flexible framework for smooth curve representation and prediction, while the latter uses the covariance structure of a functional sample to reconstruct unobserved parts of incomplete trajectories.

%%%%%%%%%%%%%%%%%%%%%%%%%%%%%%%%%%%%%%%%%%%%%%%%%%%%%%%%%%%%%%%

\subsection{Spline-based smoothing and mixed-effects smooth models}
\label{sec:pspline_model}

%%%%%%%%%%%%%%%%%%%%%%%%%%%%%%%%%%%%%%%%%%%%%%%%%%%%%%%%%%%%%%%

We consider spline-based smoothing for a single trajectory observed at discrete points. Let $\mathcal{T}\subset\mathbb{R}$ be a compact domain, typically representing time, and let $t_1,\dots,t_n\in\mathcal{T}$ denote the observation points. The corresponding observed values are denoted by $y_1,\dots,y_n$. We consider the model 
$$
y_i = f(t_i) + \varepsilon_i, \qquad i=1,\dots,n,
$$
where $f:\mathcal{T}\to\mathbb{R}$ is an unknown smooth function and $\varepsilon_i$ are independent random errors.

A common approach to estimating $f$ is based on penalized splines \cite{Eilers1996, Eilers2021}. Let $\mathcal{T}=[a,b]$ and consider a knot sequence
\[
\Delta\lambda:\quad a=\lambda_0 < \lambda_1 < \cdots < \lambda_g < \lambda_{g+1}=b,
\]
where $\lambda_1,\dots,\lambda_g$ are the inner knots. For splines of degree $k\geq 0$ with given knots $\Delta\lambda$, the corresponding spline space has dimension $q=g+k+1$. Let $B_1,\dots,B_q$ denote the associated B-spline basis of degree $k$. The function $f$ is approximated by a spline written as a linear combination of B-spline basis functions,
\[
f(t) \approx \sum_{j=1}^q b_j B_j(t).
\]
The knot sequence determines the local support and placement of the basis functions. In matrix form, evaluated at the observation points, the spline approximation can be written as
\[
\mathbf{f} \approx \mathbf{C}_{k+1}(\mathbf{t})\mathbf{b},
\]
where $\mathbf{f} =(f(t_1),\dots,f(t_n))^\top$, $\mathbf{t}=(t_1, \dots,t_n)^\top$, $\mathbf{C}_{k+1}(\mathbf{t}) = (B_i(t_j))_{j=1,i=1}^{n,q}$ is the B-spline design matrix evaluated at the observation points, and $\mathbf{b}=(b_1,\dots,b_q)^\top$ is the vector of spline coefficients.

In the P-spline framework, the flexibility of the B-spline representation is controlled by imposing a penalty on the spline coefficients. The estimator is obtained by minimizing the penalized least-squares criterion
\begin{equation}
\label{eq:pspline}
\delta(\mathbf{b})
=
\bigl(\mathbf{y}-\mathbf{C}_{k+1}(\mathbf{t})\mathbf{b}\bigr)^\top
\bigl(\mathbf{y}-\mathbf{C}_{k+1}(\mathbf{t})\mathbf{b}\bigr)
+
\rho\, \mathbf{b}^\top \mathbf{P}\mathbf{b},
\end{equation}
where $\mathbf{y}=(y_1,\dots,y_n)^\top$, $\mathbf{P}=\mathbf{D}_d^\top \mathbf{D}_d$, and $\mathbf{D}_d$ denotes the $d$th-order finite-difference operator. Thus, $\mathbf{D}_d\mathbf{b}$ represents the vector of $d$th-order differences of the spline coefficient vector $\mathbf{b}$, and $\rho>0$ controls the trade-off between fidelity to the data and the smoothness of the fitted curve. The minimizer of~\eqref{eq:pspline} is given by
\[
\widehat{\mathbf b} = \left( \mathbf{C}_{k+1}(\mathbf t)^\top \mathbf{C}_{k+1}(\mathbf t) +\rho \mathbf{P} \right)^{-1} \mathbf{C}_{k+1}(\mathbf t)^\top \mathbf y,
\]
provided that the matrix $\mathbf{C}_{k+1}(\mathbf t)^\top \mathbf{C}_{k+1}(\mathbf t)+\rho \mathbf{P}$ is nonsingular.

The penalty matrix $\mathbf{P}=\mathbf{D}_d^\top \mathbf{D}_d$ corresponds to the standard P-spline formulation and is naturally associated with B-spline bases constructed on equally spaced knot sequences. For non-uniform knot sequences, ordinary finite differences of the spline coefficients do not account for the unequal spacing of the knots. In this case, we replace the standard difference operator by the generalized difference operator proposed by Li and Cao \cite{LiCao2022}, which adjusts successive coefficient differences according to the local knot spacing. The corresponding penalty matrix is $\mathbf P = \left(\mathbf D_d^{\mathrm{gen}}\right)^\top \mathbf D_d^{\mathrm{gen}}$. Accordingly, throughout this work, $\mathbf P$ denotes either the standard difference penalty or its generalized counterpart, depending on whether an equally spaced or a non-uniform knot sequence is used.

Prediction at unobserved or new locations can be incorporated by extending the working grid, following the general prediction framework for penalized regression described in \cite{Carballo2021}. Let $\mathbf{t}^{+}$ denote an augmented grid containing both the observed locations and the locations to be predicted, and let $\mathbf{y}^{+}$ denote the corresponding augmented response vector. At prediction locations, the entries of $\mathbf{y}^+$ are treated as formally missing values. The spline model on the augmented grid can be written as
\[
\mathbf{y}^+ = \mathbf{C}_{k+1}^+(\mathbf{t}^+)\mathbf{b} + \boldsymbol{\varepsilon}^+,
\]
where $\mathbf{C}_{k+1}^+(\mathbf{t}^+)$ is the B-spline design matrix evaluated at the augmented grid.

The coefficients are estimated by minimizing the weighted penalized least-squares criterion
\begin{equation}
\label{eq:weighted_pspline}
\delta_+(\mathbf{b})
=
\bigl(\mathbf{y}^+ - \mathbf{C}_{k+1}^+(\mathbf{t}^+)\mathbf{b}\bigr)^\top
\mathbf{W}^+
\bigl(\mathbf{y}^+ - \mathbf{C}_{k+1}^+(\mathbf{t}^+)\mathbf{b}\bigr)
+
\rho\, \mathbf{b}^\top \mathbf{P}\mathbf{b}.
\end{equation}
Here $\mathbf{W}^+$ is a diagonal weight matrix associated with the augmented grid $\mathbf{t}^+$ that controls the contribution of individual grid points. Observed values typically receive weight $1$, while prediction locations or missing values receive weight $0$, so that the corresponding entries of $\mathbf{y}^+$ do not affect the estimation criterion. More generally, the binary weighting scheme can be extended by assigning weights between 0 and 1 to values with lower reliability. This idea is used in Section~\ref{subsec:ridge-assisted} to incorporate the uncertainty of ridge-reconstructed values into the subsequent smoothing step. This formulation allows smoothing and prediction to be handled within a single penalized spline model. The corresponding minimizer is
\[
\widehat{\mathbf b}^{+} = \left( \mathbf{C}_{k+1}^{+}(\mathbf t^{+})^\top \mathbf{W}^+ \mathbf{C}_{k+1}^{+}(\mathbf t^{+}) +\rho \mathbf{P} \right)^{-1} \mathbf{C}_{k+1}^{+}(\mathbf t^{+})^\top \mathbf{W}^+\mathbf y^{+},
\]
provided that the matrix in parentheses is nonsingular.

Penalized spline models can also be represented in a linear mixed-model form after a suitable decomposition of the spline basis \cite{Ruppert2003, Gu2013}, leading to the mixed-effects smooth model (MESM) formulation. In this representation, the spline coefficient vector is reparameterized so that the unpenalized part of the spline basis is treated as fixed effects, while the penalized part is represented through random effects. The model can then be written in the mixed-model form
\[
\mathbf{y} =
\mathbf{X}\boldsymbol{\beta} + \mathbf{Z}\boldsymbol{\alpha}
+ \boldsymbol{\varepsilon},
\]
where $\mathbf{X}\boldsymbol{\beta}$ represents the fixed-effects component and $\mathbf{Z}\boldsymbol{\alpha}$ represents the penalized spline component. The random effects and errors are assumed to satisfy
\[
\boldsymbol{\alpha} \sim N(\mathbf{0},\sigma_\alpha^2 \mathbf{G}),
\qquad
\boldsymbol{\varepsilon} \sim N(\mathbf{0},\sigma_\varepsilon^2 \mathbf{I}_n),
\]
with independence between $\boldsymbol{\alpha}$ and $\boldsymbol{\varepsilon}$. Here, $\mathbf{G}$ denotes the covariance structure matrix of the random effects, and $\mathbf{I}_n$ is the $n\times n$ identity matrix. Under the corresponding mixed-model reparametrization, the smoothing parameter is related to the variance components by
\[
\rho = \frac{\sigma_\varepsilon^2}{\sigma_\alpha^2}.
\]
This connection allows the amount of smoothing to be estimated through variance component estimation, for example, by restricted maximum likelihood (REML), rather than by an external selection procedure such as cross-validation.

The same representation can be evaluated on the augmented grid introduced above. If $\mathbf{X}^+$ and $\mathbf{Z}^+$ denote the fixed and random effect design matrices evaluated at $\mathbf{t}^+$, the corresponding augmented model can be written as
\[
\mathbf{y}^+
=
\mathbf{X}^+\boldsymbol{\beta}
+
\mathbf{Z}^+\boldsymbol{\alpha}
+
\boldsymbol{\varepsilon}^+ .
\]
Prediction locations can be incorporated through the corresponding weighting scheme, so that missing values do not contribute to the estimation criterion. In this sense, mixed-effects smooth models provide a convenient framework for smoothing and prediction of individual trajectories observed at discrete, possibly incomplete, sets of points \cite{Carballo2021}.

%%%%%%%%%%%%%%%%%%%%%%%%%%%%%%%%%%%%%%%%%%%%%%%%%%%%%%%%%%%%%%%

\subsection{Ridge Reconstruction for Partially Observed Functional Data}
\label{sec:ridge_reconstruction}

%%%%%%%%%%%%%%%%%%%%%%%%%%%%%%%%%%%%%%%%%%%%%%%%%%%%%%%%%%%%%%%

Ridge reconstruction provides a covariance-based approach for predicting the unobserved parts of partially observed functional data. We recall here the formulation introduced by \cite{Kraus2015}, which is used in the reconstruction stage of the proposed methodology.

Let $X$ be a square-integrable random function defined on a compact domain $\mathcal{T}$, with mean function $\mu(t) = \mathbb{E}[X(t)]$ and covariance function $r(s,t) = \mathrm{Cov}(X(s),X(t)).$

Suppose that $X_1,\ldots,X_N$ are independent realizations of $X$. For the $i$th trajectory, let $ O_i\subset\mathcal{T}$ denote the observed subdomain and $ M_i=\mathcal{T}\setminus O_i$ the unobserved part. The corresponding observed and missing parts of the trajectory are denoted by $X_{i O_i}$ and $X_{i M_i}$, respectively. Assume that $O_i$ and $X_i$ are independent.

The goal is to reconstruct $X_{iM_i}$ using the observed part $X_{iO_i}$ together with the mean and covariance structure of the functional sample. Since the same prediction principle is applied to each trajectory, we suppress the index $i$ and consider a generic decomposition $\mathcal{T}=O\cup M$. 

For this generic decomposition, the optimal predictor of $X_{ M}$ in the mean squared error sense is the conditional expectation $\mathbb{E}(X_{ M}\mid X_{ O})$. Since this conditional expectation is generally a nonlinear operator, following \cite{Kraus2015}, we consider its best linear approximation.

Writing $\mu_{ O}$ and $\mu_{ M}$ for the restrictions of the mean function to $O$ and $ M$, respectively, the best linear reconstruction is given by the operator $A:L^2( O)\to L^2( M)$ obtained by solving the minimization
\[
\min_{A} \mathbb{E}\left\| \bigl(X_{ M}-\mu_{ M}\bigr) - A\bigl(X_{ O}-\mu_{ O}\bigr) \right\|^2
\]
over a~suitable class of linear operators. When attention is restricted to Hilbert--Schmidt (integral) operators, the first-order optimality condition yields the normal equation $AR_{OO} = R_{MO}$, where $R_{OO}$ denotes the covariance operator of $X_O$ and $R_{MO}$ denotes the cross-covariance operator between $X_M$ and $X_O$. The solution is $R_{MO}R_{OO}^{-1}$, provided that it has a~finite Hilbert--Schmidt norm. Since the inversion of $R_{OO}$ is typically ill-posed, ridge regularization is introduced by replacing $R_{OO}^{-1}$ with $(R_{OO}+\lambda I_O)^{-1}$, where $\lambda>0$ and $I_O$ denote the identity operator on $L^2(O)$. The regularized operator is, therefore,
$$
A^{(\lambda)} = R_{MO}(R_{OO}+\lambda I_O)^{-1}.
$$
The corresponding ridge reconstruction of the missing part is
\[
\widetilde X_M^{(\lambda)} = \mu_M + A^{(\lambda)} \bigl(X_O-\mu_O\bigr).
\]
Returning to the \(i\)-th trajectory, the generic formulation is applied with \(O=O_i\), \(M=M_i\), \(X_O=X_{iO_i}\), and \(X_M=X_{iM_i}\). In practice, the mean function and covariance operators are unknown and are replaced by empirical estimates obtained from the functional sample. Let \(\widehat{\mu}\) denote the estimated mean function, and let \(\widehat R_{O_iO_i}\) and \(\widehat R_{M_iO_i}\) denote the estimated covariance and cross-covariance operators restricted to the corresponding subdomains. The ridge reconstruction of the missing part of the \(i\)-th trajectory is then given by
$$
\widehat X_{iM_i}^{(\lambda)} = \widehat\mu_{M_i} + \widehat R_{M_iO_i} \left(\widehat R_{O_iO_i} + \lambda I_{O_i} \right)^{-1} (X_{iO_i} - \widehat\mu_{O_i}).
$$
The regularization parameter $\lambda$ controls the trade-off between stability and regularization bias: larger values improve stability, whereas smaller values yield a closer approximation to the unregularized best linear predictor. In practice, the regularization parameter is selected by generalized cross-validation (GCV). For each missingness pattern, candidate values are evaluated on a logarithmically spaced grid, with the reconstruction error assessed using the completely observed trajectories. The value minimizing the generalized cross-validation criterion is then used to reconstruct the corresponding missing part. For a sample of size $N$, let the regularization parameter be denoted by $\lambda_N$. Under the condition that the best linear reconstruction operator is Hilbert--Schmidt, it was shown in \cite{Kraus2015} that the ridge reconstruction is consistent for the best linear predictor when $\lambda_N \to 0$ at a~suitable rate as $N \to \infty$. It was later found by \cite{Kneip2020} that the optimal linear reconstruction is not necessarily a~Hilbert--Schmidt (or even bounded) operator and the reconstruction error should be minimized over a~larger class of reconstruction operators whose output has finite variance. In \cite{KrausStefanucci2020} the asymptotic optimality of the ridge reconstruction method was established under these general non-restrictive assumptions.

An important feature of the ridge reconstruction framework is that it also provides information about the uncertainty of the reconstructed regions. In the proposed methodology, this information is used to construct reliability weights for the subsequent weighted smoothing step.

%%%%%%%%%%%%%%%%%%%%%%%%%%%%%%%%%%%%%%%%%%%%%%%%%%%%%%%%%%%%%%%

\section{Proposed methodology}
\label{sec:methodology}

%%%%%%%%%%%%%%%%%%%%%%%%%%%%%%%%%%%%%%%%%%%%%%%%%%%%%%%%%%%%%%%

This section introduces the proposed two-stage framework for recovering partially observed functional trajectories. In the first stage, ridge reconstruction is used to predict the unobserved parts of each trajectory by exploiting the mean and covariance structure estimated from the whole functional sample. In the second stage, the completed trajectories are smoothed using weighted spline-based models.

The weights reflect the reconstruction uncertainty, allowing the smoothing procedure to distinguish between directly observed and reconstructed parts of the trajectory and to reduce the influence of less reliable reconstructions. In this way, the final representation combines information from the whole functional sample, used in the ridge reconstruction step, with the flexibility of spline-based models capable of representing smooth trends, cyclic behavior, and trend--seasonality patterns.

The proposed procedure is described in four parts. First, ridge-assisted reconstruction and reliability weighting are introduced. Second, the weighted spline-based smoothing models are specified. Third, the construction of a common spline basis is discussed. Finally, non-negativity constraints are introduced for applications in which the final smooth trajectories are required to remain nonnegative.

%%%%%%%%%%%%%%%%%%%%%%%%%%%%%%%%%%%%%%%%%%%%%%%%%%%%%%%%%%%%%%%

\subsection{Ridge-assisted reconstruction and reliability weighting}
\label{subsec:ridge-assisted}

%%%%%%%%%%%%%%%%%%%%%%%%%%%%%%%%%%%%%%%%%%%%%%%%%%%%%%%%%%%%%%%

Using the notation introduced in Section~\ref{sec:ridge_reconstruction}, let $O_i\subset\mathcal{T}$ and $ M_i=\mathcal{T}\setminus O_i$ denote the observed and missing subdomains of the $i$th trajectory. 

In the first stage of the proposed framework, the missing part $X_{i M_i}$ is reconstructed from the observed part $X_{i O_i}$ using the ridge reconstruction approach summarized in Section~\ref{sec:ridge_reconstruction}. Based on mean and covariance structure estimated from the whole functional sample, the reconstruction is given by
\[
\widehat X^{(\lambda)}_{i M_i} = \widehat\mu_{ M_i} + \widehat R_{ M_i O_i} \left( \widehat R_{ O_i O_i} + \lambda I_{ O_i} \right)^{-1} \left( X_{i O_i} - \widehat\mu_{ O_i} \right),
\]
where $\lambda>0$ denotes the regularization parameter.

The completed trajectory on the whole domain $\mathcal{T}$ is then defined as
\[
\widetilde X_i(t) = \begin{cases} 
X_i(t), & t\in O_i,\\[2mm]
\widehat X^{(\lambda)}_{i M_i}(t), & t\in M_i.
\end{cases}
\]
Thus, the observed part of the trajectory is retained unchanged, while the missing part is replaced by its ridge reconstruction.

The reconstructed values are predictions rather than direct observations and their reliability may vary over the missing domain. To propagate this information into the subsequent smoothing stage, we extend the binary weighting scheme introduced in Section~\ref{sec:pspline_model} and define a trajectory-specific functional reliability weight. Following \cite{Bortolotti2024,Bortolotti2023supplement}, the weight function for the $i$th trajectory is defined as
\[
w_i(t) = \begin{cases} 
1, & t\in O_i,\\[2mm]
1-\sqrt{\dfrac{v_i(t)}{c(t)}}, & t\in M_i,
\end{cases}
\]
where $v_i(t)$ denotes the pointwise variance of the reconstruction error for the $i$th trajectory and $c(t)$ denotes the pointwise variance of the underlying functional process. The ratio
\[
\frac{v_i(t)}{c(t)}
\]
quantifies the reconstruction uncertainty relative to the intrinsic variability of the functional process at location $t$. Under the underlying conditional-variance formulation, $0\le v_i(t)\le c(t)$, so that $w_i(t)\in[0,1]$. Consequently, regions with greater reconstruction uncertainty receive smaller weights, whereas directly observed values retain full weight.

For a common evaluation grid $\mathbf{t}=(t_1,\ldots,t_m)^\top$, the weights are collected in the diagonal matrix
\[
\mathbf{W}_i=\operatorname{diag}\bigl(w_i(t_1),\ldots,w_i(t_m)\bigr).
\]
The pair consisting of the completed trajectory $\widetilde X_i$ and the corresponding weight matrix $\mathbf{W}_i$ forms the input to the weighted spline-based smoothing stage described in the following section.

The ridge reconstruction method presented above follows the formulation of \cite{Kraus2015} with observed data being exact function values $X_i(t)$, $t\in O_i$. Practically, it is often the case that noisy observations $X_i(t_k)+\varepsilon_{ik}$ are available at discrete arguments $t_k\in O_i$. The ridge reconstruction method can be applied in the same way. It returns the best linear predictions of the missing noisy function values exploiting their correlation with the observed noisy function values. See also \cite{OfnerHoermann2025} for a~related factor (principal component) method. The completed discretized trajectory then collects the observed and reconstructed noisy function values, and the weight vector  reflects their reliability.

%%%%%%%%%%%%%%%%%%%%%%%%%%%%%%%%%%%%%%%%%%%%%%%%%%%%%%%%%%%%%%%

\subsection{Spline-based smoothing models}

%%%%%%%%%%%%%%%%%%%%%%%%%%%%%%%%%%%%%%%%%%%%%%%%%%%%%%%%%%%%%%%

After the reconstruction step, we obtain complete trajectories $\widetilde X_1,\dots,\widetilde X_N$ defined on the full domain $\mathcal{T}$. For each trajectory, let
$$
\mathbf{y}_i = \left( \widetilde X_i(t_1),\dots,\widetilde X_i(t_m) \right)^\top
$$
denote the discretized representation of the completed curve evaluated on the common grid $\mathbf{t} = (t_1,\dots,t_m)^\top$.

In the second stage of the proposed framework, the completed trajectories are modeled using spline-based smoothing methods. The smoothing step aims to obtain smooth and interpretable functional representations while incorporating the reliability weights introduced in Section~3.1. These weights reduce the influence of highly uncertain reconstructed regions during estimation.

We consider several spline-based smoothing formulations differing in the estimation framework and in the way specific structural features, such as periodicity and trend–seasonality, are incorporated. The considered approaches include a weighted P-spline model, the standard mixed-effects smooth model (MESM), its periodic extension based on cyclic spline bases, and an MESM formulation with a trend–seasonality decomposition.

As a baseline spline-based approach, we first consider the weighted P-spline model based on the penalized least-squares formulation introduced in Section~\ref{sec:pspline_model}. For the $i$-th completed trajectory, the spline coefficient vector $\mathbf b_i$ is estimated by minimizing
$$
\left(\mathbf y_i-\mathbf{C}_{k+1}(\mathbf t)\mathbf b_i\right)^\top
\mathbf W_i
\left(\mathbf y_i-\mathbf{C}_{k+1}(\mathbf t)\mathbf b_i\right)
+\rho\,\mathbf b_i^\top\mathbf P\mathbf b_i. 
$$
Here, $\mathbf{W}_i$ is the trajectory-specific reliability-weight matrix defined in Section~\ref{subsec:ridge-assisted}.

We next consider the standard mixed-effects smooth model introduced in Section~\ref{sec:pspline_model}. For each completed trajectory $\mathbf{y}_i$, the model is written as
\[
\mathbf{y}_i = \mathbf{X}\boldsymbol{\beta}_i + \mathbf{Z}\boldsymbol{\alpha}_i + \boldsymbol{\varepsilon}_i,
\]
where $\mathbf{X}\boldsymbol{\beta}_i$ represents the fixed-effects component and $\mathbf{Z}\boldsymbol{\alpha}_i$ the penalized spline component. The smoothing parameter is estimated through variance-component estimation using REML,  while the reconstruction uncertainty is incorporated through the reliability-weight matrix $\mathbf{W}_i$.

%%%%%%%%%%%%%%%%%%%%%%%%%%%%%%%%%%%%%%%%%%%%%%%%%%%%%%%%%%%%%%%

\subsubsection{Periodic MESM}
\label{sec:periodicMESM}

%%%%%%%%%%%%%%%%%%%%%%%%%%%%%%%%%%%%%%%%%%%%%%%%%%%%%%%%%%%%%%%

For functional data exhibiting approximately periodic behaviour, the standard spline basis can be replaced by a periodic B-spline basis. This extension is particularly suitable for functional observations characterized by repeating daily or seasonal patterns.

The mixed-effects representation of MESM remains unchanged, while the spline basis and the roughness penalty are modified to satisfy periodic boundary conditions. Following \cite{Machalova2026,Dierckx1993}, periodicity is introduced by extending the knot sequence with periodic boundary knots and constructing a periodic B-spline basis.

For an observation time $t\in\mathcal T$, we first map $t$ onto a single period,
$$
t^\ast = a+\bigl((t-a)\bmod p\bigr),
$$
where $p$ denotes the period length and $a$ is the lower bound of the domain. Consequently, observations separated by an integer multiple of the period are represented by the same phase.

Let $\mathbf{C}_{k+1}(\mathbf{t}^*)$ denote the collocation matrix corresponding to the ordinary B-spline basis $B_1,\ldots,B_q$ evaluated on the phase-mapped observation grid $\mathbf{t}^*=(t_1^*,\ldots,t_m^*)^\top$. Following \cite{Machalova2026}, the periodic basis is obtained by identifying the basis functions overlapping the opposite boundaries of the interval. Specifically, the periodic basis functions are defined as
\[
\widetilde B_i =
\begin{cases}
B_i + B_{q-k+i}, & i=1,\ldots,k,\\[1mm]
B_i, & i=k+1,\ldots,q-k,
\end{cases}
\]
where $k$ denotes the spline degree. In matrix form, this construction can be written as 
\[
\mathbf{C}_{k+1}^{\mathrm{per}}(\mathbf{t}^*) = \mathbf{C}_{k+1}(\mathbf{t}^*)\,\mathbf K,
\]
where $\mathbf K$ is the transformation matrix corresponding to the above identification of boundary basis functions. Its columns combine the appropriate columns of $\mathbf{C}_{k+1}(\mathbf{t}^*)$ so that, for $i=1,\ldots,k$, the columns associated with $B_i$ and $B_{q-k+i}$ are merged, while the remaining basis functions are retained unchanged.

The number of knots specified over the complete observation domain does not necessarily correspond to the number of distinct knots within a single period, since knots separated by an integer multiple of $p$ are mapped onto the same phase and treated as duplicates. The periodic construction used here therefore requires at least $k+1$ distinct knot intervals after this mapping; in particular, a cubic periodic spline requires at least four intervals within one period. This differs from the non-periodic construction, where extending the knot sequence beyond both boundaries introduces additional independent B-spline basis functions, so that even two intervals within the observed domain may be sufficient. Consequently, the same nominal number of knots over the complete domain and within a single period does not generally imply the same model flexibility or degree of smoothness.

The roughness penalty is modified accordingly by replacing the ordinary difference operator with its cyclic counterpart, $\mathbf{P}=\mathbf{D}_c^\top \mathbf{D}_c$, where $\mathbf{D}_c$ is the cyclic difference matrix whose first and last spline coefficients are treated as neighbours. This ensures that smoothness is enforced uniformly over the entire cycle, including the boundary points.

When non-uniform knot sequences are employed, the standard finite-difference operator is replaced by the generalized difference operator introduced in Section~\ref{sec:pspline_model}, following Li and Cao \cite{LiCao2022}, so that the unequal knot spacing is taken into account in the penalty construction.

The smoothing parameter is estimated by variance component estimation using REML within the mixed-effects representation of the model. The resulting estimator represents a single smooth periodic trajectory over one complete cycle while ensuring continuity and smoothness at the boundary of the period.

%%%%%%%%%%%%%%%%%%%%%%%%%%%%%%%%%%%%%%%%%%%%%%%%%%%%%%%%%%%%%%%

\subsubsection{Trend--seasonality MESM}
\label{sec:TS-MESM}

%%%%%%%%%%%%%%%%%%%%%%%%%%%%%%%%%%%%%%%%%%%%%%%%%%%%%%%%%%%%%%%

In many applications, functional trajectories contain both a smooth global trend and a periodic component. To represent this structure explicitly, we consider a trend--seasonality MESM formulation based on the modulated spline model introduced by \cite{Eilers2008}.

For simplicity, we focus on the case of a single dominant frequency. For the $i$-th reconstructed trajectory, the expected value is modeled as
\begin{equation} 
\label{eq:trend_seasonality_model} 
\mathbb{E}\!\left[\widetilde X_i(t)\right]%E(y_i \mid x) 
= f_i(t) + g_i(t)\cos(\omega t) + h_i(t)\sin(\omega t),
\end{equation}
where $f_i$ represents the smooth trend component and $g_i,h_i$ are the smooth modulation functions describing the seasonal structure. The parameter $\omega=\frac{2\pi}{p}$ denotes the fundamental frequency corresponding to the period length $p$.

Using spline representations for all components, the model can be written in matrix form as
$$
\mathbf{y}_i = \widetilde{\mathbf{C}}\,
\widetilde{\mathbf{b}}_i + \boldsymbol{\varepsilon}_i,
$$
where
$$
\widetilde{\mathbf{C}} =
[\mathbf{C}_{k+1}(\mathbf{t}) \mid
\mathbf{M}_c \mathbf{C}_{k+1}(\mathbf{t}) \mid
\mathbf{M}_s \mathbf{C}_{k+1}(\mathbf{t})],
$$
with
\[
\mathbf{M}_c = \operatorname{diag} \bigl( \cos(\omega t_1),\ldots,\cos(\omega t_m)
\bigr), \qquad \mathbf{M}_s = \operatorname{diag} \bigl( \sin(\omega t_1),\ldots,\sin(\omega t_m) \bigr).
\]
The coefficient vector 
\[
\widetilde{\mathbf b}_i = \begin{pmatrix}
\mathbf b_{f,i}\\
\mathbf b_{g,i}\\
\mathbf b_{h,i}
\end{pmatrix}
\]
collects the spline coefficients associated with the trend and the two modulation functions. Following \cite{Carballo2021}, a second-order difference penalty is applied to the trend component $f_i$, whereas first-order difference penalties are used for the modulation functions $g_i$ and $h_i$. Separate smoothing parameters allow the degree of smoothness to be controlled independently for each component. The corresponding penalty matrix has a block-diagonal structure,
$$
\widetilde{\mathbf{P}} = \operatorname{diag}
\left(\rho_f \mathbf{D}_2^\top \mathbf{D}_2,\,
\rho_g \mathbf{D}_1^\top \mathbf{D}_1,\,
\rho_h \mathbf{D}_1^\top \mathbf{D}_1\right),
$$ 
where $\rho_f$, $\rho_g$, and $\rho_h$ are the component-specific smoothing parameters. For non-uniform knot sequences, the standard difference operators are replaced by their generalized counterparts introduced in Section~\ref{sec:pspline_model}.

Similarly to the previous formulations, the trajectory-specific reliability matrix $\mathbf W_i$ is incorporated in the estimation, so that less reliable ridge-reconstructed values have reduced influence on the fitted trend and seasonal components. The smoothing parameters are estimated through variance component estimation using REML. This formulation provides an interpretable decomposition of the reconstructed trajectories into smooth trend and seasonal components while retaining the flexibility of spline-based smoothing.

%%%%%%%%%%%%%%%%%%%%%%%%%%%%%%%%%%%%%%%%%%%%%%%%%%%%%%%%%%%%%%%

\subsection{Common spline basis and knot placement}
\label{sec:common_basis_construction}

%%%%%%%%%%%%%%%%%%%%%%%%%%%%%%%%%%%%%%%%%%%%%%%%%%%%%%%%%%%%%%%

The proposed smoothing framework represents all trajectories on a common spline basis, which ensures the comparability of the resulting smooth functional representations across the sample. A common observation grid alone does not guarantee a common functional representation. To ensure that the fitted trajectories are expressed in the same spline space, the same spline degree and the same knot sequence are used for all trajectories within a given analysis. Consequently, the resulting coefficient vectors refer to the same set of basis functions and are directly comparable across the sample.

In the standard P-spline framework, a relatively dense sequence of knots can typically be used, since the smoothness of the fitted curve is controlled primarily through the penalty rather than through the knot sequence itself \cite{Eilers2021}. Equally spaced knots, therefore, provide a natural default choice.

When the observation points are distributed non-uniformly over the domain, however, an equally spaced knot sequence does not reflect the local density of the observation grid. To account for this feature while retaining a common basis for all trajectories, we additionally consider a quantile-based construction of the inner knots.

We assume that the observation grid is known and shared by all trajectories, even when some functional values are missing. The ridge reconstruction is therefore evaluated at the grid points corresponding to the missing functional values. Consequently, knot placement is based on the complete set of grid points, independently of the trajectory-specific missingness patterns. For a prescribed number $g$ of inner knots, the quantile-based knot locations are determined from the empirical distribution of the observation points.  Specifically, the inner knots are placed at the empirical quantiles corresponding to probability levels $j/(g+1)$, $j=1,\ldots,g$. This construction places more knots in regions with a higher concentration of observation points and fewer knots in sparsely observed regions, while maintaining a single common knot sequence for the entire functional sample.

Thus, two common knot construction strategies are considered: equally spaced and quantile-based knot placement. Their performance under non-equidistant observation grids is compared in the simulation study for different numbers of inner knots.

%%%%%%%%%%%%%%%%%%%%%%%%%%%%%%%%%%%%%%%%%%%%%%%%%%%%%%%%%%%%%%%

\subsection{Non-negativity constraints}
\label{sec:constraints}

%%%%%%%%%%%%%%%%%%%%%%%%%%%%%%%%%%%%%%%%%%%%%%%%%%%%%%%%%%%%%%%

In some applications, unconstrained spline smoothing may produce fitted values that are not physically meaningful. This is particularly relevant for functional data representing naturally nonnegative quantities, such as intensity measurements, concentrations, or activity profiles. Although the ridge reconstruction step may itself produce negative reconstructed values, our main objective is to obtain a physically meaningful final smooth functional representation. For this reason, we also consider non-negative variants of the proposed smoothing models.

For the spline-based formulations considered in this work, nonnegativity can be imposed through constraints on the spline coefficients. Since B-spline basis functions satisfy $B_j(t)\geq 0$ for all $t\in\mathcal T$, the coefficient-wise condition 
$$
\mathbf{b}_i \geq 0
$$
is sufficient to ensure that the fitted spline curve is nonnegative over the whole domain $\mathcal T$, where the inequality is understood component-wise. This condition is sufficient but not necessary. More general necessary and sufficient conditions for nonnegative spline estimation were studied, for example, by \cite{Navarro2023}.

For the weighted P-spline model, the constrained estimator is obtained by minimizing
$$
\left(
\mathbf{y}_i-\mathbf{C}_{k+1}(\mathbf{t})\mathbf{b}_i
\right)^\top
\mathbf{W}_i
\left(
\mathbf{y}_i-\mathbf{C}_{k+1}(\mathbf{t})\mathbf{b}_i
\right)
+
\rho\,\mathbf{b}_i^\top\mathbf{P}\mathbf{b}_i
$$
subject to
$$
\mathbf{b}_i\geq 0.
$$

For the standard and periodic MESM formulations, the constraints are imposed under the mixed-model reparameterization introduced in Section~\ref{sec:pspline_model}. In particular, the spline coefficient vector is expressed as
$$
\mathbf{b}_i = \boldsymbol{\Omega}_f\,\boldsymbol{\beta}_i +
\boldsymbol{\Omega}_r\,\boldsymbol{\alpha}_i,
$$
where $\boldsymbol{\Omega}_f$ and $\boldsymbol{\Omega}_r$ map the fixed  and random-effect parameters, respectively, to the coefficients of the spline basis used in the model. The sufficient non-negativity condition $\mathbf b_i\geq0$ therefore becomes the linear constraint
$$
\boldsymbol{\Omega}_f\,\boldsymbol{\beta}_i
+
\boldsymbol{\Omega}_r\,\boldsymbol{\alpha}_i
\geq 0.
$$

For the trend–seasonality MESM, the constrained formulation is more involved because the trend and modulated seasonal components enter the model simultaneously. Using the representation in~\eqref{eq:trend_seasonality_model}, coefficient-wise non-negativity of the individual trend and modulation components is not sufficient to guarantee non-negativity of the complete fitted trajectory, since the cosine and sine terms may take both positive and negative values.

We therefore restrict our attention to the following simple linear constraints on the spline coefficients, which are sufficient, though not necessary, to guarantee non-negativity of the fitted curve:
\[
\mathbf b_{g,i}\geq 0,\qquad \mathbf b_{h,i}\geq 0,\qquad
\mathbf b_{f,i}\geq \mathbf b_{g,i}+\mathbf b_{h,i}.
\]
Indeed, since the B-spline basis functions are nonnegative, these constraints imply
\[
g_i(t)\geq0,\qquad h_i(t)\geq0,\qquad f_i(t)\geq g_i(t)+h_i(t),
\qquad t\in\mathcal T.
\]
Furthermore, since
\[
-1\leq\cos(\omega t)\leq1, \qquad -1\leq\sin(\omega t)\leq1,
\]
it follows that
\[
f_i(t) + g_i(t)\cos(\omega t) + h_i(t)\sin(\omega t) \geq
f_i(t)-g_i(t)-h_i(t) \geq 0.
\]
Consequently, the imposed coefficient constraints guarantee that the final fitted curve is nonnegative over the entire domain $\mathcal T$, while preserving the trend--seasonality structure of the model.

All constrained estimators were computed numerically using the \texttt{quadprog} routine from the MATLAB Optimization Toolbox. For the weighted P-spline, the smoothing parameter was first selected by weighted GCV and the resulting quadratic program was solved using the
interior-point-convex algorithm. For the MESM variants, the variance components were first estimated by SOP and the coefficient-constrained quadratic programs were subsequently solved using the active-set algorithm. In all cases, a maximum of 2000 iterations was allowed.

%%%%%%%%%%%%%%%%%%%%%%%%%%%%%%%%%%%%%%%%%%%%%%%%%%%%%%%%%%%%%%%

\section{Simulation study}
\label{sec:simulation}

%%%%%%%%%%%%%%%%%%%%%%%%%%%%%%%%%%%%%%%%%%%%%%%%%%%%%%%%%%%%%%%

The simulation study was designed to investigate when sample-assisted information provided by ridge reconstruction can improve the recovery of partially observed functional trajectories when combined with spline-based smoothing. The main objective is therefore not only to compare reconstruction errors across individual methods, but also to examine how the benefit of the proposed two-stage procedure depends on the underlying functional structure.

In particular, we consider functional settings in which the unobserved parts of a trajectory may contain features that are difficult to recover from the observed portion of that trajectory alone. In such situations, ridge reconstruction can exploit information shared across the functional sample, whereas spline-based smoothing provides a smooth functional representation of the completed trajectory. Their combination is therefore expected to be most useful when the missing intervals contain oscillatory or localized structure that cannot be reliably inferred from the observed part of an individual trajectory alone.

To explore this behaviour, four synthetic functional datasets with different structural characteristics were considered. They represent regular oscillations, higher-frequency oscillatory behaviour, a smooth non-periodic trend, and localized functional features. These settings allow us to examine both cases in which sample-assisted reconstruction is expected to provide a clear advantage and cases in which the observed part of the individual trajectory may already contain sufficient information for accurate smoothing.

\begin{figure}[h]
\centering
\includegraphics[width=\textwidth]{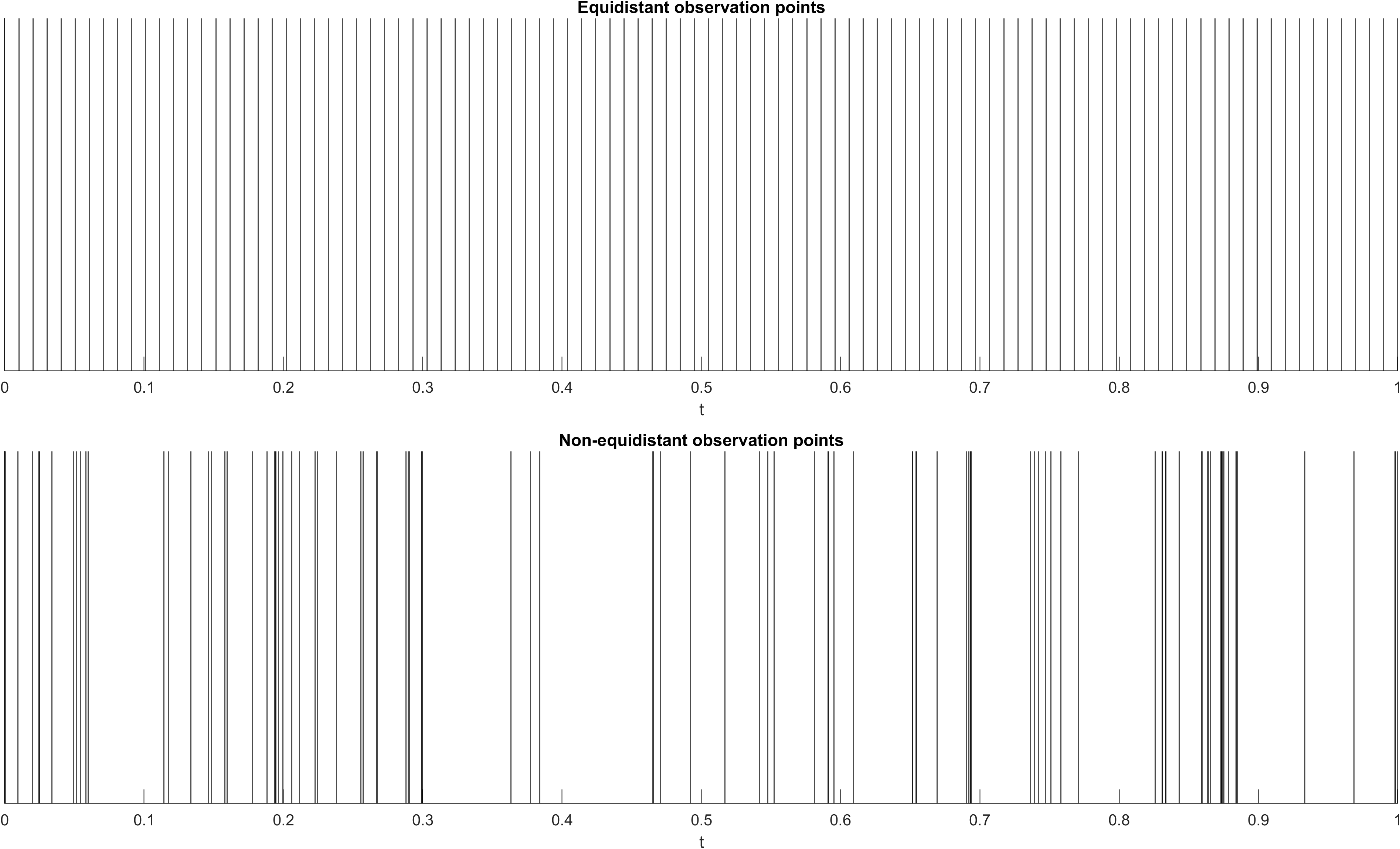}
\caption{Equidistant and non-equidistant observation grids used in the simulation study. Both grids contain 100 observation points on the domain $[0,1]$. The non-equidistant grid was constructed from normalized Gamma-distributed gaps with shape parameter $\alpha=0.5$.}
\label{fig:observation_grids}
\end{figure}

For each dataset, we generated \(N=200\) functional observations on the domain \([0,1]\). Two observation-grid scenarios were considered: an equidistant grid and a non-equidistant grid. The same underlying functional structures were used in both scenarios, allowing the effect of observation-grid irregularity to be studied separately. The two observation-grid scenarios are illustrated in Figure~\ref{fig:observation_grids}.

In the equidistant scenario, the observation points were equally spaced over the domain. In the non-equidistant scenario, an irregular common grid was used for all trajectories, resulting in regions with both higher and lower observation density. For this irregular setting, both equally spaced and quantile-based knot sequences were considered in order to assess whether adapting the spline basis to the empirical distribution of observation points
improves reconstruction accuracy.

The simulated trajectories were generated according to
$$
Y_{ij}(t)=\mu_j(t)+\varepsilon_{ij}(t), \qquad i=1,\ldots,N ,\quad j=1,\ldots,4,
$$
where $\mu_j(t)$ denotes the mean function of the $j$-th dataset. The zero-mean subject-specific deviation was generated as
$$
\varepsilon_{ij}(t) = a_{ij}\mu_j(t)+b_{ij}+s_{ij}(t)+e_{ij}(t).
$$
Here \(a_{ij}\) represents random amplitude variation, \(b_{ij}\) is a trajectory-specific level shift, \(s_{ij}(t)\) is a smooth trajectory-specific perturbation, and \(e_{ij}(t)\) is independent Gaussian measurement noise.
The random amplitude coefficients were generated independently as $a_{ij}\sim N(0,\sigma_{a,j}^2)$, with $(\sigma_{a,1},\ldots,\sigma_{a,4})=(0.25,0.18,0.15,0.22)$ for Datasets~1--4, respectively. The random level shifts were generated as $b_{ij}\sim N(0,0.15^2)$. The smooth individual perturbations $s_{ij}(t)$ were obtained by cubic spline interpolation of eight independently generated values from $N(0,0.25^2)$ at equally spaced locations on $[0,1]$. Finally, the measurement errors $e_{ij}(t)$ were generated independently from $N(0,\sigma_{e,j}^2)$, where $(\sigma_{e,1},\ldots,\sigma_{e,4})=(0.18,0.12,0.10,0.16)$ for Datasets~1--4. The random variables used to generate these components were mutually independent.

The four datasets differ in the complexity, periodicity, and localization of their underlying mean structures. The corresponding mean functions are summarized in Table~\ref{tab:mean_functions}.

\begin{table}[h]
\centering
\caption{Underlying mean functions used for the simulated datasets.}
\label{tab:mean_functions}
\begin{tabular}{ll}
\hline
Dataset & Mean function \\
\hline
1 & $\mu_1(t)=0.7t+0.8\sin(6\pi t)+0.25\cos(12\pi t)$ \\[2mm]
2 & $\mu_2(t)=1.2t+0.35\sin(10\pi t+0.5)+0.15\cos(20\pi t)$ \\[2mm]
3 & $\mu_3(t)=-0.7+1.3t^2-0.9t+0.6e^{-25(t-0.7)^2}$ \\[2mm]
4 & $\mu_4(t)=1.6e^{-80(t-0.5)^2}-0.25e^{-80(t-0.2)^2}-0.25e^{-80(t-0.8)^2}$ \\
\hline
\end{tabular}
\end{table}

\begin{figure}[h] 
    \centering 
    \includegraphics[width=\textwidth]{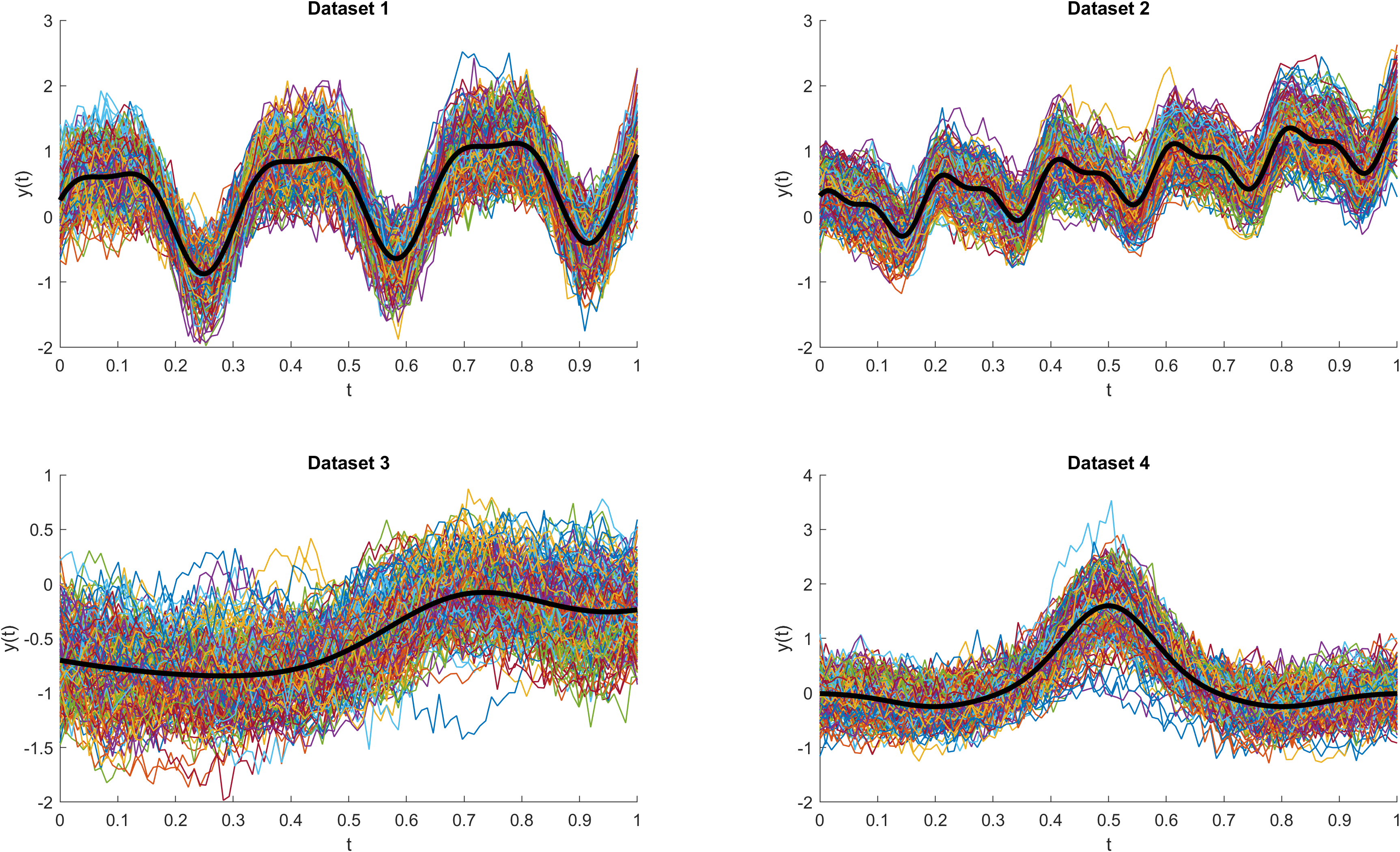} 
    \caption{Representative realizations from the four synthetic functional structures under the equidistant observation-grid scenario. Colored curves correspond to individual trajectories, while the thick black line represents the underlying mean function.}
    \label{fig:mean_functions} 
\end{figure}

Figure~\ref{fig:mean_functions} shows representative realizations from the four synthetic datasets.

Dataset~1 represents a smooth oscillatory structure with a linear trend and regular periodic components of moderate frequency. Dataset~2 retains the same general trend--oscillation character but contains higher-frequency components, resulting in more rapidly varying trajectories. Dataset~3 represents a smooth non-periodic structure combining a global polynomial trend with a localized Gaussian feature, whereas Dataset~4 is dominated by localized features, with a pronounced central peak and two smaller symmetric components.

Datasets~1 and~2 contain two harmonic components, with the frequency of the second component being twice that of the first. Although the trajectory-specific amplitude coefficient $a_{ij}$ is constant over time, the time-varying modulation functions $g_i$ and $h_i$ in the TS MESM allow the model to capture the second harmonic while using the fundamental frequency $\omega$.

These four settings were chosen to represent qualitatively different reconstruction challenges. For smooth non-periodic trajectories, the observed part of an individual curve may already contain sufficient information for an accurate spline reconstruction. By contrast, oscillatory or localized features occurring inside missing intervals may be difficult to infer from the observed portion of a single trajectory alone. In such cases, the sample-level information exploited by ridge reconstruction may provide useful additional information for the subsequent spline-based smoothing step.

To create partially observed functional data, blockwise missing segments were introduced into the simulated curves. A random subset containing 80\% of the curves was selected. For each selected curve, between one and four non-overlapping missing blocks were generated at random positions on the observation grid. Each block covered between 5\% and 10\% of the total number of observation points, while the overall proportion of missing observations for each affected curve was restricted to the range of 10\% to 40\%. 

Missing blocks were generated independently of the underlying curve values, and were allowed to occur both in the interior and at the boundaries of the observation domain. The same missingness mask was used for all four simulated datasets and for both observation-grid scenarios, ensuring that differences in reconstruction performance were not driven by different missing-data patterns.

\begin{figure}[h]
    \centering
    \includegraphics[width=\textwidth]{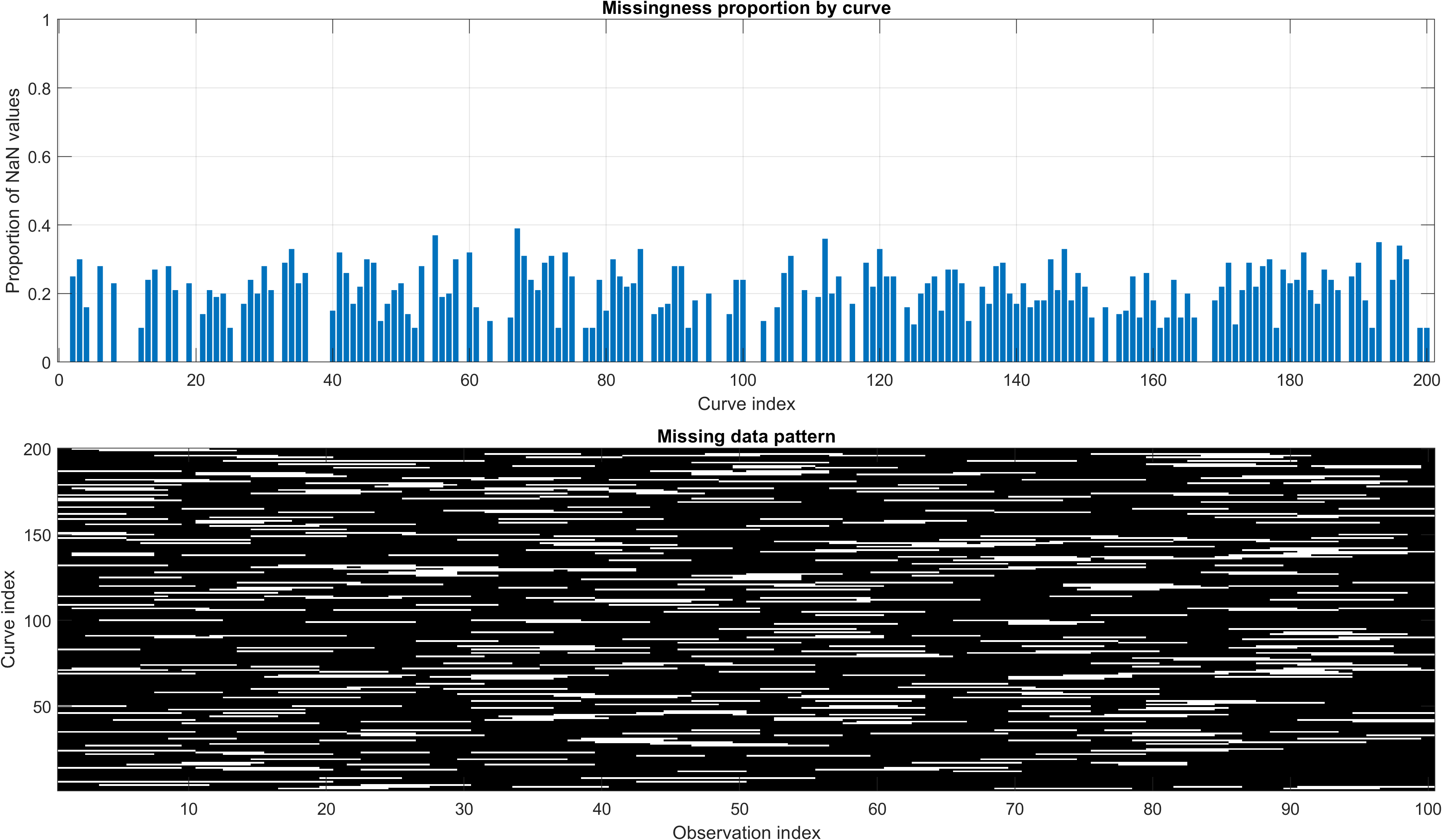}
    \caption{Illustration of the common blockwise missing data pattern used for both observation-grid scenarios. The top panel shows the proportion of missing observations for individual curves, while the bottom panel visualizes the distribution of missing blocks over the observation grid. White regions correspond to missing observations.}
    \label{fig:missing_pattern}
\end{figure}

The original values in the artificially removed regions were retained only for evaluation and were not used during reconstruction. Figure~\ref{fig:missing_pattern} illustrates the resulting missing-data pattern by showing the proportion of missing observations for each trajectory together with the location of the 
missing blocks over the observation grid.

Having defined the simulated functional structures and the missing-data mechanism, we next specify the reconstruction approaches included in the comparison.

Four spline-based smoothing approaches were considered in the simulation study: P-splines (Section~\ref{sec:pspline_model}), mixed-effects smooth models (MESM; Section~\ref{sec:pspline_model}), trend--seasonality MESM (TS MESM; Section~\ref{sec:TS-MESM}), and periodic MESM (Section~\ref{sec:periodicMESM}). For the TS MESM fits, the fundamental angular frequencies were set to $\omega=6\pi$ and $\omega=10\pi$ for Datasets~1 and~2, respectively, corresponding to periods $p=1/3$ and $p=1/5$. For Datasets~3 and~4, which do not contain explicit harmonic components, the period was set to $p=1$, corresponding to $\omega=2\pi$.

For each spline-based method, two primary variants were evaluated. In the standalone variant, the spline model was fitted directly to the partially observed trajectory, so that the missing segments were reconstructed solely from the information contained in the observed part of that trajectory. In the RR-enhanced variant, the missing values were first reconstructed using ridge reconstruction and the completed trajectory was subsequently smoothed by the corresponding spline model. The RR-based reconstruction uncertainty was incorporated through the reliability weights introduced in Section~3.1, so that less reliable reconstructed values had reduced influence on the final smooth representation.

This design makes it possible to assess the contribution of sample-assisted information within the final smooth reconstruction. In particular, the comparison between standalone and RR-enhanced spline variants shows whether borrowing information from the whole functional sample through ridge reconstruction improves the final smooth estimate beyond what can be achieved from the observed part of an individual trajectory alone.

To evaluate these methods systematically, we varied the complexity and construction of the spline basis under the two observation-grid scenarios described above. For the equidistant observation grid, all spline-based methods were fitted using equally spaced knot sequences, and the number of inner knots was varied from 1 to 18 in order to assess the effect of spline basis complexity on reconstruction accuracy.

For the non-equidistant observation grid, two knot placement strategies were considered: equally spaced and quantile-based knots, with the latter described in Section~\ref{sec:common_basis_construction}. For both strategies, the number of inner knots was again varied from 1 to 18. This design, therefore, makes it possible to examine separately the effect of spline basis complexity and the effect of adapting the knot placement to a non-uniform observation grid. The equally spaced knot construction also provides a direct reference for comparing the equidistant and non-equidistant observation-grid scenarios.

For the P-spline method, the smoothing parameter was selected by generalized cross-validation (GCV; \cite{Ramsay2005}) separately for each trajectory, dataset, observation-grid, knot-placement scenario, and number of inner knots. All remaining aspects of the simulation design, including the missing-data mechanism and the reconstruction-error criterion, were kept fixed across the experiments to ensure comparability between the observation-grid and knot-placement scenarios. 

Reconstruction performance was then assessed exclusively on the artificially removed parts of the trajectories, where the true values remained available for evaluation. For the \(i\)-th trajectory, the reconstruction error was defined as 
$$
\mathrm{RMSE}_i = 
\sqrt{\frac{1}{|M_i|}\sum_{t \in M_i}\left(\widehat{Y}_i(t)-Y_i(t)\right)^2},
$$
where $M_i$ denotes the set of artificially removed locations for the $i$-th trajectory, $Y_i(t)$ is the corresponding true hidden value, and $\widehat{Y}_i(t)$ denotes its  reconstructed value.

The RMSE was computed separately for each affected trajectory. The resulting values were compared across reconstruction methods, observation-grid scenarios, knot placement strategies, and numbers of inner knots. As a summary measure of reconstruction performance, we report the median RMSE across the affected trajectories, with lower values indicating more accurate reconstruction.

%%%%%%%%%%%%%%%%%%%%%%%%%%%%%%%%%%%%%%%%%%%%%%%%%%%%%%%%%%%%%%%

\subsection{Results for the equidistant observation grid}

%%%%%%%%%%%%%%%%%%%%%%%%%%%%%%%%%%%%%%%%%%%%%%%%%%%%%%%%%%%%%%%

We first consider the equidistant observation-grid scenario as a reference setting with regularly spaced observations. In this setting, all spline-based methods were fitted using equally spaced knot sequences. We begin with an  illustrative comparison of the reconstruction behaviour of the individual methods and their RR-enhanced variants, and then examine quantitatively how reconstruction accuracy changes with the number of inner knots.

To illustrate the reconstruction behaviour of the individual methods, we consider partially observed trajectories from the four simulated datasets. This comparison highlights how the individual methods reconstruct missing intervals and, in particular,  the differences between the sample-assisted RR reconstruction and the smooth spline-based estimates.

\begin{figure}[h]
\centering
\includegraphics[width=\textwidth]{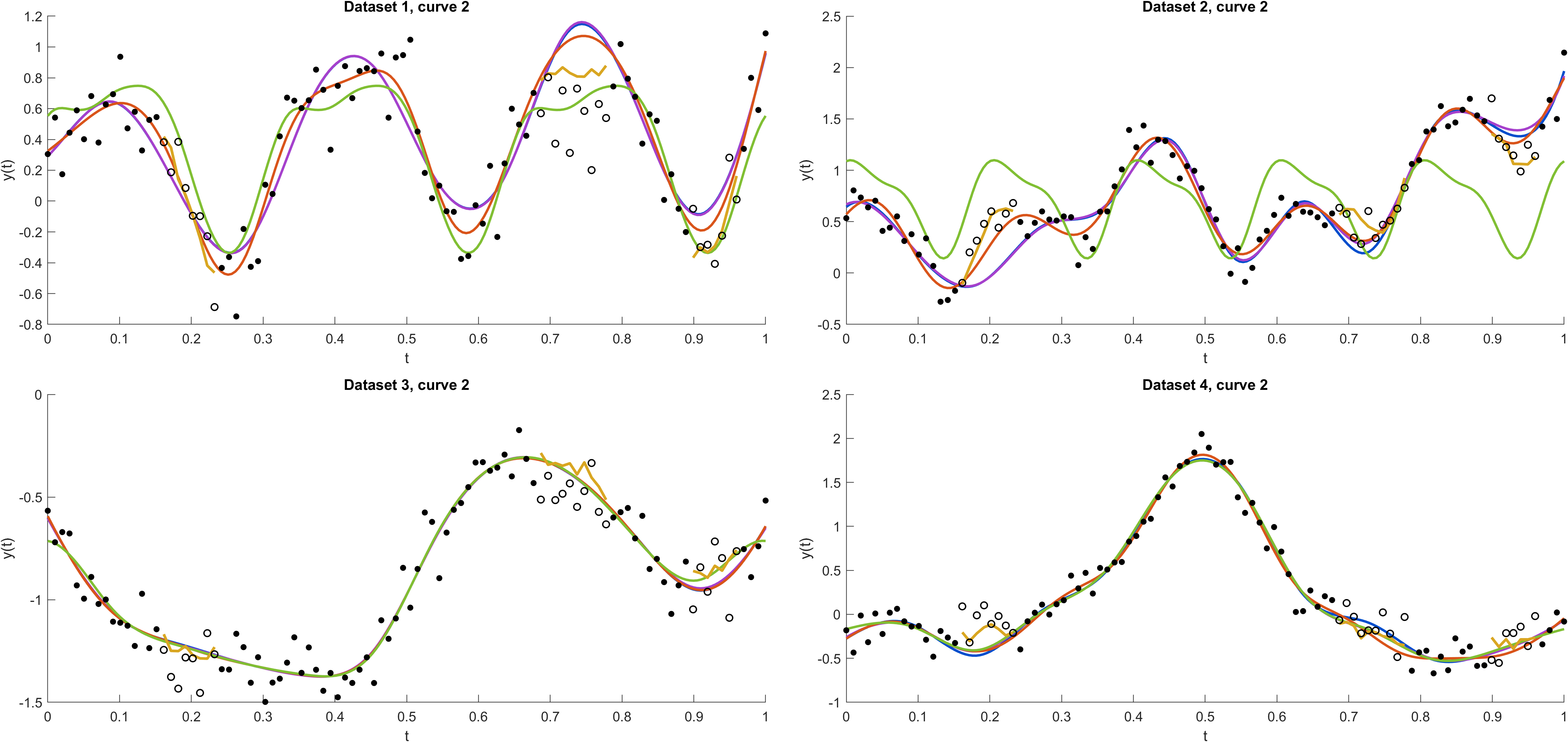}
\caption{Illustrative reconstruction of a representative partially observed trajectory from each simulated dataset under the equidistant observation-grid scenario. The spline-based methods were fitted using 10 equally spaced inner knots. Observed values are shown as filled black dots, while artificially removed values are shown as open circles. Colored lines represent the reconstructions obtained by P-spline (blue), MESM (purple), TS MESM (red), periodic MESM (green), and ridge reconstruction (mustard yellow).}
\label{fig:illustrative_reconstruction}
\end{figure}

The second trajectory from each dataset was used for this illustrative comparison. Figure~\ref{fig:illustrative_reconstruction} compares the reconstruction obtained by RR with those obtained by the individual spline-based methods. The spline-based methods were fitted using $10$ equally spaced inner knots.

Figure~\ref{fig:illustrative_reconstruction} shows different behaviour of RR and the spline-based methods. RR borrows information from the remaining trajectories in the dataset and can therefore recover features within missing intervals that may be difficult to infer from the observed part of a single trajectory. However, RR does not explicitly enforce smoothness within missing regions or continuity at their boundaries. In contrast, the spline-based methods provide smooth functional estimates, but they may fail to recover local oscillatory or localized features inside unobserved regions.

\begin{figure}[h]
\centering
\includegraphics[width=\textwidth]{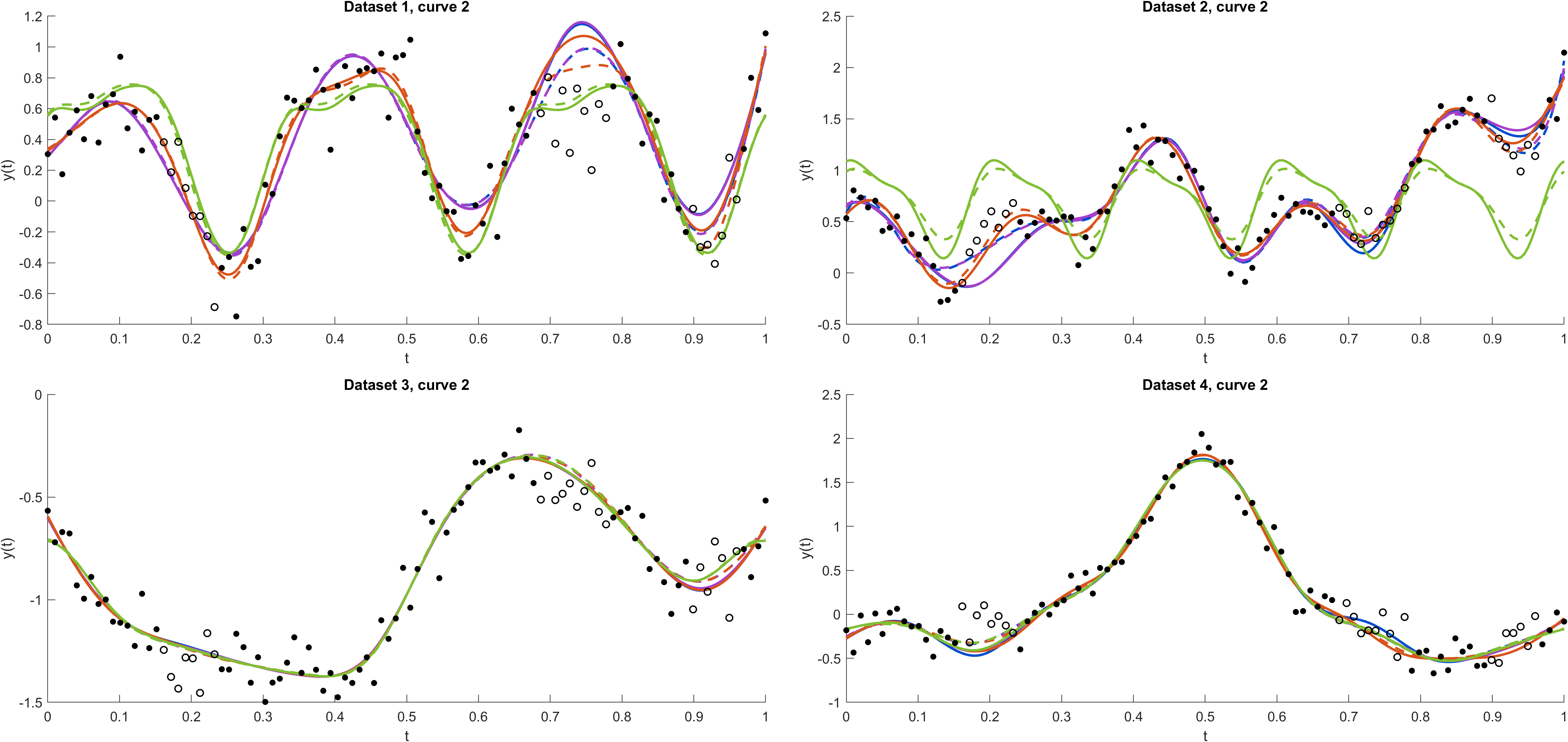}
\caption{Comparison of the standalone spline-based methods and their RR-enhanced variants for representative partially observed trajectories from the four simulated datasets under the equidistant observation-grid scenario. All spline-based fits were obtained using 10 equally spaced inner knots. Observed values are shown as filled black dots, while artificially removed values are shown as open circles. Colors identify the spline-based methods: P-spline (blue), MESM (purple), TS MESM (red), and periodic MESM (green). Solid lines correspond to the standalone reconstructions, whereas dashed lines show the corresponding RR-enhanced variants.}
\label{fig:rr_enhanced_reconstruction}
\end{figure}

The RR-enhanced methods combine these two sources of information. Missing values are first reconstructed using RR, after which the corresponding spline-based method is fitted to the completed trajectory with the reconstruction uncertainty incorporated through the reliability weights. Figure~\ref{fig:rr_enhanced_reconstruction} compares the standalone spline-based methods with their RR-enhanced variants for the same trajectories and the same spline basis.

The comparison shows how the sample-assisted information supplied by RR is translated into the final smooth reconstruction. The poor fit of the periodic MESM for Dataset~2 reflects its strictly periodic structure, which cannot accommodate the underlying trend. The effect is most visible in missing regions where the observed part of the individual trajectory provides limited information about the underlying local structure. The magnitude of the difference between the standalone and RR-enhanced reconstructions nevertheless varies across datasets and missing intervals, reflecting differences in the underlying functional structure and in the amount of information available around the gaps.

These examples provide only a qualitative comparison of the reconstruction methods. To assess whether the same patterns hold across the simulated sample, we next compare the methods quantitatively and examine their sensitivity to the number of inner knots.

The number of equally spaced inner knots was varied from 1 to 18, and reconstruction performance was summarized by the median RMSE across the affected trajectories. Table~\ref{tab:median-rmse-dataset-1} presents the results for Dataset~1 as a representative example, while the corresponding results for Datasets~2--4 are provided in Appendix~\ref{app:knot-sensitivity-equidistant}.

For periodic MESM, the number of inner knots reported in the results refers to the knot sequence supplied to the model. Because of the periodic basis construction, this number does not correspond directly to the basis dimension in the same way as for the other spline-based methods. Moreover, for small numbers of inner knots, the periodic construction may not provide the minimum number of distinct knot intervals required within one period. Such configurations are therefore not available and are indicated by a dash in the tables. The results for periodic MESM should therefore be interpreted according to the basis construction described in Section~\ref{sec:periodicMESM}, rather than as directly comparable basis dimensions across methods. For each method, the lowest median RMSE across the considered numbers of inner knots is shown in bold.

\begin{table}[h]
\centering
\setlength{\tabcolsep}{4pt}
\caption{Median reconstruction RMSE for different numbers of equally spaced inner knots under the equidistant observation-grid scenario for Dataset 1.}
\label{tab:median-rmse-dataset-1}
\begin{tabular*}{\textwidth}{@{\extracolsep\fill}ccccccccc}
\toprule
Inner & \multicolumn{2}{@{}c@{}}{P-spline} & \multicolumn{2}{@{}c@{}}{MESM} & \multicolumn{2}{@{}c@{}}{TS MESM} & \multicolumn{2}{@{}c@{}}{Periodic MESM} \\
\cmidrule(lr){2-3}\cmidrule(lr){4-5}\cmidrule(lr){6-7}\cmidrule(lr){8-9}
knots & SA & RR & SA & RR & SA & RR & SA & RR \\
\midrule
1 & 0.7248 & 0.6109 & 0.7102 & 0.6468 & 0.3738 & 0.2839 & -- & -- \\
2 & 0.8165 & 0.6396 & 0.7214 & 0.6306 & 0.3911 & 0.2856 & -- & -- \\
3 & 0.8339 & 0.6307 & 0.7148 & 0.6198 & 0.3877 & 0.2827 & \textbf{0.3458} & \textbf{0.3207} \\
4 & 0.4473 & 0.3471 & 0.5016 & 0.3505 & 0.3390 & 0.2301 & 0.3543 & 0.3263 \\
5 & 0.7003 & 0.4654 & 0.7399 & 0.5324 & 0.2991 & 0.2124 & -- & -- \\
6 & 0.3815 & 0.2826 & 0.3736 & 0.2841 & 0.2910 & 0.2137 & 0.3593 & 0.3275 \\
7 & 0.3838 & 0.2745 & 0.3798 & 0.2734 & 0.2721 & 0.2110 & 0.3589 & 0.3282 \\
8 & 0.4171 & 0.2782 & 0.3974 & 0.2782 & \textbf{0.2684} & \textbf{0.2082} & -- & -- \\
9 & 0.4531 & 0.2795 & 0.4138 & 0.2840 & 0.2734 & 0.2096 & 0.3597 & 0.3281 \\
10 & 0.4238 & 0.2798 & 0.4064 & 0.2793 & 0.2712 & 0.2102 & 0.3601 & 0.3284 \\
11 & \textbf{0.2432} & 0.2062 & \textbf{0.2520} & \textbf{0.2045} & 0.2748 & 0.2101 & \textbf{0.3458} & \textbf{0.3207} \\
12 & 0.3524 & 0.2278 & 0.3333 & 0.2287 & 0.2797 & 0.2119 & 0.3594 & 0.3285 \\
13 & 0.3249 & 0.2134 & 0.3089 & 0.2185 & 0.2748 & 0.2109 & 0.3604 & 0.3286 \\
14 & 0.2907 & 0.2124 & 0.2909 & 0.2150 & 0.2813 & 0.2122 & 0.3543 & 0.3263 \\
15 & 0.2868 & \textbf{0.2049} & 0.2798 & 0.2067 & 0.2799 & 0.2116 & 0.3604 & 0.3283 \\
16 & 0.2772 & 0.2079 & 0.2653 & 0.2097 & 0.2820 & 0.2121 & 0.3604 & 0.3283 \\
17 & 0.2731 & 0.2099 & 0.2727 & 0.2104 & 0.2772 & 0.2128 & 0.3516 & 0.3258 \\
18 & 0.2800 & 0.2083 & 0.2704 & 0.2082 & 0.2752 & 0.2119 & 0.3607 & 0.3283 \\
\botrule
\end{tabular*}
\footnotetext{SA: standalone spline-based method; RR: RR-enhanced variant of the same method.}
\end{table}

Across the four datasets, the effect of the number of inner knots differs between simulation settings and methods. The largest differences are generally observed for small numbers of knots, where some spline-based methods have considerably higher reconstruction errors. As the number of knots increases, the median RMSE tends to decrease and then stabilize, although the point at which this occurs differs across datasets and methods. This pattern is particularly visible for Datasets~3 and~4, while some methods show greater variation across the knot settings for Datasets~1 and~2. The complete results for Datasets~2--4 are reported in Appendix~\ref{app:knot-sensitivity-equidistant}.

The RR-enhanced variants generally achieve lower median RMSE than their corresponding standalone methods. The improvement is more pronounced when the standalone spline-based method performs poorly, whereas the differences are smaller when the standalone reconstruction is already accurate. In several settings, the RR-enhanced methods also show less variation in median RMSE across the considered numbers of inner knots.

Overall, the results indicate that using too few inner knots can reduce the reconstruction accuracy of the spline-based methods. Beyond a certain number of knots, further increases generally lead to only small improvements, although the point at which the performance stabilizes depends on the dataset and method. The results also indicate that incorporating the preliminary RR reconstruction can improve the subsequent spline-based reconstruction, particularly in settings where the standalone method has difficulty recovering the missing parts of the trajectories.

%%%%%%%%%%%%%%%%%%%%%%%%%%%%%%%%%%%%%%%%%%%%%%%%%%%%%%%%%%%%%%%

\subsection{Results for the non-equidistant observation grid}

%%%%%%%%%%%%%%%%%%%%%%%%%%%%%%%%%%%%%%%%%%%%%%%%%%%%%%%%%%%%%%%

We next consider the non-equidistant observation-grid scenario, where the observation points are irregularly distributed over the domain. In this setting, we examine both the effect of spline basis complexity and the effect of knot placement on reconstruction accuracy. We therefore compare equally spaced and quantile-based knot sequences across different numbers of inner knots.

\begin{figure}[h]
    \centering
    \includegraphics[width=\textwidth]{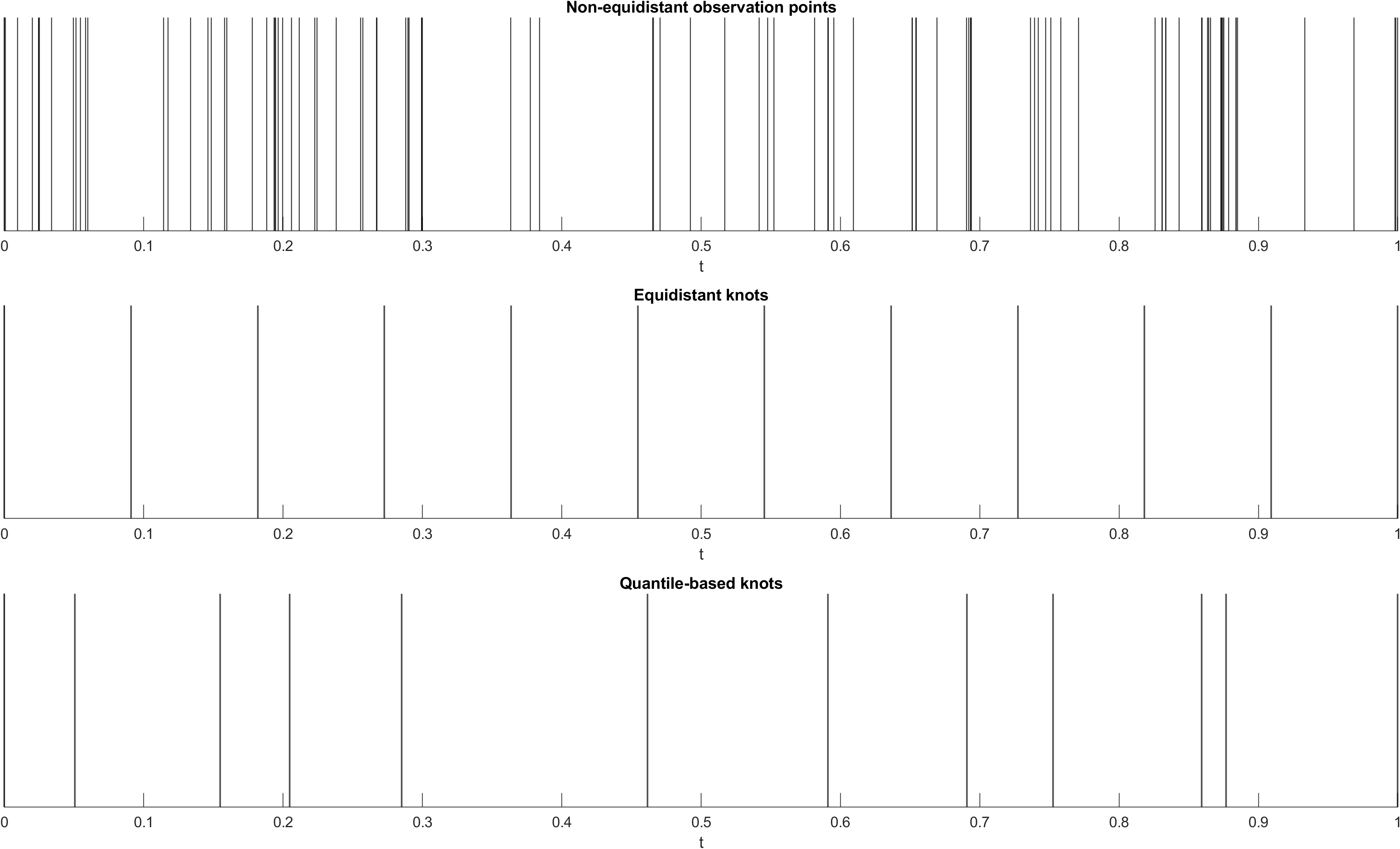}
    \caption{Illustration of the knot-placement strategies considered under the non-equidistant observation-grid scenario using $10$ inner knots. The first panel shows the non-equidistant observation points. The second panel shows $10$ equally spaced inner knots, while the third panel shows $10$ quantile-based inner knots determined from the empirical distribution of the observation points.}
    \label{fig:nonequidistant_points_equidistant_and_quantile_knots}
\end{figure}

Before comparing reconstruction accuracy quantitatively, we first illustrate the two knot-placement strategies considered for the non-equidistant observation-grid scenario. Figure~\ref{fig:nonequidistant_points_equidistant_and_quantile_knots} shows the irregular observation grid together with equally spaced and quantile-based knot sequences, both constructed using $10$ inner knots.

The first panel shows the non-equidistant observation points used in this simulation scenario. The second panel shows $10$ equally spaced inner knots, while the third panel shows $10$ quantile-based inner knots determined from the empirical distribution of the observation points. The quantile-based knots therefore reflect the non-uniform spacing of the observation grid and are more concentrated in regions with a higher density of observation points. Figure~\ref{fig:nonequidistant_points_equidistant_and_quantile_knots} illustrates the difference between the two knot-placement strategies, while their effect on reconstruction accuracy is evaluated below.

\begin{figure}[h]
    \centering
    \includegraphics[width=\textwidth]{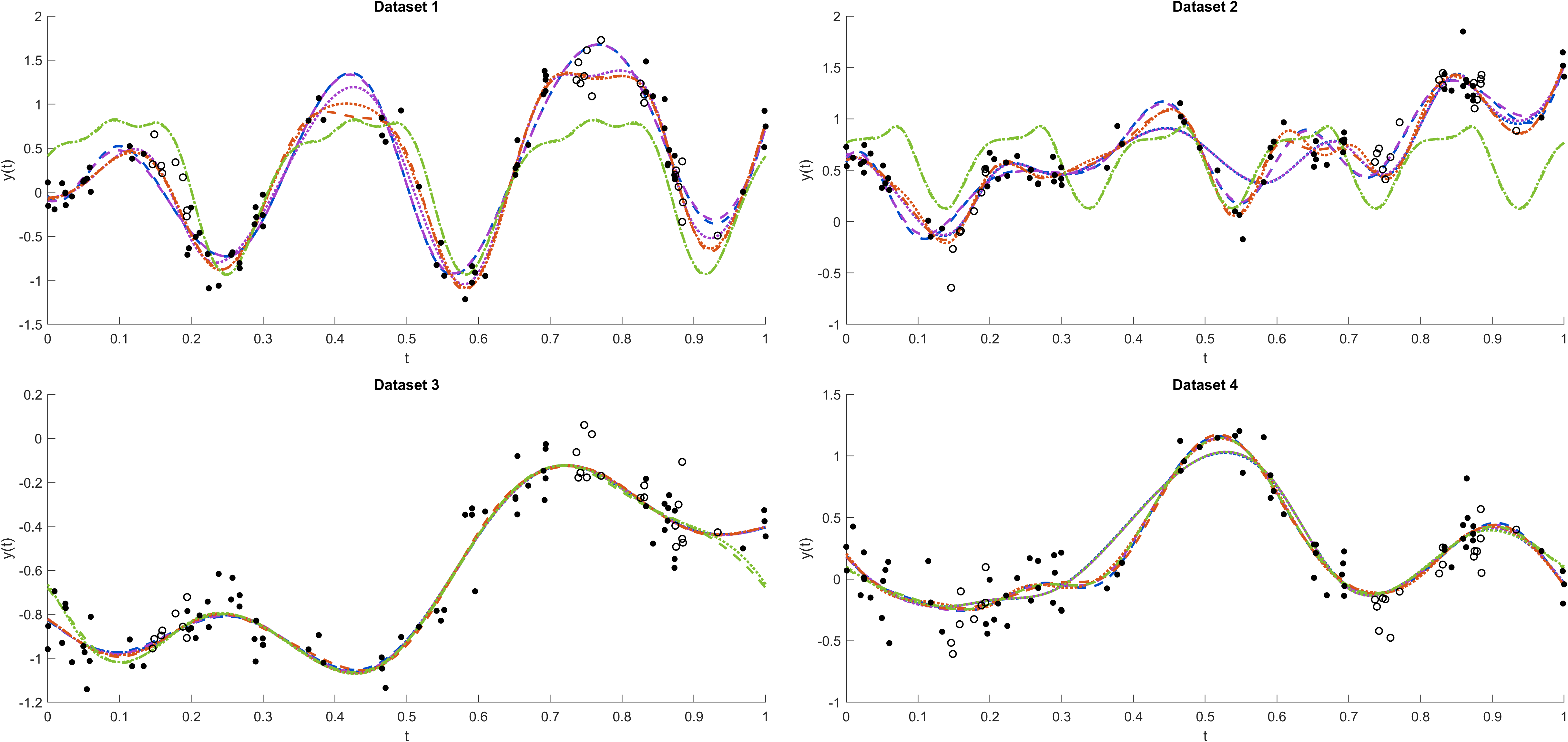}
    \caption{Illustrative comparison of representative reconstructions for the four simulated datasets under the non-equidistant observation-grid scenario using $10$ inner knots. Observed values are shown as filled black dots, while artificially removed values are shown as open circles. Colors identify the RR-enhanced spline-based methods: P-spline (blue), MESM (purple), TS MESM (red), and periodic MESM (green). For each method, dashed lines represent reconstructions based on equally spaced knots, whereas dotted lines represent reconstructions based on quantile-based knots.}
    \label{fig:illustrative_reconstruction_knots_nonuniform}
\end{figure}

To complement this structural illustration, Figure~\ref{fig:illustrative_reconstruction_knots_nonuniform} compares representative reconstructions obtained by the RR-enhanced spline-based methods under the two knot-placement strategies. For each dataset, one partially observed trajectory is shown together with the fitted curves obtained using $10$ inner knots. For each method, the curve fitted with equally spaced knots is shown by a dashed line, whereas the curve fitted with quantile-based knots is shown by a dotted line.

Figure~\ref{fig:illustrative_reconstruction_knots_nonuniform} shows that, for $10$ inner knots, the reconstructions obtained from equally spaced and quantile-based knots are often visually similar. Some differences can be seen for certain datasets and methods, especially in regions where the trajectories change more rapidly.

These examples provide only an initial visual comparison.  To assess the effect of knot placement more systematically, we next investigate how reconstruction accuracy depends jointly on the number and placement of the inner knots. For each spline-based method, the number of inner knots was varied from $1$ to $18$ using both equally spaced and quantile-based knot sequences. Reconstruction performance was evaluated using the median RMSE across the affected trajectories, consistently with the analysis of the equidistant observation-grid scenario.

Table~\ref{tab:median-rmse-nonequidistant-dataset-1} presents the results for Dataset~1. The corresponding results for Datasets~2--4 are provided in Appendix~\ref{app:knot-sensitivity-nonequidistant}. For each number of inner knots, results obtained using equally spaced and quantile-based knot sequences are reported together, allowing the two knot-placement strategies to be compared directly while keeping the number of inner knots fixed. For periodic MESM, unavailable configurations resulting from an insufficient number of distinct knot intervals within one period are indicated by a dash; see Section~\ref{sec:periodicMESM}. The minimum value for each reconstruction method, taken over all considered numbers and both knot-placement strategies, is highlighted in bold.

\begin{table}[h]
\centering
\setlength{\tabcolsep}{4pt}
\caption{Median reconstruction RMSE for different numbers and placements of inner knots under the non-equidistant observation-grid scenario for Dataset 1.}
\label{tab:median-rmse-nonequidistant-dataset-1}
\begin{tabular*}{\textwidth}{@{\extracolsep\fill}clcccccccc}
\toprule
Inner & Knot & \multicolumn{2}{@{}c@{}}{P-spline} & \multicolumn{2}{@{}c@{}}{MESM} & \multicolumn{2}{@{}c@{}}{TS MESM} & \multicolumn{2}{@{}c@{}}{Periodic MESM} \\
\cmidrule(lr){3-4}\cmidrule(lr){5-6}\cmidrule(lr){7-8}\cmidrule(lr){9-10}
knots & placement & SA & RR & SA & RR & SA & RR & SA & RR \\
\midrule
1 & Equidistant & 0.6962 & 0.5963 & 0.6993 & 0.5961 & 0.3241 & 0.2665 & -- & -- \\
1 & Quantile & 0.6955 & 0.6009 & 0.6991 & 0.5958 & 0.3225 & 0.2667 & -- & -- \\
2 & Equidistant & 0.7263 & 0.6101 & 0.6943 & 0.6019 & 0.3308 & 0.2597 & -- & -- \\
2 & Quantile & 0.7010 & 0.5753 & 0.6883 & 0.5794 & 0.3348 & 0.2595 & -- & -- \\
3 & Equidistant & 0.7173 & 0.5658 & 0.6841 & 0.5754 & 0.3238 & 0.2540 & \textbf{0.3675} & \textbf{0.3352} \\
3 & Quantile & 0.6627 & 0.5184 & 0.6851 & 0.5704 & 0.3106 & 0.2544 & 0.3901 & 0.3590 \\
4 & Equidistant & 0.4853 & 0.3657 & 0.5262 & 0.3749 & 0.2998 & 0.2246 & 0.3756 & 0.3409 \\
4 & Quantile & 0.6538 & 0.4534 & 0.6952 & 0.5565 & 0.3258 & 0.2490 & 0.3812 & 0.3403 \\
5 & Equidistant & 0.6498 & 0.4534 & 0.7073 & 0.5336 & 0.2912 & 0.2126 & -- & -- \\
5 & Quantile & 0.7337 & 0.5032 & 0.7106 & 0.5844 & 0.3075 & 0.2180 & 0.3798 & 0.3408 \\
6 & Equidistant & 0.3095 & 0.2493 & 0.3123 & 0.2508 & 0.2689 & 0.2083 & 0.3859 & 0.3389 \\
6 & Quantile & 0.4061 & 0.2988 & 0.4026 & 0.2959 & 0.2703 & 0.2093 & 0.3806 & 0.3399 \\
7 & Equidistant & 0.3844 & 0.2690 & 0.3598 & 0.2737 & 0.2526 & 0.2062 & 0.3794 & 0.3387 \\
7 & Quantile & 0.6571 & 0.4176 & 0.6213 & 0.4231 & 0.2687 & 0.2133 & 0.3866 & 0.3431 \\
8 & Equidistant & 0.3687 & 0.2517 & 0.3262 & 0.2499 & 0.2553 & 0.2054 & -- & -- \\
8 & Quantile & 0.3201 & 0.2459 & 0.3002 & 0.2455 & 0.2580 & 0.2060 & 0.3866 & 0.3443 \\
9 & Equidistant & 0.4198 & 0.2622 & 0.3479 & 0.2605 & 0.2512 & 0.2042 & 0.3865 & 0.3403 \\
9 & Quantile & 0.5143 & 0.3048 & 0.4537 & 0.3105 & 0.2492 & 0.2057 & 0.3872 & 0.3391 \\
10 & Equidistant & 0.3851 & 0.2520 & 0.3504 & 0.2505 & \textbf{0.2451} & 0.2045 & 0.3870 & 0.3402 \\
10 & Quantile & 0.2739 & 0.2167 & 0.2680 & 0.2185 & 0.2512 & 0.2037 & 0.3864 & 0.3385 \\
11 & Equidistant & \textbf{0.2344} & \textbf{0.2007} & \textbf{0.2415} & \textbf{0.1999} & 0.2476 & 0.2052 & \textbf{0.3675} & \textbf{0.3352} \\
11 & Quantile & 0.3409 & 0.2426 & 0.3261 & 0.2402 & 0.2487 & 0.2046 & 0.3839 & 0.3415 \\
12 & Equidistant & 0.3235 & 0.2150 & 0.3000 & 0.2163 & 0.2488 & 0.2050 & 0.3850 & 0.3404 \\
12 & Quantile & 0.2642 & 0.2077 & 0.2548 & 0.2068 & 0.2506 & 0.2053 & 0.3847 & 0.3415 \\
13 & Equidistant & 0.3209 & 0.2125 & 0.2903 & 0.2144 & 0.2465 & 0.2053 & 0.3874 & 0.3383 \\
13 & Quantile & 0.2787 & 0.2099 & 0.2611 & 0.2094 & 0.2473 & 0.2046 & 0.3913 & 0.3396 \\
14 & Equidistant & 0.2684 & 0.2069 & 0.2603 & 0.2056 & 0.2466 & 0.2059 & 0.3756 & 0.3409 \\
14 & Quantile & 0.2772 & 0.2071 & 0.2620 & 0.2077 & 0.2485 & 0.2053 & 0.3928 & 0.3388 \\
15 & Equidistant & 0.2746 & 0.2024 & 0.2628 & 0.2032 & 0.2490 & 0.2047 & 0.3872 & 0.3373 \\
15 & Quantile & 0.2556 & 0.2040 & 0.2510 & 0.2015 & 0.2466 & 0.2052 & 0.3884 & 0.3385 \\
16 & Equidistant & 0.2621 & 0.2018 & 0.2577 & 0.2010 & 0.2475 & 0.2054 & 0.3861 & 0.3386 \\
16 & Quantile & 0.2855 & 0.2098 & 0.2686 & 0.2079 & 0.2542 & 0.2033 & 0.3858 & 0.3374 \\
17 & Equidistant & 0.2645 & 0.2022 & 0.2548 & 0.2022 & 0.2480 & 0.2051 & 0.3788 & 0.3445 \\
17 & Quantile & 0.2622 & 0.2042 & 0.2518 & 0.2009 & 0.2500 & \textbf{0.2029} & 0.3895 & 0.3384 \\
18 & Equidistant & 0.2629 & 0.2010 & 0.2573 & 0.2010 & 0.2495 & 0.2050 & 0.3871 & 0.3388 \\
18 & Quantile & 0.2846 & 0.2069 & 0.2704 & 0.2076 & 0.2538 & 0.2042 & 0.3846 & 0.3382 \\
\botrule
\end{tabular*}
\footnotetext{SA: standalone spline-based method; RR: RR-enhanced variant of the same method.}
\end{table}

Considering the results for all four datasets, including those reported in Appendix~\ref{app:knot-sensitivity-nonequidistant}, several dataset-specific patterns emerge.

As in the equidistant observation-grid scenario, the number of inner knots has a substantial effect on reconstruction accuracy, particularly when only a small number of knots is used. The magnitude and shape of this dependence vary across datasets and methods. For Datasets~1 and~2, several of the standard P-spline and MESM formulations show relatively large reconstruction errors for small to moderate numbers of knots, followed by a marked improvement as the basis becomes more flexible. In contrast, the performance for Dataset~3 stabilizes relatively early, with only small changes once approximately six inner knots are available. A similar stabilization is observed for Dataset~4 after a moderate number of knots.

The comparison of equally spaced and quantile-based knot sequences does not reveal a systematic advantage of adapting the knot locations to the non-uniform observation grid. Depending on the dataset, method, and number of knots, quantile-based placement can either improve or deteriorate the reconstruction, and the differences often become relatively small once a sufficiently flexible basis is used. This agrees with the illustrative reconstructions in Figure~\ref{fig:illustrative_reconstruction_knots_nonuniform}, where the fitted curves obtained from the two knot-placement strategies were visually very similar for $10$ inner knots.

For Dataset~1, the best overall reconstruction performance is obtained by RR + MESM with equally spaced knots. Quantile-based placement gives the best result for some individual methods, but does not improve upon the overall best configuration.

For Dataset~2, the best overall result is obtained by RR + TS MESM with equally spaced knots. The best RR-enhanced P-spline and MESM specifications are also based on equally spaced knots, whereas quantile-based placement performs best for several standalone methods.

Dataset~3 shows a different pattern. The best overall result is obtained by the standalone TS MESM with equally spaced knots. Reconstruction performance also stabilizes with relatively few inner knots, and the differences between the two knot-placement strategies are generally small. In this case, adding the preliminary RR reconstruction does not improve upon the best standalone specification.

For Dataset~4, the best overall performance is again obtained by RR + TS MESM with equally spaced knots. The best RR + P-spline and RR + MESM specifications also use equally spaced knots. Overall, quantile-based placement does not provide a clear advantage for this dataset.

Overall, the results indicate that knot placement and spline basis complexity should be considered jointly rather than treating either aspect in isolation. Quantile-based placement can improve reconstruction for particular methods and knot numbers, but it does not provide a uniform advantage under the non-equidistant observation grid. Notably, the globally best configuration for each of the four datasets is obtained using equally spaced knots, although the preferred number of inner knots and reconstruction method differ substantially across the underlying functional structures. These results therefore support selecting the reconstruction method, knot placement, and number of inner knots jointly for each dataset rather than imposing a common spline specification across all functional structures. In practice, this joint selection could be guided by blockwise cross-validation, in which contiguous segments of observed trajectories are temporarily withheld and candidate configurations are compared based on their reconstruction errors on the withheld observations. A similar validation principle is employed in the real-data application in Section~\ref{sec:real_data_application}.

Although reconstruction performance was summarized primarily by the median RMSE, we also examined the between-trajectory variability of the curve-specific errors; the corresponding interquartile ranges are reported in Appendix~\ref{app:rmse-variability}. For most methods and configurations, the errors remained concentrated around the median. However, rare errors several orders of magnitude larger than the typical values were observed for the standalone P-spline. Inspection of the corresponding trajectories showed that these cases were associated predominantly with missing blocks at or near the beginning or end of the domain, where reconstruction requires extrapolation rather than interpolation and the P-spline fit may become unstable. Comparable extreme errors were not observed for the MESM-based methods or the RR-enhanced variants.

%%%%%%%%%%%%%%%%%%%%%%%%%%%%%%%%%%%%%%%%%%%%%%%%%%%%%%%%%%%%%%%

\subsection{Comparison of the best-performing configurations}

%%%%%%%%%%%%%%%%%%%%%%%%%%%%%%%%%%%%%%%%%%%%%%%%%%%%%%%%%%%%%%%

We conclude the simulation results by comparing the best-performing  configurations selected under the two observation-grid scenarios. For each dataset and observation grid, the preferred configuration was defined as the combination of reconstruction method and number of inner knots yielding the lowest median RMSE across the affected trajectories. For the non-equidistant observation grid, the selection additionally included the choice between equally spaced and quantile-based knot sequences.

\begin{figure}[h]
    \centering
    \includegraphics[width=\textwidth]{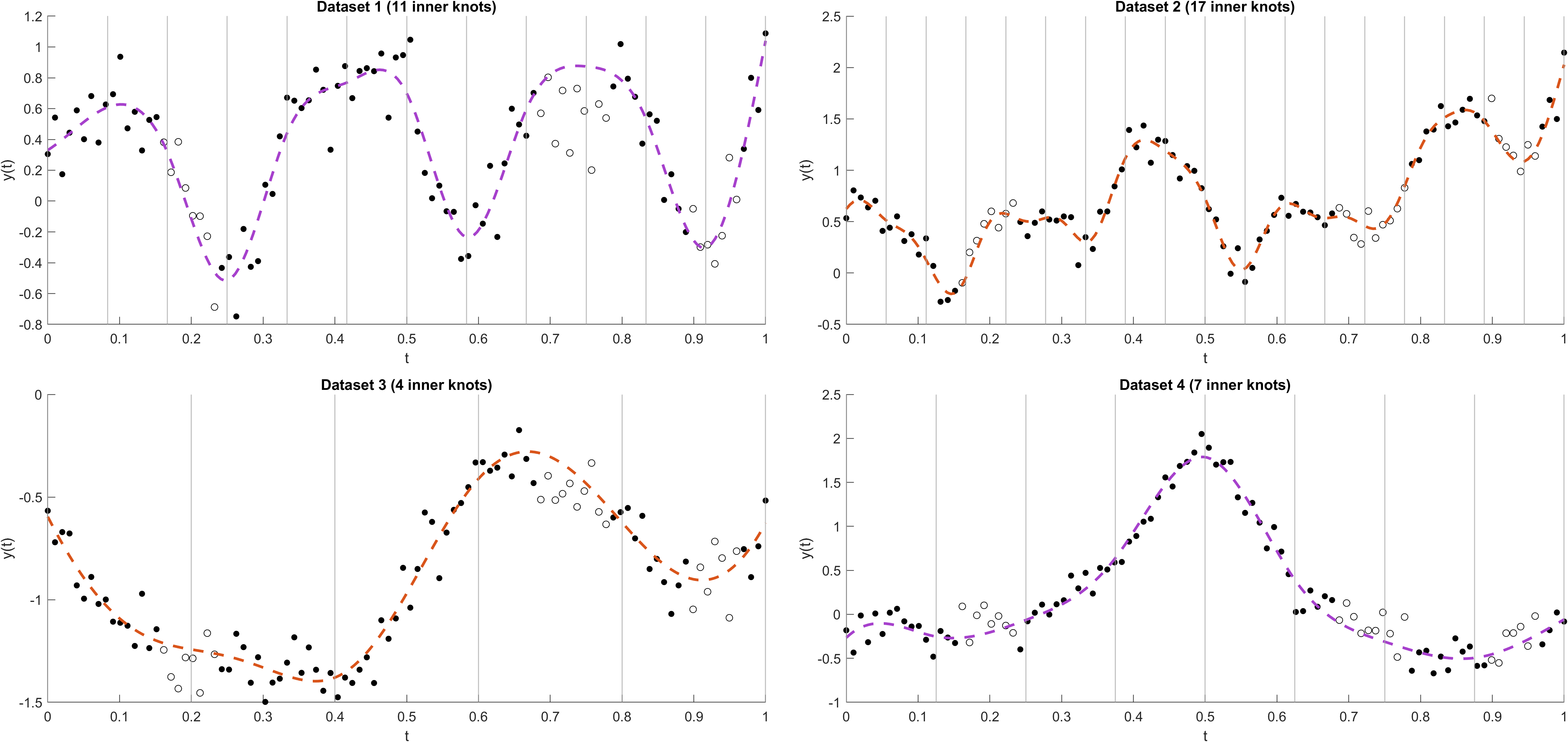}
    \caption{Illustrative reconstructions obtained using the best-performing configuration for each simulated dataset under the equidistant observation-grid scenario. The selected configurations are RR + MESM with $11$ inner knots for Dataset~1, RR + TS MESM with $17$ inner knots for Dataset~2, RR + TS MESM with $4$ inner knots for Dataset~3, and RR + MESM with $7$ inner knots for Dataset~4. Observed values are shown as filled black dots, while artificially removed values are shown as open circles. Purple and red dashed lines show the selected RR-enhanced MESM and TS MESM reconstructions, respectively. Vertical lines indicate the locations of the equally spaced inner knots.}\label{fig:best_reconstructions_equidistant}
\end{figure}

\begin{figure}[h]
    \centering
    \includegraphics[width=\textwidth]{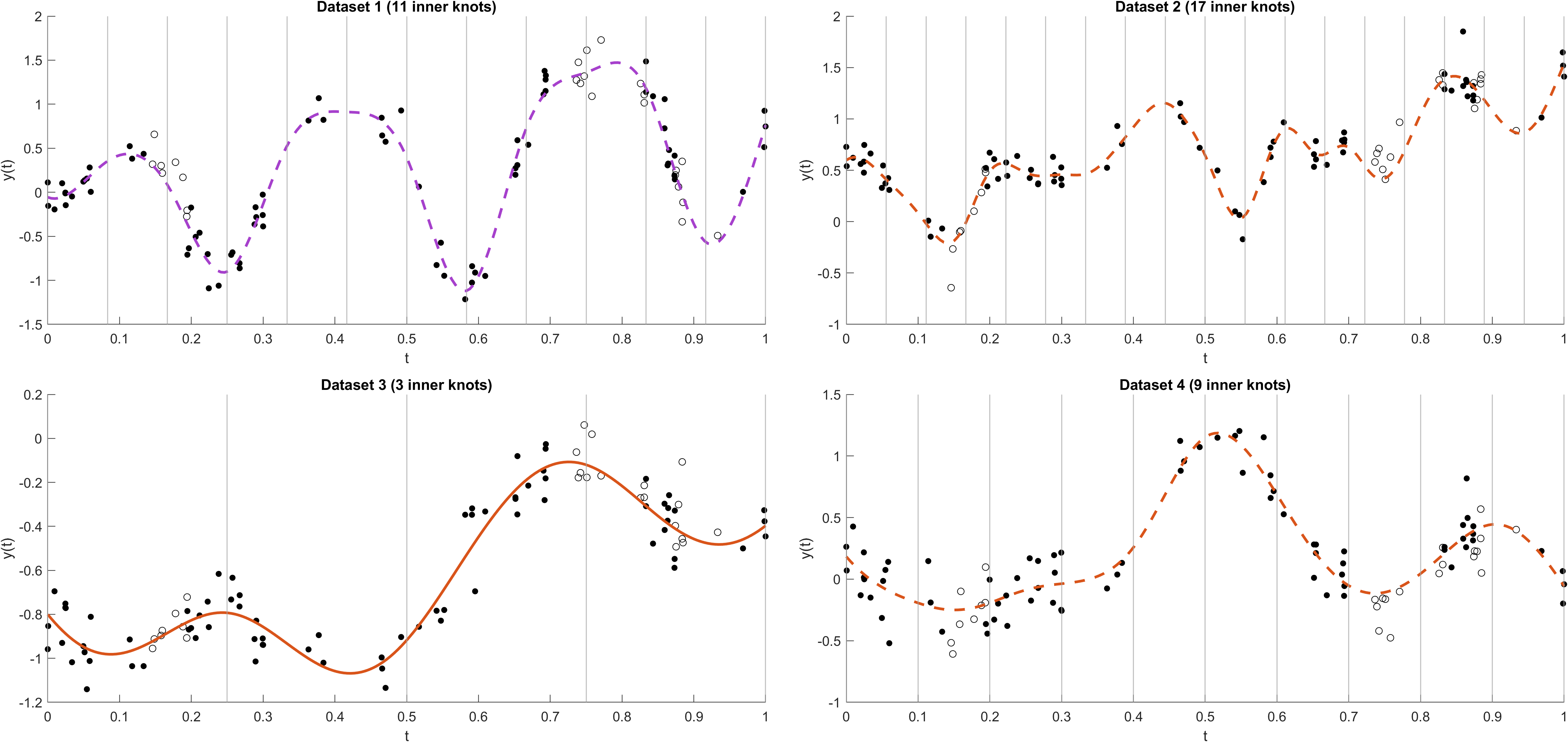}
    \caption{Illustrative reconstructions obtained using the best-performing configuration for each simulated dataset under the non-equidistant observation-grid scenario. The selected configurations are RR + MESM with $11$ equally spaced inner knots for Dataset~1, RR + TS MESM with $17$ equally spaced inner knots for Dataset~2, TS MESM with $3$ equally spaced inner knots for Dataset~3, and RR + TS MESM with $9$ equally spaced inner knots for Dataset~4. Observed values are shown as filled black dots, while artificially removed values are shown as open circles. Colors identify the spline-based reconstruction method: MESM (purple) and TS MESM (red). Solid lines denote standalone reconstructions, whereas dashed lines denote RR-enhanced reconstructions. Vertical lines indicate the locations of the equally spaced inner knots.}\label{fig:best_reconstructions_nonequidistant}
\end{figure}

Figures~\ref{fig:best_reconstructions_equidistant} and~\ref{fig:best_reconstructions_nonequidistant} illustrate the selected configurations on representative partially observed trajectories under the equidistant and non-equidistant observation-grid scenarios, respectively. The figures provide a qualitative illustration of the configurations identified from the sample-level RMSE comparison; the model selection itself is based on the median reconstruction error across all affected trajectories rather than on the individual curves displayed here.

The comparison reveals both stable and dataset-specific aspects of the model selection. For Datasets~1 and~2, the same reconstruction method and the same number of inner knots are selected under both observation-grid scenarios. Dataset~1 is best reconstructed by RR + MESM with $11$ inner knots, whereas Dataset~2 favors RR + TS MESM with $17$ inner knots. This stability suggests that, for the oscillatory structures represented by these datasets, the selected model specification is relatively insensitive to whether the observation locations are regularly or irregularly spaced.

A different pattern is observed for Datasets~3 and~4. For Dataset~3, RR + TS MESM with $4$ inner knots is selected under the equidistant observation grid, whereas the standalone TS MESM with $3$ inner knots provides the lowest median RMSE under the non-equidistant grid. Thus, for this smooth non-periodic structure, a relatively low-dimensional spline representation is sufficient in both scenarios, but the preliminary RR reconstruction is not selected under irregular observation spacing. For Dataset~4, the preferred method changes from RR + MESM with $7$ inner knots under the equidistant grid to RR + TS MESM with $9$ inner knots under the non-equidistant grid, suggesting greater sensitivity of the selected reconstruction specification to the observation-grid scenario for this dataset.

Another notable result concerns knot placement under the non-equidistant observation grid. Although quantile-based knot sequences were introduced to adapt the spline basis to the non-uniform distribution of observation points, none of the four dataset-specific global minima is obtained using quantile-based knots. Instead, all selected configurations use equally spaced knots. Thus, within the present simulation design, adapting the knot locations to the empirical observation-point distribution does not provide a systematic reconstruction advantage.

Overall, no single spline-based reconstruction specification performs best across all functional structures. The preferred basis complexity varies substantially between datasets, from only a few inner knots for the smooth structure of Dataset~3 to considerably richer spline bases for the oscillatory Datasets~1 and~2. RR-enhanced approaches are selected in seven of the eight dataset-by-grid comparisons, indicating that the preliminary ridge reconstruction step can be beneficial in many of the considered settings. The only exception is Dataset~3 under the non-equidistant observation grid, where the standalone TS MESM achieves the lowest median RMSE. These findings highlight the importance of adapting the reconstruction method and spline basis complexity to the underlying functional structure rather than imposing a common specification across datasets.

%%%%%%%%%%%%%%%%%%%%%%%%%%%%%%%%%%%%%%%%%%%%%%%%%%%%%%%%%%%%%%%

\section{Real data application}
\label{sec:real_data_application}

%%%%%%%%%%%%%%%%%%%%%%%%%%%%%%%%%%%%%%%%%%%%%%%%%%%%%%%%%%%%%%%

To further evaluate the proposed reconstruction framework under realistic conditions, the methodology was applied to real accelerometry (ACC) data containing partially observed activity trajectories. In contrast to the simulation study, the real data application allows assessment of the proposed approaches in the presence of naturally occurring temporal variability, heterogeneous activity patterns, and realistic missingness structures.

Accelerometry recordings represent a particularly suitable application domain for partially observed functional data analysis. The trajectories typically exhibit smooth temporal evolution together with repeated daily patterns, localized activity peaks, and substantial variability between subjects. Although missing observations are not necessarily frequent, they may arise due to device removal, technical failures, or invalid recording periods. When present, such missingness can occur in contiguous intervals of varying lengths, providing a relevant setting for evaluating trajectory reconstruction methods.

The real-data analysis was organized in two complementary stages. First, a semi-synthetic validation experiment was constructed from fully observed ACC trajectories by artificially removing selected intervals. Because the original observations remained available, this stage provides an objective criterion for comparing reconstruction methods and selecting the spline basis complexity. Second, the selected reconstruction procedure was applied to naturally occurring missing intervals in the ACC data, for which the underlying true values are unavailable.

%%%%%%%%%%%%%%%%%%%%%%%%%%%%%%%%%%%%%%%%%%%%%%%%%%%%%%%%%%%%%%%

\subsection{ACC data and validation design}
\label{sub:acc}

%%%%%%%%%%%%%%%%%%%%%%%%%%%%%%%%%%%%%%%%%%%%%%%%%%%%%%%%%%%%%%%

\begin{figure}[h]
    \centering
    \includegraphics[width=\textwidth]{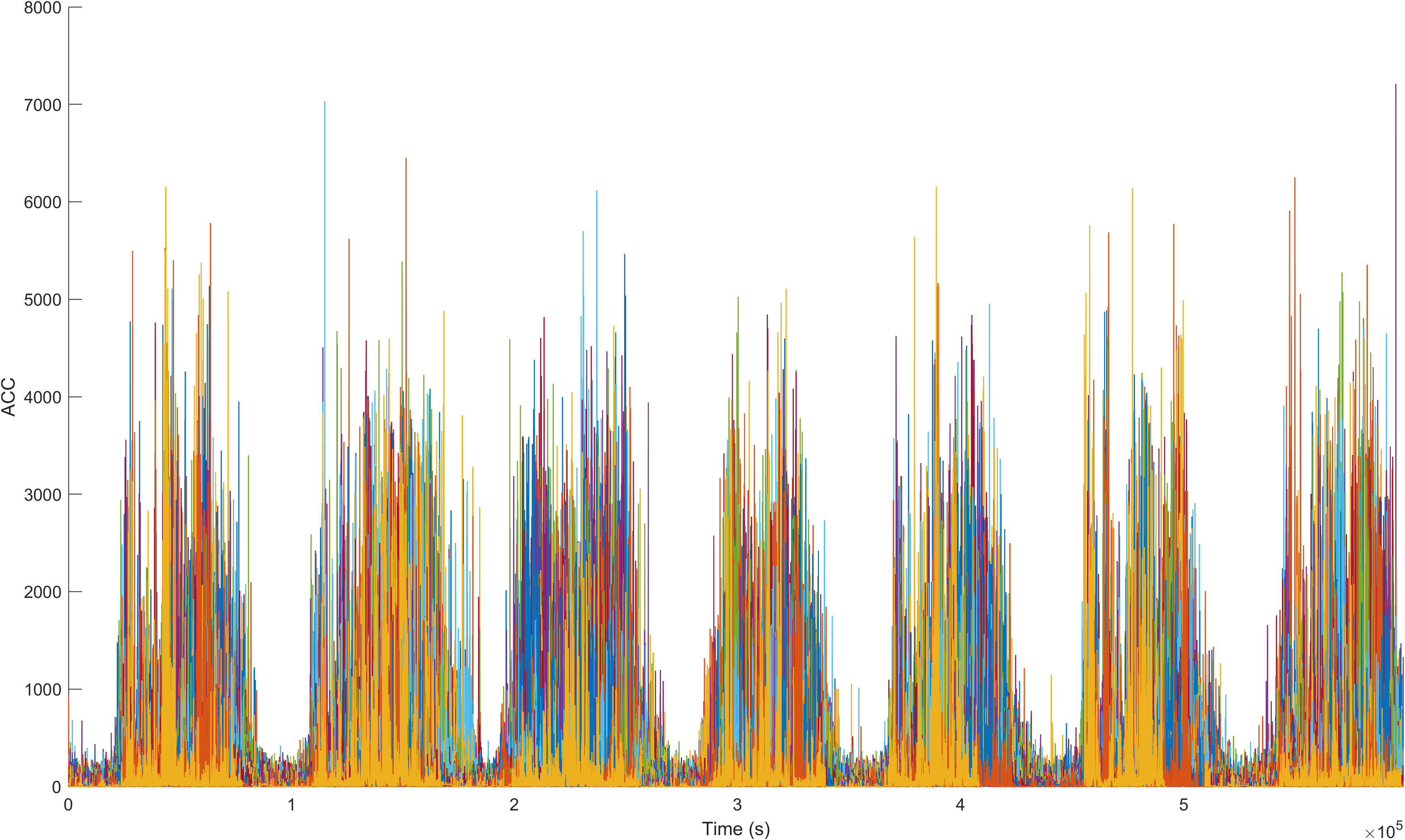}
    \caption{Overview of the original ACC trajectories before downsampling. The figure illustrates the overall variability of the recordings and the presence of occasional pronounced local activity peaks.}
    \label{fig:real_acc_trajectories}
\end{figure}

The original recordings contained 119,700 time points per trajectory, sampled every 5 seconds over approximately one week, with the actual time shifted so that each trajectory started at time zero. The observed ACC values ranged from 0 to approximately 7,200. Figure~\ref{fig:real_acc_trajectories} provides an overview of the original trajectories and illustrates the substantial variability between individual curves, repeated periods of low activity, and occasional pronounced activity peaks.

To reduce the dimensionality of the data and obtain a common grid suitable for the subsequent functional analysis, the trajectories were downsampled. The original observations were divided into non-overlapping blocks of 100 consecutive measurements, and the middle observation from each block was retained. Since the original sampling interval was 5 seconds, the resulting observations were spaced 500 seconds apart. After downsampling, each trajectory contained 1,197 observation points.

\begin{figure}[h]
    \centering
    \includegraphics[width=\textwidth]{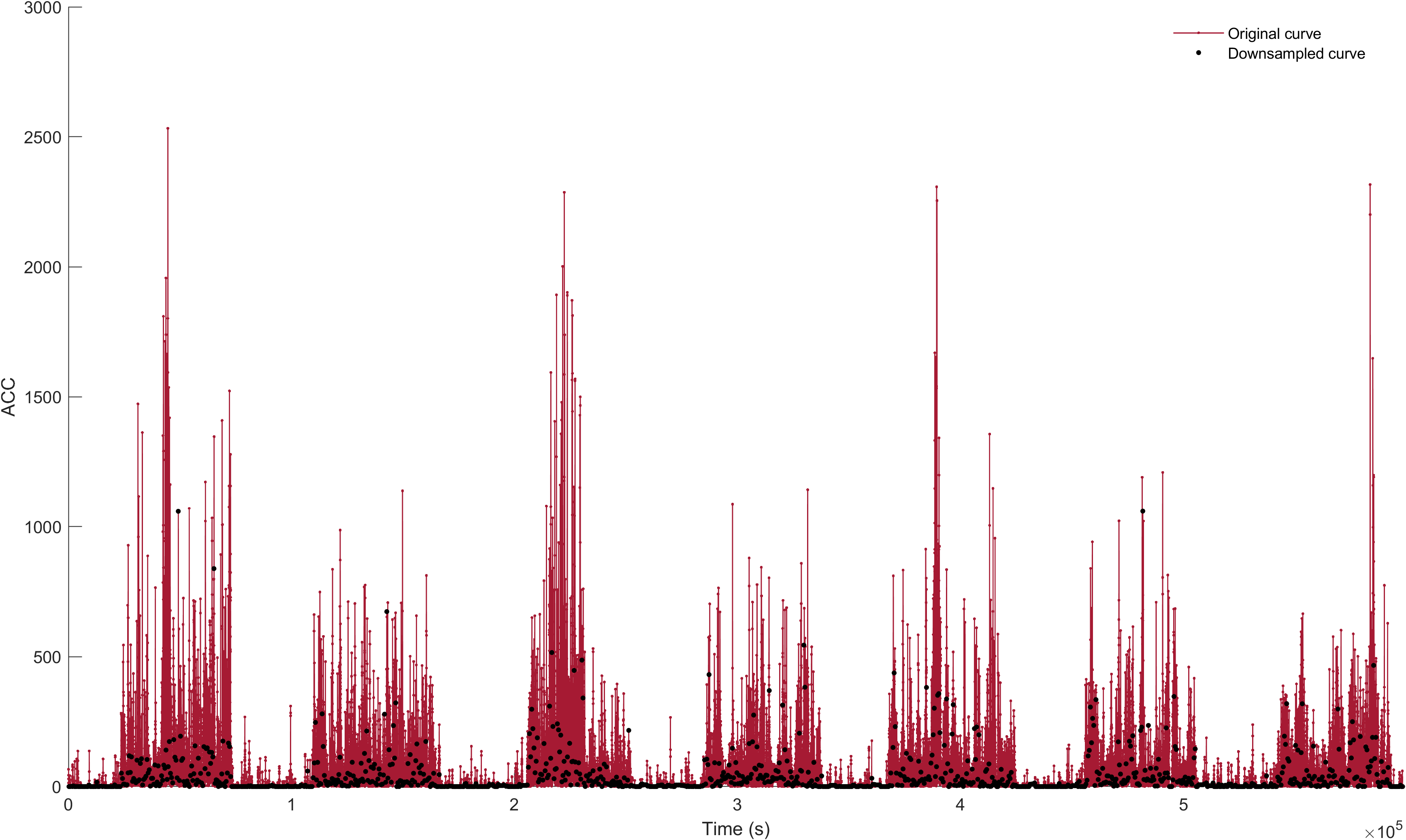}
    \caption{Illustration of the downsampling procedure for one representative ACC trajectory. The original high-resolution trajectory is shown by the colored line, while black points denote the observations retained after downsampling.}
    \label{fig:real_data_downsampling}
\end{figure}

Figure~\ref{fig:real_data_downsampling} illustrates the effect of the downsampling procedure for one representative trajectory. The reduced representation preserves the main temporal structure of the original recording while substantially decreasing the number of observations.

The downsampling procedure resulted in a common equidistant observation grid, which was used throughout the real-data analysis. Consequently, only equally spaced inner knots were considered for the spline-based methods in this part of the study. Since ACC is a non-negative measure, negative reconstructed values do not have a meaningful physical interpretation. This property is taken into account in the subsequent reconstruction analysis.

After downsampling, the ACC dataset contained 213 trajectories, of which 64 (30\%) were fully observed and 149 (70\%) contained at least one missing segment. Since some trajectories are fully observed, both the mean function and the covariance operator can be estimated over the entire domain, despite the missing observations in the remaining trajectories. Across the partially observed trajectories, the median proportion of missing values was 1.92\%, and the mean proportion was 4.10\%. The overall proportion of missing observations in the downsampled dataset was 2.87\%. Although the amount of missingness was generally low, some trajectories contained substantially larger missing regions, with the maximum missing proportion reaching 45.53\%. Specifically, 15 trajectories (7.04\% of the sample) had more than 10\% missing observations. Among the 149 partially observed trajectories, 60 (40.3\%) contained a single contiguous missing segment, whereas 89 (59.7\%) contained multiple missing segments. The median number of missing segments per incomplete trajectory was two.

\begin{figure}[h]
    \centering
    \includegraphics[width=\textwidth]{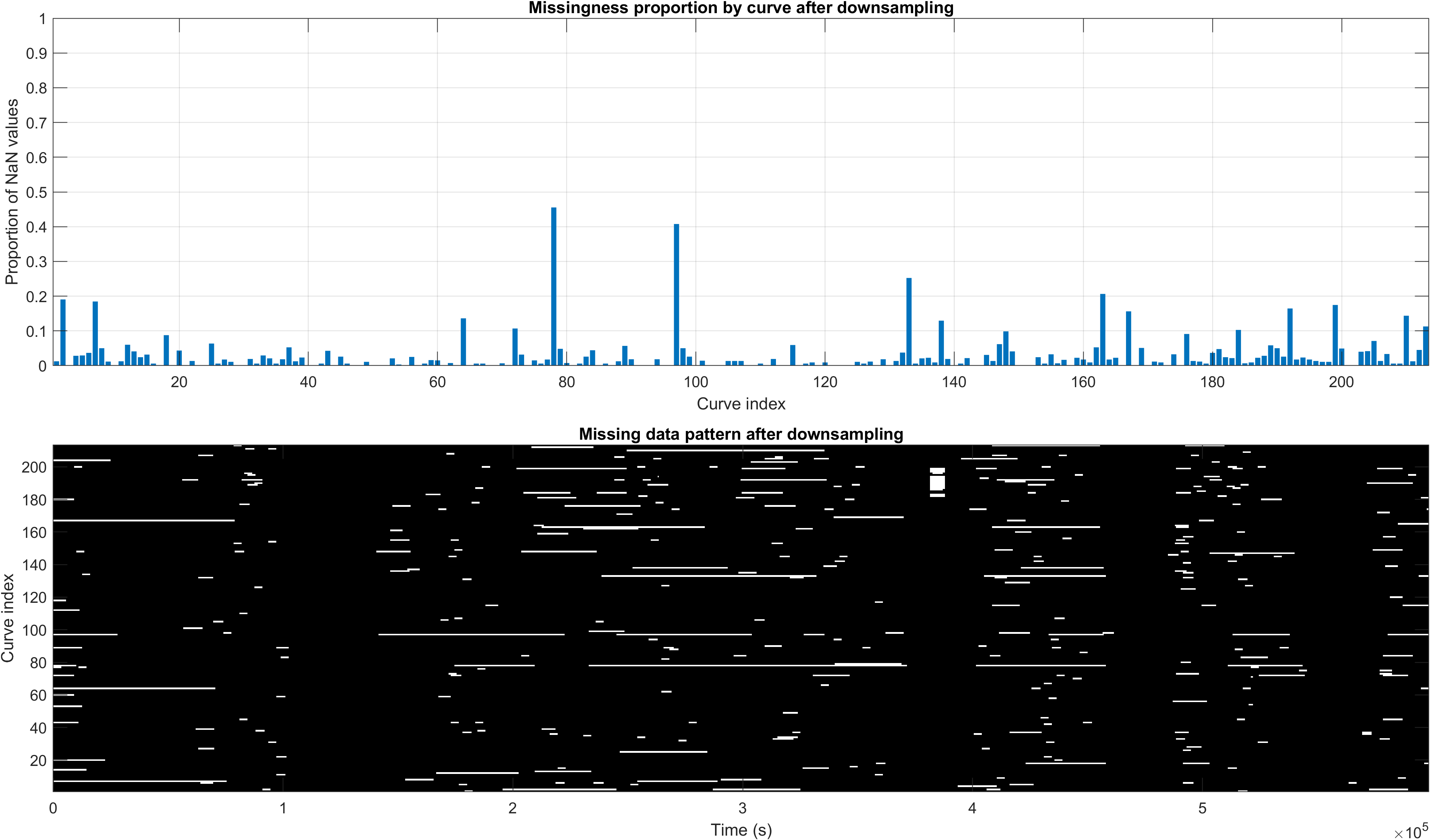}
    \caption{Missingness structure of the ACC trajectories after downsampling. The upper panel shows the proportion of missing observations for each trajectory. The lower panel displays the temporal distribution of missing values across trajectories, with white segments indicating missing observations and black regions corresponding to observed values.}
    \label{fig:real_data_missingness}
\end{figure}

Figure~\ref{fig:real_data_missingness} summarizes the missingness structure of the downsampled ACC data. The upper panel shows the proportion of missing observations for each trajectory, while the lower panel displays the temporal distribution of missing values across all curves.

Since the true values within naturally missing intervals are unavailable, reconstruction accuracy cannot be assessed directly on these segments. We therefore constructed a semi-synthetic validation sample from fully observed ACC trajectories by artificially removing selected intervals while retaining the original observations for evaluation.

Ten complete trajectories were randomly selected from the 64 fully observed curves in the downsampled dataset. This subset was used as a practical validation sample for the extensive comparison of reconstruction methods and spline-basis specifications. For each curve, between one and four non-overlapping missing blocks were generated. The length of each block ranged from 5\% to 10\% of the observation grid, and the total proportion of artificially removed observations was constrained to lie between 10\% and 40\% of the trajectory. Missing blocks were allowed to occur both within the interior of the observation domain and at its boundaries.

The artificial masking scheme was designed to provide a challenging reconstruction setting while retaining selected features of the missingness observed in the real data. In particular, multiple missing blocks and gaps at the boundaries were allowed. The artificially generated gaps were generally larger than those occurring naturally, resulting in a more demanding reconstruction problem.

\begin{figure}[h]
    \centering
    \includegraphics[width=\textwidth]{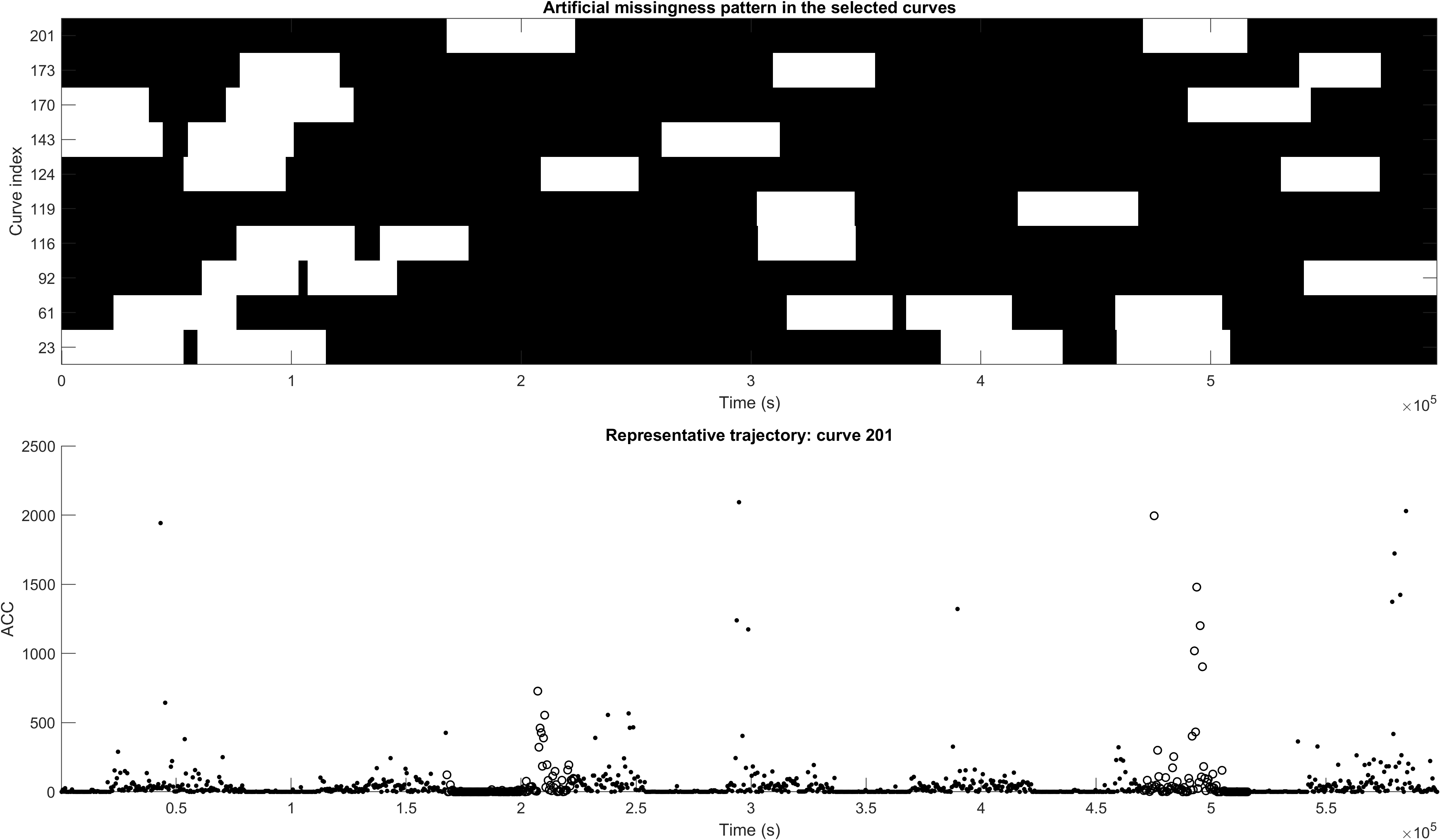}
    \caption{Semi-synthetic validation sample based on ten fully observed ACC trajectories. The upper panel shows the artificial missingness pattern for the selected curves, with white regions indicating artificially removed intervals and black regions corresponding to retained observations. The lower panel shows one representative trajectory, where black filled points denote observed values used for model fitting and open circles indicate artificially hidden observations retained only for evaluation.}
    \label{fig:semi_synthetic_masking}
\end{figure}

Figure~\ref{fig:semi_synthetic_masking} summarizes the resulting semi-synthetic validation sample. The upper panel shows the artificial missingness pattern for all ten selected trajectories, with white regions indicating artificially removed intervals and black regions corresponding to observations retained for model fitting. The lower panel illustrates one representative trajectory in more detail. Observed values are shown as black points, while open circles denote the artificially hidden observations. These hidden values were not used during model fitting and were retained only for the subsequent evaluation of reconstruction accuracy.

The same artificial missingness masks were used for all reconstruction methods to ensure a direct comparison of their performance. Reconstruction accuracy was subsequently evaluated only over the artificially removed observations for which the original ACC values were known.

%%%%%%%%%%%%%%%%%%%%%%%%%%%%%%%%%%%%%%%%%%%%%%%%%%%%%%%%%%%%%%%

\subsection{Non-negative reconstruction}

%%%%%%%%%%%%%%%%%%%%%%%%%%%%%%%%%%%%%%%%%%%%%%%%%%%%%%%%%%%%%%%

As discussed in Section~\ref{sec:constraints}, additional constraints can be incorporated into the reconstruction procedure when the range of admissible values is known in advance. In the present application, ACC is a non-negative measure, and reconstructed values below zero therefore have no meaningful physical interpretation. Moreover, the observed trajectories contain many exact zeros, making a logarithmic transformation unsuitable without introducing an arbitrary offset.

Although the standalone smoothing methods generally follow the observed activity pattern, the unconstrained fits may locally fall below zero, particularly within missing intervals or in regions with low activity levels. To account for the non-negative nature of the ACC measurements, constrained variants of the smoothing methods were therefore considered, ensuring that the final fitted trajectories remained within the physically meaningful non-negative range. Imposing this constraint restricts the set of admissible solutions and may make the corresponding optimization problem more difficult. Consequently, for some trajectories or parameter settings, a feasible solution satisfying the imposed constraint may not be obtained.

For this illustrative comparison, cubic splines with a second-order difference penalty and 28 equally spaced inner knots were used. The choice of 28 inner knots was made solely for illustration of the effect of the non-negativity constraint and is not intended to represent an optimal basis specification. For the periodic MESM, the period was fixed at 24 hours to reflect the daily activity cycle. The influence of spline basis complexity is investigated systematically in Section~5.3.

\begin{figure}[h]
    \centering
    \includegraphics[width=\textwidth]{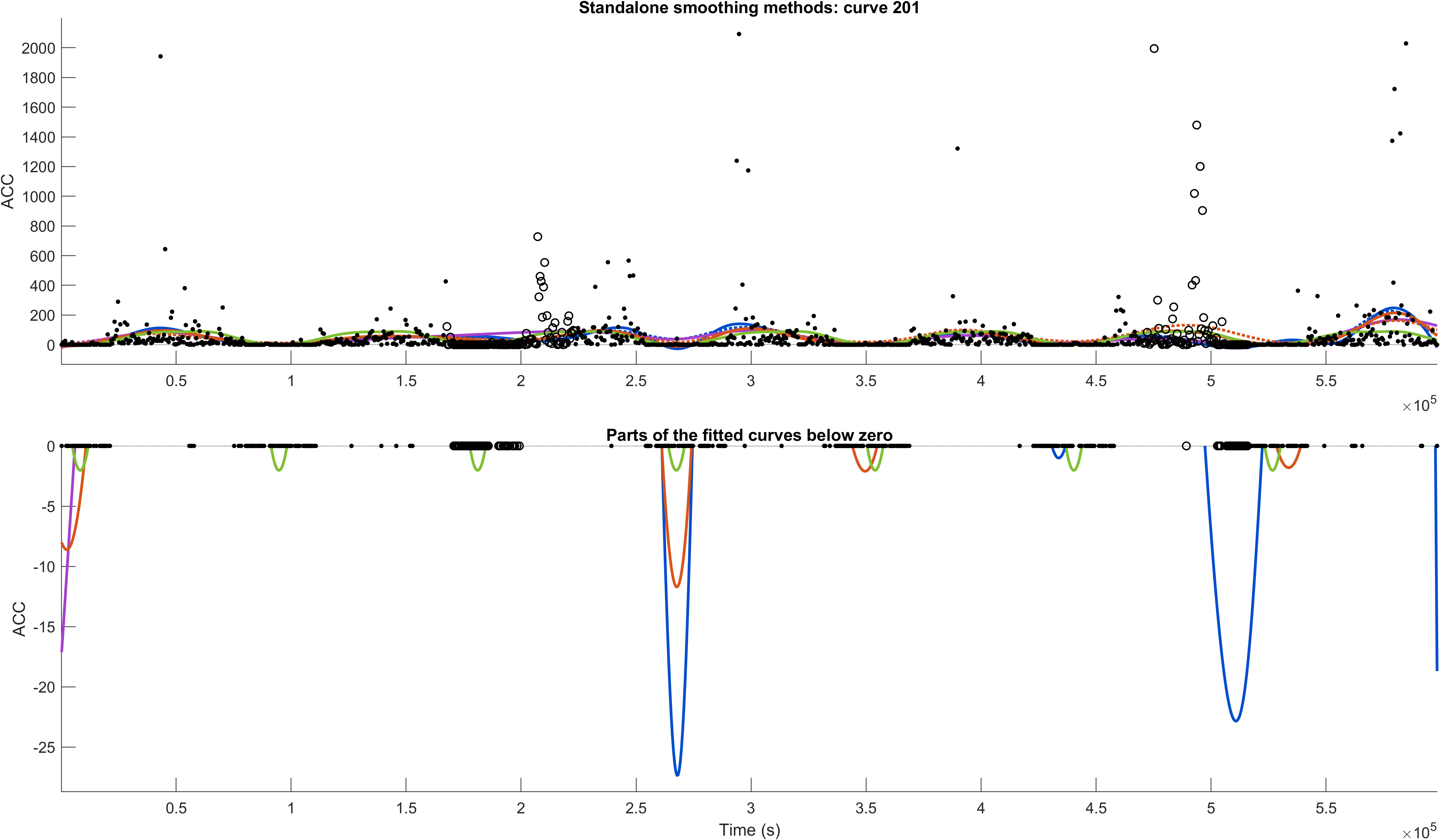}
    \caption{Comparison of unconstrained and non-negative standalone smoothing methods for one representative semi-synthetic ACC trajectory. The upper panel shows the fitted trajectories together with the observed values (filled black points) and artificially hidden values (open circles). Colors identify the smoothing methods: P-spline (blue), MESM (purple), TS MESM (red), and periodic MESM (green). Solid lines represent the unconstrained fits, whereas dotted lines represent the corresponding non-negative variants. The lower panel shows only those parts of the unconstrained fitted curves that fall below zero, using the same method-specific colors. The non-negative variants enforce the admissible range of the ACC measurements as described in Section~\ref{sec:constraints}.}
\label{fig:nonnegative_reconstruction}
\end{figure}

Figure~\ref{fig:nonnegative_reconstruction} illustrates the effect of this constraint for one representative semi-synthetic trajectory.

The example shows that negative fitted values can occur for some of the unconstrained smoothing methods, while the corresponding constrained variants remain within the physically meaningful range. The constraint primarily affects regions in which the unconstrained fit would otherwise become negative.

%%%%%%%%%%%%%%%%%%%%%%%%%%%%%%%%%%%%%%%%%%%%%%%%%%%%%%%%%%%%%%%

\subsection{Selection of spline basis complexity}
\label{sec:acc-spline-complexity}

%%%%%%%%%%%%%%%%%%%%%%%%%%%%%%%%%%%%%%%%%%%%%%%%%%%%%%%%%%%%%%%

The real ACC trajectories were observed on a common equidistant grid after downsampling. Therefore, only equally spaced inner knots were considered in the spline-based reconstruction methods. To assess the effect of spline basis complexity, the number of inner knots was varied from 1 to 58, and reconstruction performance was evaluated on the semi-synthetic validation sample described in Subsection~\ref{sub:acc}.

In accordance with the non-negativity requirement discussed above, only the non-negative variants of the smoothing methods were considered in this comparison. For each candidate number of inner knots, the reconstruction error was evaluated only on the artificially hidden observations. The performance measure was the root mean squared error (RMSE), computed separately for each of the ten validation trajectories and then summarized by the median across trajectories.

As noted in the previous subsection, imposing the non-negativity constraint can result in cases where no feasible solution is obtained for a given parameter configuration. In the present comparison, this occurred only for the P-spline-based methods at small numbers of inner knots. For the non-negative P-spline, at least one validation trajectory failed for 1--10 inner knots, whereas for the RR-enhanced non-negative P-spline failures occurred for 1, 3--5, and 7--8 inner knots. For larger numbers of inner knots, feasible solutions were obtained for all validation trajectories.

The complete median RMSE results across the considered numbers of inner knots are reported in Appendix~\ref{app:real-data-knot-selection}. The results show that the effect of spline basis complexity differs across methods. For some methods, performance stabilizes over a relatively broad range of knot numbers, whereas for others the reconstruction accuracy is more sensitive to the choice of the spline basis.

Overall, as in the simulation study, the RR-enhanced methods generally achieved lower median RMSE values than their standalone counterparts. This improvement was most pronounced for the non-negative P-spline, where the RR component substantially reduced both the reconstruction error and its variability across different spline basis sizes. A similar, although smaller, improvement was observed for MESM and TS MESM. In contrast, the difference between the non-negative periodic MESM and its RR-enhanced counterpart was very small, indicating that the periodic structure itself already provided a highly effective reconstruction.

The dependence on spline basis complexity also differed considerably across methods. The non-negative periodic MESM, with and without RR, exhibited the lowest and most stable RMSE values over almost the entire range of inner knots. The non-negative TS MESM also stabilized as the number of knots increased, with only minor changes in reconstruction error. By contrast, the standalone non-negative P-spline showed substantial fluctuations and an overall deterioration in performance for larger spline bases. The standalone non-negative MESM likewise displayed a slight increasing trend in RMSE. For the RR-enhanced methods, the RMSE was generally constant or gradually decreasing as the number of inner knots increased, apart from several fluctuations at small knot numbers.

Within the considered range of 1--58 inner knots, the lowest median RMSE was achieved by the RR-enhanced non-negative periodic MESM with 33 inner knots (RMSE 67.9738), closely followed by the corresponding standalone periodic MESM (RMSE 67.9832). The difference between the two periodic specifications is negligible, indicating practically comparable reconstruction accuracy for the standalone and RR-enhanced periodic MESM in this validation setting. The best RR-enhanced non-negative P-spline was obtained with 48 inner knots (RMSE 69.9138), while the standalone non-negative P-spline attained its minimum at 14 inner knots (RMSE 77.2600). For the remaining methods, the optimal numbers of inner knots were 2 for MESM, 16 for RR + MESM, and 6 for both TS MESM and RR + TS MESM.

Although the difference from the standalone periodic MESM was negligible, the RR-enhanced non-negative periodic MESM with 33 inner knots attained the lowest median RMSE within the considered range and was therefore selected for the subsequent reconstruction of naturally missing ACC segments.

The strong performance of the periodic MESM is particularly relevant from the perspective of the ACC data structure. In this model, a single 24-hour activity profile is estimated and then repeated periodically over the entire observation period. Thus, all days are represented by the same underlying daily curve. An important advantage of this construction is that the fitted trajectory remains continuous across day boundaries, so that the end of one day connects smoothly to the beginning of the next. The selected model can therefore be interpreted as describing a typical daily activity pattern that is repeated over successive days while preserving continuity over the full observation domain.

\begin{figure}[h]
\centering
\includegraphics[width=\textwidth]{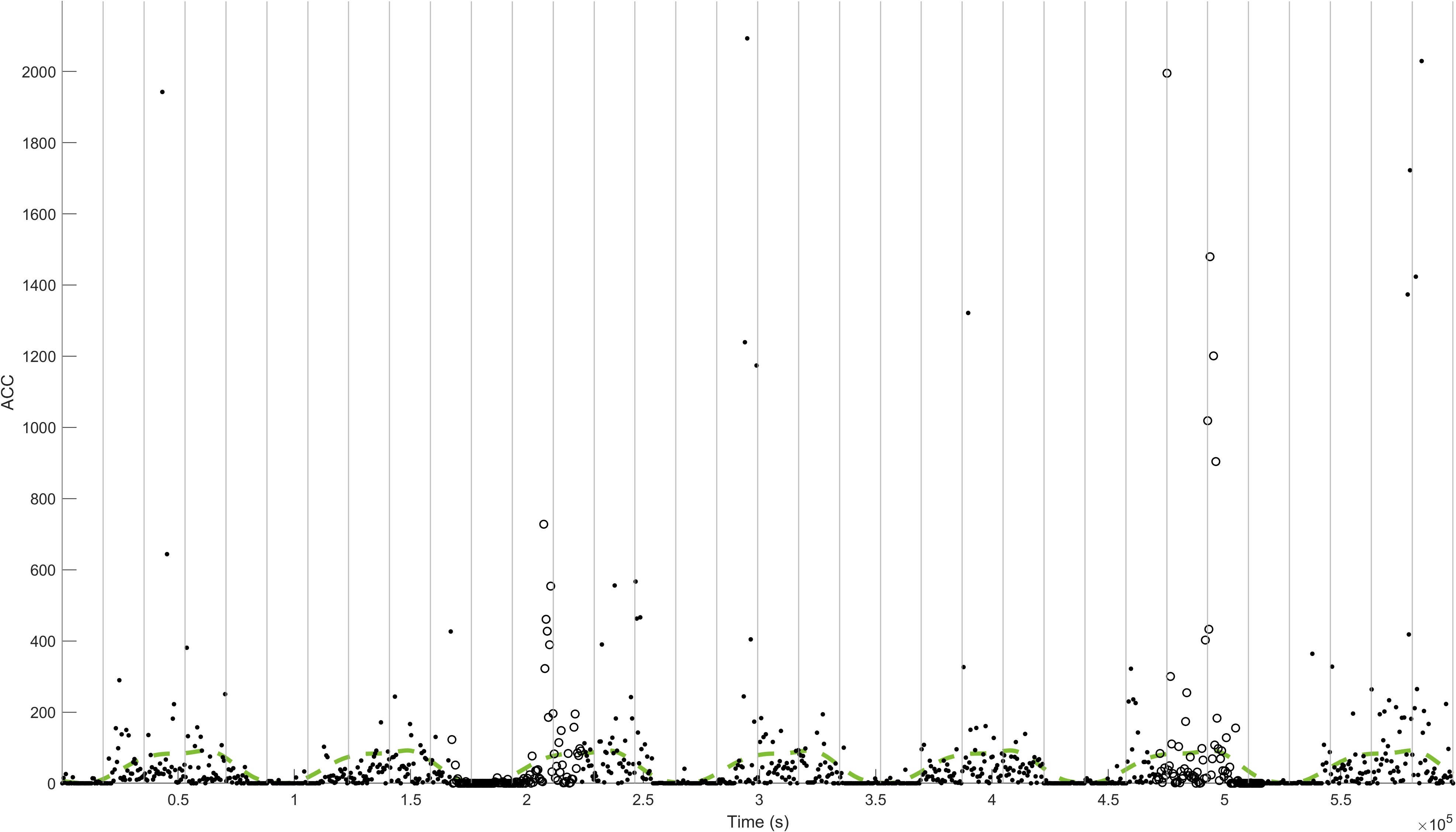}
\caption{Fit of the selected reconstruction method, RR-enhanced non-negative periodic MESM with $33$ inner knots, for one representative semi-synthetic ACC trajectory. Observed values used for model fitting are shown as filled black points, while artificially hidden observations retained for evaluation are shown as open circles. The dashed green curve represents the RR-enhanced fitted reconstruction. Vertical gray lines indicate the locations of the equally spaced inner knots.}
\label{fig:best_selected_method_real_data}
\end{figure}

Figure~\ref{fig:best_selected_method_real_data} illustrates the resulting fit of the selected method with the corresponding number of inner knots for one representative semi-synthetic validation trajectory. The selected reconstruction captures the dominant daily activity pattern while respecting the non-negativity constraint.

%%%%%%%%%%%%%%%%%%%%%%%%%%%%%%%%%%%%%%%%%%%%%%%%%%%%%%%%%%%%%%%

\subsection{Reconstruction of naturally missing ACC segments}

%%%%%%%%%%%%%%%%%%%%%%%%%%%%%%%%%%%%%%%%%%%%%%%%%%%%%%%%%%%%%%%

After selecting the spline basis complexity on the semi-synthetic validation sample, the final reconstruction procedure was applied to the naturally occurring missing intervals in the downsampled ACC trajectories. In contrast to the semi-synthetic experiment, the true values within these intervals are unknown and the reconstruction accuracy therefore cannot be assessed directly.

Because the selected model represents the trajectory through a repeated 24-hour activity profile, the reconstruction of a missing interval is informed by the corresponding parts of the daily cycle observed on the remaining days.

Figure~16 illustrates the reconstruction obtained for the first 20 trajectories containing naturally occurring missing segments using the selected model configuration. The reconstructed trajectories remain within the admissible non-negative range and provide smooth estimates across the naturally missing regions.

\begin{figure}[h]
\centering
\includegraphics[width=\textwidth]{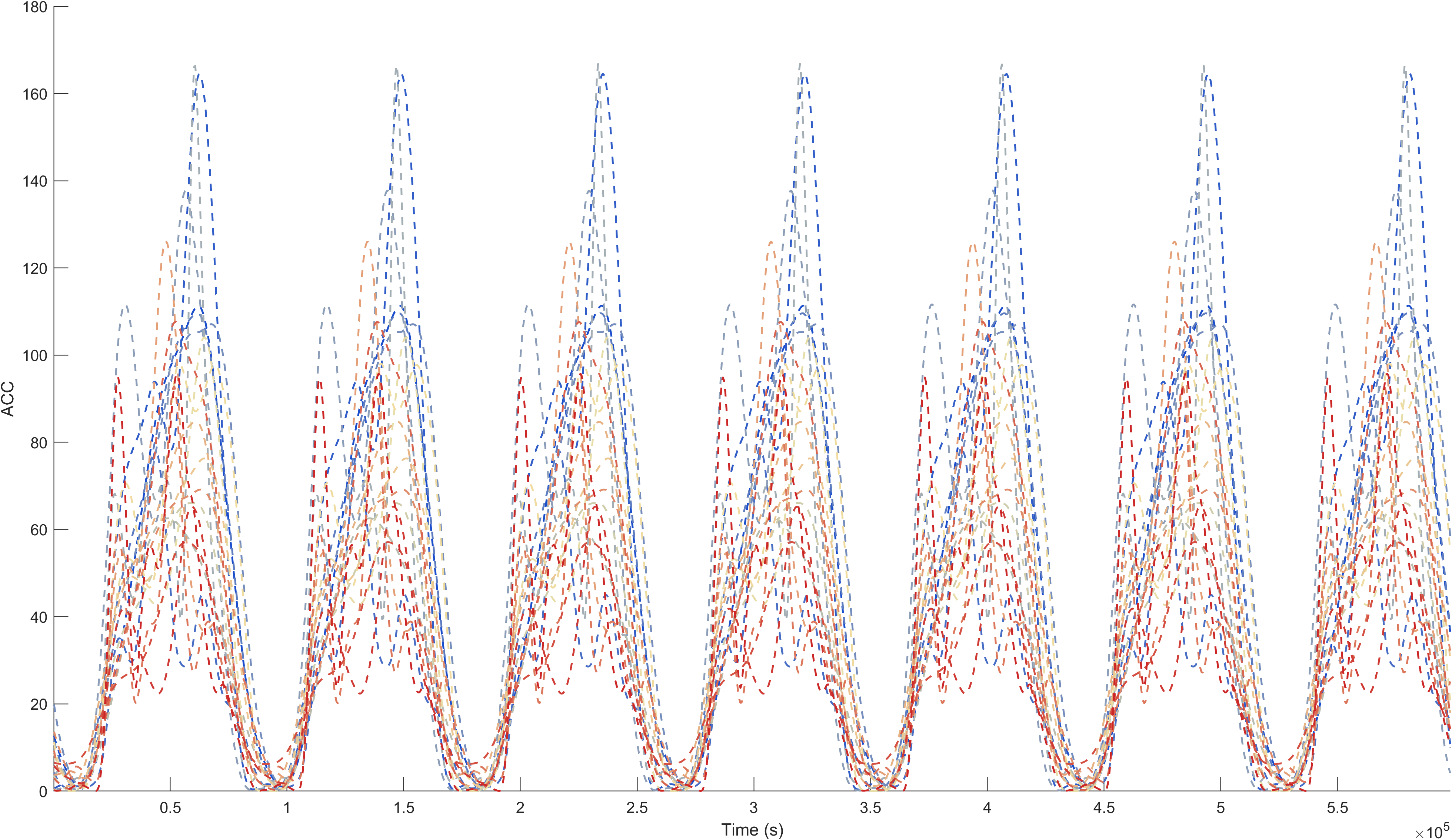}
\caption{Reconstructed ACC trajectories for the first 20 curves containing naturally occurring missing segments, obtained using the selected RR-enhanced non-negative periodic MESM with $33$ inner knots. The dashed curves represent the reconstructed trajectories, while the different colors are used only to distinguish the individual curves. Owing to the periodic construction of the model, the estimated daily activity profiles are repeated over successive days while remaining continuous across day boundaries.}
\label{fig:real_missing_reconstruction}
\end{figure}

The real-data application complements the simulation study by demonstrating the proposed reconstruction framework on ACC trajectories with naturally occurring missingness. The semi-synthetic validation sample allowed the model configuration to be selected using known reference values, while the final application showed how the selected non-negative periodic reconstruction can be used when the true values in the missing regions are unavailable.

Overall, the results illustrate the practical applicability of the proposed framework to partially observed ACC trajectories and highlight the importance of incorporating both structural constraints and data-driven spline basis selection.

%%%%%%%%%%%%%%%%%%%%%%%%%%%%%%%%%%%%%%%%%%%%%%%%%%%%%%%%%%%%%%%

\section{Discussion}
\label{sec:discussion}

%%%%%%%%%%%%%%%%%%%%%%%%%%%%%%%%%%%%%%%%%%%%%%%%%%%%%%%%%%%%%%%

The results of this study show that combining ridge reconstruction with spline-based smoothing can improve the reconstruction of partially observed functional trajectories. The main advantage of the proposed two-stage approach is that the two components contribute different types of information. RR uses the mean and covariance structure estimated from the whole functional sample, while the spline-based model provides a smooth functional representation and can incorporate specific structural properties of the trajectories. The reliability weights further allow the reconstructed values to contribute according to their estimated uncertainty.

The simulation study shows that the benefit of the preliminary RR step depends on the underlying functional structure. RR-enhanced approaches were selected in seven of the eight dataset-by-grid comparisons. More generally, the RR-enhanced methods often yielded substantially lower reconstruction errors than their standalone counterparts, while in cases where no improvement was achieved, the errors were typically comparable. These findings suggest that incorporating preliminary RR is a robust choice within the investigated settings. The improvement was particularly relevant for trajectories containing oscillatory or localized features that may be difficult to recover from the observed part of an individual trajectory alone. In such settings, information borrowed from the remaining trajectories helps to recover structure inside the missing regions before the final smoothing step.

At the same time, the magnitude of the improvement provided by RR depends on the underlying functional structure. For Dataset~3 under the non-equidistant observation grid, the standalone TS MESM achieved the lowest median RMSE. This dataset has a relatively smooth non-periodic structure, which can be represented accurately using only a small number of inner knots. In this setting, the standalone spline model was already able to recover the missing regions with high accuracy, leaving only limited room for further improvement through the preliminary RR step. This result complements the overall simulation findings by showing that the contribution of sample-assisted reconstruction is strongest when the observed part of an individual trajectory does not contain enough information to recover the structure within the missing regions.

As an sensitivity analysis, we also considered an RR-enhanced variant in which the originally observed and RR-reconstructed values were assigned equal unit weights, thereby ignoring differences in reconstruction uncertainty during the smoothing step. Its relative performance depended on the functional structure: unit weights generally yielded lower RMSE for the oscillatory Datasets~1 and~2, whereas the reliability weights were more beneficial for the smooth non-periodic Dataset~3; for the localized Dataset~4, the differences were generally small. Nevertheless, in most settings, the reduction in reconstruction error obtained by moving from a standalone to an RR-enhanced method was substantially larger than the difference between the two weighting schemes. Thus, the main gain appears to arise from the preliminary RR completion, while the choice of weights has a smaller and structure-dependent effect.

The simulation results also demonstrate that the choice of spline model should reflect the structure of the data. No single smoothing method was uniformly best across all four datasets. For example, MESM was selected for some of the simulated structures, whereas TS MESM performed particularly well when the trajectories contained a combination of trend and oscillatory behaviour. These differences support the use of structure-adapted models instead of relying on a single spline formulation for all types of functional data.

Spline basis complexity was another important factor. Reconstructions based on very small numbers of inner knots were often less accurate, especially for the more oscillatory datasets. Once a sufficiently flexible basis was available, however, reconstruction error often stabilized, as expected, and further increases in the number of knots produced only limited improvements. The appropriate basis complexity therefore depends on the functional structure. Smooth trajectories may require only a small number of inner knots, whereas trajectories with more rapid variation generally require a richer spline basis.

An additional objective of the simulation study was to investigate knot placement for non-equidistant observation grids. Quantile-based knots were introduced to place more basis functions in regions with a higher density of observation points. Nevertheless, they did not provide a systematic improvement over equally spaced knots. In fact, the globally best configuration for each of the four simulated datasets under the non-equidistant observation grid used equally spaced knots. This suggests that adapting knot locations directly to observation density is not necessarily beneficial for reconstruction. In penalized spline models, sufficiently flexible bases together with an appropriate roughness penalty may already provide enough flexibility to accommodate irregular observation grids. However, this conclusion is specific to the observation-grid structures considered here, and other forms of irregular sampling may lead to different results.

The ACC application provides a complementary example in which the known structure of the data plays a particularly important role. Since the trajectories contain a repeated daily activity pattern, the non-negative periodic MESM provides a natural representation of the data. In the semi-synthetic validation experiment, the periodic MESM produced the lowest and most stable reconstruction errors across a broad range of spline basis sizes. The RR-enhanced non-negative periodic MESM achieved the lowest median RMSE, but its improvement over the corresponding standalone periodic MESM was negligible. This indicates that the periodic model itself already uses a strong source of information: observations from other days of the same trajectory contribute to the estimation of a common 24-hour activity profile. As a result, the additional information supplied by RR has relatively little effect. In contrast, the TS MESM showed a more noticeable improvement from preliminary RR. Unlike the periodic MESM, the TS formulation allows the trend and seasonal modulation functions to vary over time, providing a more flexible representation in which the additional information supplied by RR may be more beneficial. More generally, the contribution of RR depends on how much of the relevant structure is already captured by the spline-based model.

The non-negativity constraints were also important in the ACC application. Unconstrained smoothers may produce negative fitted values in regions of low activity or inside missing intervals, although such values have no physical interpretation for ACC measurements. The constrained models avoid this problem and provide functional representations consistent with the range of the observed quantity. However, the constraints used in this work are sufficient conditions for non-negativity and may be more restrictive than necessary. In addition, some P-spline configurations with small numbers of inner knots did not yield feasible constrained solutions. This represents a practical limitation that should be considered when applying the constrained models.

Several further limitations should be noted. The simulation study considered four representative functional structures and two common observation-grid scenarios. Although these settings cover different types of smooth, oscillatory, and localized behaviour, they cannot represent all possible functional structures or irregular sampling designs. Moreover, the simulation results are based on a single realization of each functional dataset. Consequently, they do not capture the variability arising from repeated estimation of the mean and covariance structure used in ridge reconstruction. Assessing the stability of the results across independently generated functional samples remains an interesting direction for further investigation. The simulated missing blocks were also generated independently of the underlying curve values. More complex missingness mechanisms may affect reconstruction performance differently. In the ACC application, model comparison was based on a semi-synthetic validation sample of ten complete trajectories, while the accuracy of the reconstruction in naturally missing intervals cannot be assessed directly because the true values are unknown. Finally, the periodic ACC model assumes a common daily profile within each trajectory. This representation is useful for capturing the dominant daily cycle, but it does not explicitly model possible differences between individual days.

Future work could extend the proposed framework to other types of structured functional data. In particular, an interesting direction is its adaptation to compositional functional data, where positive functions are considered up to a multiplicative constant. Further extensions could consider other structural constraints or more complex functional settings, such as multivariate functional data or individually varying observation grids.

%%%%%%%%%%%%%%%%%%%%%%%%%%%%%%%%%%%%%%%%%%%%%%%%%%%%%%%%%%%%%%%

\section{Conclusion}
\label{sec:conclusion} 

%%%%%%%%%%%%%%%%%%%%%%%%%%%%%%%%%%%%%%%%%%%%%%%%%%%%%%%%%%%%%%%

This work proposed a two-stage framework for reconstructing partially observed functional trajectories by combining ridge reconstruction with spline-based smoothing. RR uses information from the whole functional sample to predict missing regions, while the subsequent spline model provides a smooth functional representation. Reconstruction uncertainty is incorporated through trajectory-specific reliability weights, allowing less reliable reconstructed values to have a smaller influence on the final fit.

The simulation study showed that the RR-enhanced approaches can provide an important improvement when the missing regions contain structure that is difficult to infer from the observed part of an individual trajectory. RR-enhanced methods achieved the lowest median RMSE in seven of the eight dataset-by-grid comparisons. At the same time, the results showed that the size of this improvement depends on the underlying functional structure and on the spline model used in the second stage.

The study also showed that spline basis complexity should be selected with respect to the structure of the trajectories. Quantile-based knot placement did not provide a systematic advantage for the non-equidistant observation grid considered here, and all globally best configurations in this setting used equally spaced knots. Thus, increasing the complexity of the knot-placement strategy does not necessarily lead to better reconstruction.

The ACC application demonstrated how structural information and practical constraints can be incorporated into the same framework. The non-negative periodic MESM provided accurate and stable reconstruction of the daily activity trajectories while respecting their non-negative range. In this case, preliminary RR provided only a very small additional improvement since the repeated daily structure already supplied strong information for reconstructing the missing regions.

Overall, the results suggest that the effective reconstruction of partially observed functional data benefits from combining information available across the functional sample with an appropriate representation of the structure of individual trajectories. The proposed framework provides a flexible way to combine these two sources of information while accounting for reconstruction uncertainty and application-specific constraints.

%%%%%%%%%%%%%%%%%%%%%%%%%%%%%%%%%%%%%%%%%%%%%%%%%%%%%%%%%%%%%%%

\backmatter

\bmhead{Abbreviations}

%%%%%%%%%%%%%%%%%%%%%%%%%%%%%%%%%%%%%%%%%%%%%%%%%%%%%%%%%%%%%%%

\begin{tabular}{@{}ll}
ACC     & Accelerometry \\
GCV     & Generalized cross-validation \\
MESM    & Mixed-effects smooth model \\
REML    & Restricted maximum likelihood \\
RMSE    & Root mean squared error \\
RR      & Ridge reconstruction \\
TS MESM & Trend--seasonality mixed-effects smooth model \\
\end{tabular}

\begin{appendices}

\section{Sensitivity to the number of inner knots under the equidistant observation-grid scenario}
\label{app:knot-sensitivity-equidistant}

This appendix provides the median RMSE results for Datasets~2--4 across the considered numbers of inner knots, complementing the results for Dataset~1 presented in the main text. For periodic MESM, unavailable knot configurations are indicated by a dash; see Section~\ref{sec:periodicMESM}.

\begin{table}[h]
\centering
\setlength{\tabcolsep}{4pt}
\caption{Median reconstruction RMSE for different numbers of equally spaced inner knots under the equidistant observation-grid scenario for Dataset 2.}
\label{tab:median-rmse-dataset-2}
\begin{tabular*}{\textwidth}{@{\extracolsep\fill}ccccccccc}
\toprule
Inner & \multicolumn{2}{@{}c@{}}{P-spline} & \multicolumn{2}{@{}c@{}}{MESM} & \multicolumn{2}{@{}c@{}}{TS MESM} & \multicolumn{2}{@{}c@{}}{Periodic MESM} \\
\cmidrule(lr){2-3}\cmidrule(lr){4-5}\cmidrule(lr){6-7}\cmidrule(lr){8-9}
knots & SA & RR & SA & RR & SA & RR & SA & RR \\
\midrule
1 & 0.3691 & 0.3162 & 0.3622 & 0.3244 & 0.2789 & 0.2177 & -- & -- \\
2 & 0.3819 & 0.3236 & 0.3748 & 0.3167 & 0.2922 & 0.2058 & -- & -- \\
3 & 0.4003 & 0.3116 & 0.3845 & 0.3133 & 0.2755 & 0.1961 & 0.5094 & 0.4499 \\
4 & 0.4266 & 0.3126 & 0.3898 & 0.3104 & 0.2627 & 0.1880 & -- & -- \\
5 & 0.4548 & 0.3241 & 0.3960 & 0.3145 & 0.2752 & 0.1878 & 0.5081 & 0.4505 \\
6 & 0.4692 & 0.3073 & 0.3974 & 0.3090 & 0.2687 & 0.1821 & 0.5068 & 0.4494 \\
7 & 0.4680 & 0.2831 & 0.4218 & 0.3067 & 0.2675 & 0.1820 & 0.5066 & 0.4486 \\
8 & 0.4119 & 0.2337 & 0.3960 & 0.2604 & 0.2693 & 0.1793 & 0.5064 & 0.4484 \\
9 & 0.4782 & 0.2624 & 0.4219 & 0.2928 & 0.2636 & 0.1717 & -- & -- \\
10 & 0.3278 & 0.1970 & 0.3400 & 0.2074 & 0.2768 & 0.1687 & 0.5061 & 0.4480 \\
11 & \textbf{0.2793} & 0.1885 & 0.2985 & 0.1923 & 0.2694 & 0.1622 & 0.5060 & 0.4479 \\
12 & 0.2867 & 0.1843 & \textbf{0.2726} & 0.1850 & 0.2611 & 0.1573 & 0.5059 & 0.4478 \\
13 & 0.2956 & 0.1812 & 0.2860 & 0.1823 & 0.2597 & 0.1519 & 0.5059 & 0.4478 \\
14 & 0.3018 & 0.1744 & 0.2784 & 0.1747 & 0.2607 & 0.1503 & -- & -- \\
15 & 0.3491 & 0.1819 & 0.2972 & 0.1834 & 0.2632 & 0.1521 & 0.5058 & 0.4478 \\
16 & 0.3605 & 0.1841 & 0.3024 & 0.1838 & 0.2606 & 0.1504 & 0.5057 & \textbf{0.4478} \\
17 & 0.3708 & 0.1785 & 0.3045 & 0.1788 & \textbf{0.2581} & \textbf{0.1496} & 0.5057 & 0.4478 \\
18 & 0.3445 & \textbf{0.1715} & 0.2940 & \textbf{0.1742} & 0.2585 & 0.1498 & \textbf{0.5057} & 0.4478 \\
\botrule
\end{tabular*}
\footnotetext{SA: standalone spline-based method; RR: RR-enhanced variant of the same method.}
\end{table}

\begin{table}[h]
\centering
\setlength{\tabcolsep}{4pt}
\caption{Median reconstruction RMSE for different numbers of equally spaced inner knots under the equidistant observation-grid scenario for Dataset 3.}
\label{tab:median-rmse-dataset-3}
\begin{tabular*}{\textwidth}{@{\extracolsep\fill}ccccccccc}
\toprule
Inner & \multicolumn{2}{@{}c@{}}{P-spline} & \multicolumn{2}{@{}c@{}}{MESM} & \multicolumn{2}{@{}c@{}}{TS MESM} & \multicolumn{2}{@{}c@{}}{Periodic MESM} \\
\cmidrule(lr){2-3}\cmidrule(lr){4-5}\cmidrule(lr){6-7}\cmidrule(lr){8-9}
knots & SA & RR & SA & RR & SA & RR & SA & RR \\
\midrule
1 & 0.2220 & 0.1920 & 0.2226 & 0.1957 & 0.1249 & 0.1203 & -- & -- \\
2 & 0.1829 & 0.1649 & 0.1873 & 0.1668 & 0.1207 & 0.1167 & -- & -- \\
3 & 0.1443 & 0.1378 & 0.1502 & 0.1389 & 0.1164 & 0.1153 & 0.2115 & 0.1910 \\
4 & 0.1319 & 0.1214 & 0.1336 & 0.1228 & \textbf{0.1149} & \textbf{0.1138} & 0.1807 & 0.1616 \\
5 & 0.1371 & 0.1257 & 0.1410 & 0.1269 & 0.1182 & 0.1145 & 0.1720 & 0.1499 \\
6 & \textbf{0.1151} & 0.1143 & \textbf{0.1145} & 0.1147 & 0.1163 & 0.1142 & 0.1268 & 0.1241 \\
7 & 0.1226 & 0.1171 & 0.1210 & 0.1168 & 0.1171 & 0.1147 & 0.1308 & 0.1228 \\
8 & 0.1170 & \textbf{0.1139} & 0.1165 & 0.1148 & 0.1163 & 0.1142 & 0.1264 & 0.1236 \\
9 & 0.1182 & 0.1144 & 0.1174 & 0.1156 & 0.1171 & 0.1147 & 0.1276 & 0.1228 \\
10 & 0.1186 & 0.1152 & 0.1166 & \textbf{0.1144} & 0.1162 & 0.1145 & 0.1268 & \textbf{0.1226} \\
11 & 0.1185 & 0.1157 & 0.1166 & 0.1148 & 0.1171 & 0.1156 & 0.1267 & 0.1237 \\
12 & 0.1188 & 0.1163 & 0.1169 & 0.1150 & 0.1171 & 0.1154 & 0.1252 & 0.1243 \\
13 & 0.1173 & 0.1156 & 0.1172 & 0.1155 & 0.1169 & 0.1156 & 0.1243 & 0.1237 \\
14 & 0.1186 & 0.1160 & 0.1172 & 0.1155 & 0.1182 & 0.1158 & 0.1253 & 0.1240 \\
15 & 0.1190 & 0.1177 & 0.1174 & 0.1156 & 0.1175 & 0.1163 & 0.1245 & 0.1241 \\
16 & 0.1192 & 0.1173 & 0.1174 & 0.1157 & 0.1181 & 0.1174 & \textbf{0.1242} & 0.1235 \\
17 & 0.1192 & 0.1164 & 0.1178 & 0.1155 & 0.1185 & 0.1162 & 0.1256 & 0.1231 \\
18 & 0.1193 & 0.1166 & 0.1172 & 0.1153 & 0.1188 & 0.1163 & 0.1248 & 0.1230 \\
\botrule
\end{tabular*}
\footnotetext{SA: standalone spline-based method; RR: RR-enhanced variant of the same method.}
\end{table}

\begin{table}[h]
\centering
\setlength{\tabcolsep}{4pt}
\caption{Median reconstruction RMSE for different numbers of equally spaced inner knots under the equidistant observation-grid scenario for Dataset 4.}
\label{tab:median-rmse-dataset-4}
\begin{tabular*}{\textwidth}{@{\extracolsep\fill}ccccccccc}
\toprule
Inner & \multicolumn{2}{@{}c@{}}{P-spline} & \multicolumn{2}{@{}c@{}}{MESM} & \multicolumn{2}{@{}c@{}}{TS MESM} & \multicolumn{2}{@{}c@{}}{Periodic MESM} \\
\cmidrule(lr){2-3}\cmidrule(lr){4-5}\cmidrule(lr){6-7}\cmidrule(lr){8-9}
knots & SA & RR & SA & RR & SA & RR & SA & RR \\
\midrule
1 & 0.3751 & 0.3253 & 0.3746 & 0.3257 & 0.2326 & 0.1936 & -- & -- \\
2 & 0.4623 & 0.3574 & 0.4530 & 0.3534 & 0.2106 & 0.1870 & -- & -- \\
3 & 0.2627 & 0.2250 & 0.2576 & 0.2241 & 0.1962 & 0.1800 & 0.2738 & 0.2480 \\
4 & 0.3248 & 0.2605 & 0.3131 & 0.2597 & 0.1873 & 0.1764 & 0.3249 & 0.2863 \\
5 & 0.2055 & 0.1840 & 0.2029 & 0.1848 & 0.1800 & \textbf{0.1731} & 0.2163 & 0.2042 \\
6 & 0.2291 & 0.1978 & 0.2235 & 0.1993 & 0.1836 & 0.1752 & 0.2297 & 0.2083 \\
7 & \textbf{0.1792} & \textbf{0.1731} & 0.1780 & \textbf{0.1727} & 0.1791 & 0.1741 & 0.1840 & 0.1772 \\
8 & 0.1938 & 0.1791 & 0.1907 & 0.1784 & 0.1821 & 0.1743 & 0.1960 & 0.1846 \\
9 & 0.1818 & 0.1747 & \textbf{0.1779} & 0.1745 & 0.1796 & 0.1763 & 0.1844 & \textbf{0.1760} \\
10 & 0.1838 & 0.1763 & 0.1798 & 0.1749 & \textbf{0.1787} & 0.1748 & 0.1835 & 0.1795 \\
11 & 0.1817 & 0.1746 & 0.1799 & 0.1745 & 0.1810 & 0.1754 & 0.1842 & 0.1780 \\
12 & 0.1810 & 0.1744 & 0.1793 & 0.1738 & 0.1803 & 0.1765 & 0.1834 & 0.1790 \\
13 & 0.1845 & 0.1766 & 0.1816 & 0.1758 & 0.1812 & 0.1757 & 0.1840 & 0.1812 \\
14 & 0.1816 & 0.1741 & 0.1803 & 0.1746 & 0.1836 & 0.1777 & \textbf{0.1826} & 0.1790 \\
15 & 0.1843 & 0.1769 & 0.1799 & 0.1756 & 0.1836 & 0.1770 & 0.1832 & 0.1798 \\
16 & 0.1818 & 0.1770 & 0.1800 & 0.1759 & 0.1838 & 0.1785 & 0.1842 & 0.1801 \\
17 & 0.1837 & 0.1762 & 0.1799 & 0.1771 & 0.1851 & 0.1789 & 0.1832 & 0.1795 \\
18 & 0.1829 & 0.1778 & 0.1801 & 0.1767 & 0.1870 & 0.1786 & 0.1844 & 0.1801 \\
\botrule
\end{tabular*}
\footnotetext{SA: standalone spline-based method; RR: RR-enhanced variant of the same method.}
\end{table}

\section{Sensitivity to the number and placement of inner knots under the non-equidistant observation-grid scenario}
\label{app:knot-sensitivity-nonequidistant}

This appendix provides the median RMSE results for Datasets~2--4 across the considered numbers of inner knots and for both equally spaced and quantile-based knot sequences under the non-equidistant observation-grid scenario. These results complement the corresponding results for Dataset~1 presented in the main text. For periodic MESM, unavailable knot configurations are indicated by a dash; see Section~\ref{sec:periodicMESM}.

\begin{table}[h]
\centering
\setlength{\tabcolsep}{4pt}
\caption{Median reconstruction RMSE for different numbers and placements of inner knots under the non-equidistant observation-grid scenario for Dataset 2.}
\label{tab:median-rmse-nonequidistant-dataset-2}
\begin{tabular*}{\textwidth}{@{\extracolsep\fill}clcccccccc}
\toprule
Inner & Knot & \multicolumn{2}{@{}c@{}}{P-spline} & \multicolumn{2}{@{}c@{}}{MESM} & \multicolumn{2}{@{}c@{}}{TS MESM} & \multicolumn{2}{@{}c@{}}{Periodic MESM} \\
\cmidrule(lr){3-4}\cmidrule(lr){5-6}\cmidrule(lr){7-8}\cmidrule(lr){9-10}
knots & placement & SA & RR & SA & RR & SA & RR & SA & RR \\
\midrule
1 & Equidistant & 0.3530 & 0.3105 & 0.3460 & 0.3101 & 0.2776 & 0.2040 & -- & -- \\
1 & Quantile & 0.3527 & 0.3111 & 0.3429 & 0.3092 & 0.2733 & 0.2053 & -- & -- \\
2 & Equidistant & 0.3484 & 0.2871 & 0.3488 & 0.2920 & 0.2795 & 0.1970 & -- & -- \\
2 & Quantile & 0.3424 & 0.2853 & 0.3404 & 0.2925 & 0.2819 & 0.2032 & -- & -- \\
3 & Equidistant & 0.3360 & 0.2791 & 0.3440 & 0.2932 & 0.2683 & 0.1880 & \textbf{0.5151} & \textbf{0.4704} \\
3 & Quantile & 0.3392 & 0.2817 & 0.3440 & 0.2944 & 0.2704 & 0.1905 & 0.5175 & 0.4830 \\
4 & Equidistant & 0.3584 & 0.2772 & 0.3500 & 0.2791 & 0.2616 & 0.1805 & -- & -- \\
4 & Quantile & 0.3743 & 0.2848 & 0.3476 & 0.2840 & 0.2630 & 0.1874 & 0.5261 & 0.4750 \\
5 & Equidistant & 0.3975 & 0.2835 & 0.3510 & 0.2842 & 0.2645 & 0.1801 & 0.5321 & 0.4794 \\
5 & Quantile & 0.3870 & 0.2751 & 0.3459 & 0.2808 & 0.2676 & 0.1796 & 0.5328 & 0.4788 \\
6 & Equidistant & 0.4111 & 0.2716 & 0.3469 & 0.2701 & 0.2560 & 0.1775 & 0.5332 & 0.4781 \\
6 & Quantile & 0.3329 & 0.2301 & 0.3354 & 0.2470 & 0.2664 & 0.1769 & 0.5256 & 0.4768 \\
7 & Equidistant & 0.3752 & 0.2432 & 0.3396 & 0.2595 & 0.2594 & 0.1775 & 0.5321 & 0.4803 \\
7 & Quantile & 0.3432 & 0.2265 & 0.3451 & 0.2555 & 0.2557 & 0.1767 & 0.5367 & 0.4805 \\
8 & Equidistant & 0.3094 & 0.2025 & 0.3316 & 0.2171 & 0.2690 & 0.1768 & 0.5324 & 0.4804 \\
8 & Quantile & 0.4337 & 0.2436 & 0.3491 & 0.2684 & 0.2640 & 0.1764 & 0.5322 & 0.4907 \\
9 & Equidistant & 0.4503 & 0.2245 & 0.3641 & 0.2578 & 0.2669 & 0.1662 & -- & -- \\
9 & Quantile & 0.3398 & 0.2166 & 0.3206 & 0.2313 & 0.2673 & 0.1699 & 0.5300 & 0.4806 \\
10 & Equidistant & 0.2909 & 0.1854 & 0.2997 & 0.1917 & 0.2707 & 0.1657 & 0.5372 & 0.4790 \\
10 & Quantile & \textbf{0.2501} & 0.1827 & 0.2890 & 0.1890 & 0.2627 & 0.1659 & 0.5412 & 0.4821 \\
11 & Equidistant & 0.3151 & 0.1914 & 0.3068 & 0.1914 & 0.2666 & 0.1614 & 0.5369 & 0.4783 \\
11 & Quantile & 0.3601 & 0.1933 & 0.3082 & 0.1948 & 0.2670 & 0.1649 & 0.5393 & 0.4774 \\
12 & Equidistant & 0.2854 & 0.1809 & 0.2820 & 0.1813 & 0.2632 & 0.1595 & 0.5368 & 0.4781 \\
12 & Quantile & 0.2802 & 0.1809 & \textbf{0.2558} & 0.1796 & 0.2604 & 0.1604 & 0.5408 & 0.4772 \\
13 & Equidistant & 0.3051 & 0.1795 & 0.2788 & 0.1800 & 0.2597 & 0.1575 & 0.5367 & 0.4779 \\
13 & Quantile & 0.3213 & 0.1862 & 0.2933 & 0.1886 & 0.2674 & 0.1631 & 0.5389 & 0.4840 \\
14 & Equidistant & 0.3124 & 0.1698 & 0.2592 & 0.1711 & 0.2538 & 0.1574 & -- & -- \\
14 & Quantile & 0.3068 & 0.1800 & 0.2766 & 0.1826 & 0.2559 & 0.1585 & 0.5384 & 0.4783 \\
15 & Equidistant & 0.3802 & 0.1767 & 0.2733 & 0.1768 & 0.2508 & 0.1568 & 0.5367 & 0.4775 \\
15 & Quantile & 0.3268 & 0.1843 & 0.2809 & 0.1882 & 0.2543 & 0.1599 & 0.5416 & 0.4800 \\
16 & Equidistant & 0.3715 & 0.1773 & 0.2669 & 0.1762 & 0.2538 & 0.1564 & 0.5366 & 0.4772 \\
16 & Quantile & 0.3244 & 0.1803 & 0.2653 & 0.1812 & 0.2520 & 0.1586 & 0.5384 & 0.4783 \\
17 & Equidistant & 0.3981 & 0.1736 & 0.2764 & 0.1754 & 0.2558 & \textbf{0.1557} & 0.5367 & 0.4769 \\
17 & Quantile & 0.4035 & 0.1886 & 0.2886 & 0.1898 & \textbf{0.2495} & 0.1597 & 0.5411 & 0.4792 \\
18 & Equidistant & 0.3247 & \textbf{0.1643} & 0.2616 & \textbf{0.1655} & 0.2543 & 0.1559 & 0.5365 & 0.4766 \\
18 & Quantile & 0.3354 & 0.1722 & 0.2626 & 0.1734 & 0.2499 & 0.1561 & 0.5412 & 0.4784 \\
\botrule
\end{tabular*}
\footnotetext{SA: standalone spline-based method; RR: RR-enhanced variant of the same method.}
\end{table}

\begin{table}[h]
\centering
\setlength{\tabcolsep}{4pt}
\caption{Median reconstruction RMSE for different numbers and placements of inner knots under the non-equidistant observation-grid scenario for Dataset 3.}
\label{tab:median-rmse-nonequidistant-dataset-3}
\begin{tabular*}{\textwidth}{@{\extracolsep\fill}clcccccccc}
\toprule
Inner & Knot & \multicolumn{2}{@{}c@{}}{P-spline} & \multicolumn{2}{@{}c@{}}{MESM} & \multicolumn{2}{@{}c@{}}{TS MESM} & \multicolumn{2}{@{}c@{}}{Periodic MESM} \\
\cmidrule(lr){3-4}\cmidrule(lr){5-6}\cmidrule(lr){7-8}\cmidrule(lr){9-10}
knots & placement & SA & RR & SA & RR & SA & RR & SA & RR \\
\midrule
1 & Equidistant & 0.1925 & 0.1635 & 0.1902 & 0.1652 & 0.1215 & 0.1161 & -- & -- \\
1 & Quantile & 0.1881 & 0.1629 & 0.1856 & 0.1653 & 0.1201 & 0.1166 & -- & -- \\
2 & Equidistant & 0.1653 & 0.1465 & 0.1623 & 0.1465 & 0.1141 & 0.1140 & -- & -- \\
2 & Quantile & 0.1659 & 0.1444 & 0.1609 & 0.1451 & 0.1185 & 0.1156 & -- & -- \\
3 & Equidistant & 0.1296 & 0.1210 & 0.1301 & 0.1213 & \textbf{0.1094} & 0.1151 & 0.1942 & 0.1741 \\
3 & Quantile & 0.1357 & 0.1256 & 0.1380 & 0.1266 & 0.1117 & 0.1153 & 0.1910 & 0.1806 \\
4 & Equidistant & 0.1280 & 0.1194 & 0.1276 & 0.1198 & 0.1105 & \textbf{0.1134} & 0.1774 & 0.1599 \\
4 & Quantile & 0.1455 & 0.1305 & 0.1475 & 0.1336 & 0.1140 & 0.1162 & 0.1762 & 0.1595 \\
5 & Equidistant & 0.1259 & 0.1190 & 0.1251 & 0.1201 & 0.1123 & 0.1151 & 0.1569 & 0.1431 \\
5 & Quantile & 0.1262 & 0.1207 & 0.1235 & 0.1208 & 0.1112 & 0.1153 & 0.1564 & 0.1370 \\
6 & Equidistant & \textbf{0.1111} & \textbf{0.1131} & 0.1111 & \textbf{0.1131} & 0.1100 & 0.1155 & 0.1239 & 0.1222 \\
6 & Quantile & 0.1181 & 0.1184 & 0.1187 & 0.1180 & 0.1107 & 0.1159 & 0.1338 & 0.1260 \\
7 & Equidistant & 0.1133 & 0.1161 & 0.1129 & 0.1163 & 0.1123 & 0.1163 & 0.1275 & 0.1232 \\
7 & Quantile & 0.1196 & 0.1182 & 0.1185 & 0.1184 & 0.1108 & 0.1154 & 0.1327 & 0.1254 \\
8 & Equidistant & 0.1119 & 0.1138 & 0.1115 & 0.1149 & 0.1114 & 0.1155 & 0.1276 & 0.1235 \\
8 & Quantile & 0.1156 & 0.1154 & 0.1126 & 0.1149 & 0.1120 & 0.1157 & 0.1231 & 0.1201 \\
9 & Equidistant & 0.1151 & 0.1159 & 0.1114 & 0.1157 & 0.1116 & 0.1164 & 0.1250 & 0.1228 \\
9 & Quantile & 0.1200 & 0.1193 & 0.1154 & 0.1175 & 0.1121 & 0.1163 & 0.1271 & 0.1230 \\
10 & Equidistant & 0.1146 & 0.1164 & 0.1118 & 0.1163 & 0.1127 & 0.1170 & 0.1237 & 0.1217 \\
10 & Quantile & 0.1126 & 0.1176 & 0.1109 & 0.1168 & 0.1111 & 0.1158 & 0.1213 & 0.1196 \\
11 & Equidistant & 0.1136 & 0.1172 & 0.1117 & 0.1158 & 0.1123 & 0.1161 & 0.1221 & 0.1209 \\
11 & Quantile & 0.1190 & 0.1164 & 0.1145 & 0.1171 & 0.1118 & 0.1164 & 0.1254 & 0.1211 \\
12 & Equidistant & 0.1140 & 0.1176 & 0.1123 & 0.1162 & 0.1134 & 0.1167 & 0.1216 & 0.1206 \\
12 & Quantile & 0.1133 & 0.1173 & 0.1110 & 0.1165 & 0.1113 & 0.1161 & 0.1191 & 0.1193 \\
13 & Equidistant & 0.1144 & 0.1178 & 0.1126 & 0.1166 & 0.1139 & 0.1169 & 0.1212 & 0.1198 \\
13 & Quantile & 0.1159 & 0.1172 & 0.1135 & 0.1171 & 0.1113 & 0.1166 & 0.1224 & \textbf{0.1191} \\
14 & Equidistant & 0.1137 & 0.1172 & 0.1127 & 0.1163 & 0.1127 & 0.1171 & 0.1225 & 0.1199 \\
14 & Quantile & 0.1148 & 0.1169 & \textbf{0.1103} & 0.1167 & 0.1110 & 0.1169 & \textbf{0.1184} & 0.1193 \\
15 & Equidistant & 0.1142 & 0.1178 & 0.1126 & 0.1171 & 0.1124 & 0.1172 & 0.1209 & 0.1199 \\
15 & Quantile & 0.1164 & 0.1187 & 0.1125 & 0.1166 & 0.1125 & 0.1174 & 0.1214 & 0.1193 \\
16 & Equidistant & 0.1145 & 0.1176 & 0.1124 & 0.1169 & 0.1124 & 0.1169 & 0.1211 & 0.1198 \\
16 & Quantile & 0.1149 & 0.1172 & 0.1107 & 0.1161 & 0.1110 & 0.1168 & 0.1191 & 0.1194 \\
17 & Equidistant & 0.1143 & 0.1178 & 0.1129 & 0.1170 & 0.1116 & 0.1170 & 0.1207 & 0.1199 \\
17 & Quantile & 0.1159 & 0.1178 & 0.1116 & 0.1170 & 0.1126 & 0.1174 & 0.1214 & 0.1195 \\
18 & Equidistant & 0.1143 & 0.1181 & 0.1127 & 0.1176 & 0.1112 & 0.1174 & 0.1199 & 0.1196 \\
18 & Quantile & 0.1133 & 0.1177 & 0.1113 & 0.1166 & 0.1118 & 0.1175 & 0.1208 & 0.1196 \\
\botrule
\end{tabular*}
\footnotetext{SA: standalone spline-based method; RR: RR-enhanced variant of the same method.}
\end{table}

\begin{table}[h]
\centering
\setlength{\tabcolsep}{4pt}
\caption{Median reconstruction RMSE for different numbers and placements of inner knots under the non-equidistant observation-grid scenario for Dataset 4.}
\label{tab:median-rmse-nonequidistant-dataset-4}
\begin{tabular*}{\textwidth}{@{\extracolsep\fill}clcccccccc}
\toprule
Inner & Knot & \multicolumn{2}{@{}c@{}}{P-spline} & \multicolumn{2}{@{}c@{}}{MESM} & \multicolumn{2}{@{}c@{}}{TS MESM} & \multicolumn{2}{@{}c@{}}{Periodic MESM} \\
\cmidrule(lr){3-4}\cmidrule(lr){5-6}\cmidrule(lr){7-8}\cmidrule(lr){9-10}
knots & placement & SA & RR & SA & RR & SA & RR & SA & RR \\
\midrule
1 & Equidistant & 0.3768 & 0.3291 & 0.3682 & 0.3278 & 0.2236 & 0.1886 & -- & -- \\
1 & Quantile & 0.3710 & 0.3285 & 0.3664 & 0.3258 & 0.2259 & 0.1932 & -- & -- \\
2 & Equidistant & 0.4461 & 0.3565 & 0.4392 & 0.3563 & 0.2092 & 0.1871 & -- & -- \\
2 & Quantile & 0.4556 & 0.3627 & 0.4478 & 0.3611 & 0.2166 & 0.1929 & -- & -- \\
3 & Equidistant & 0.2354 & 0.2122 & 0.2340 & 0.2123 & 0.1972 & 0.1801 & 0.2624 & 0.2506 \\
3 & Quantile & 0.2676 & 0.2343 & 0.2652 & 0.2366 & 0.2024 & 0.1847 & 0.2903 & 0.2692 \\
4 & Equidistant & 0.3023 & 0.2407 & 0.2949 & 0.2375 & 0.1956 & 0.1792 & 0.3125 & 0.2789 \\
4 & Quantile & 0.3752 & 0.2901 & 0.3576 & 0.2911 & 0.2095 & 0.1845 & 0.3757 & 0.3225 \\
5 & Equidistant & 0.1995 & 0.1832 & 0.1955 & 0.1840 & 0.1852 & 0.1769 & 0.2094 & 0.1974 \\
5 & Quantile & 0.2162 & 0.1932 & 0.2072 & 0.1941 & 0.1952 & 0.1794 & 0.2165 & 0.2029 \\
6 & Equidistant & 0.2206 & 0.1955 & 0.2108 & 0.1935 & 0.1922 & 0.1772 & 0.2139 & 0.1976 \\
6 & Quantile & 0.2715 & 0.2225 & 0.2501 & 0.2191 & 0.1935 & 0.1781 & 0.2502 & 0.2269 \\
7 & Equidistant & \textbf{0.1854} & 0.1772 & 0.1880 & 0.1752 & 0.1867 & 0.1750 & 0.1880 & 0.1783 \\
7 & Quantile & 0.2042 & 0.1867 & 0.1969 & 0.1868 & 0.1906 & 0.1782 & 0.2007 & 0.1884 \\
8 & Equidistant & 0.2001 & 0.1812 & 0.1939 & 0.1794 & 0.1867 & 0.1757 & 0.1988 & 0.1829 \\
8 & Quantile & 0.2277 & 0.2002 & 0.2208 & 0.2027 & 0.1909 & 0.1792 & 0.2200 & 0.2048 \\
9 & Equidistant & 0.1857 & \textbf{0.1756} & 0.1869 & 0.1762 & 0.1868 & \textbf{0.1738} & 0.1893 & 0.1782 \\
9 & Quantile & 0.2010 & 0.1810 & 0.1936 & 0.1812 & 0.1867 & 0.1788 & 0.1934 & 0.1823 \\
10 & Equidistant & 0.1899 & 0.1767 & 0.1868 & 0.1767 & 0.1866 & 0.1759 & 0.1901 & 0.1794 \\
10 & Quantile & 0.2147 & 0.1852 & 0.2043 & 0.1855 & 0.1936 & 0.1785 & 0.2049 & 0.1867 \\
11 & Equidistant & 0.1908 & 0.1762 & 0.1862 & 0.1746 & \textbf{0.1849} & 0.1761 & 0.1877 & 0.1774 \\
11 & Quantile & 0.1942 & 0.1783 & 0.1894 & 0.1792 & 0.1875 & 0.1784 & 0.1928 & 0.1842 \\
12 & Equidistant & 0.1907 & 0.1797 & 0.1871 & 0.1755 & 0.1857 & 0.1754 & \textbf{0.1849} & 0.1795 \\
12 & Quantile & 0.2069 & 0.1817 & 0.1972 & 0.1814 & 0.1893 & 0.1780 & 0.2019 & 0.1835 \\
13 & Equidistant & 0.1892 & 0.1770 & 0.1875 & 0.1746 & 0.1865 & 0.1749 & 0.1882 & 0.1780 \\
13 & Quantile & 0.1921 & 0.1787 & 0.1868 & 0.1780 & 0.1888 & 0.1761 & 0.1887 & 0.1789 \\
14 & Equidistant & 0.1913 & 0.1764 & 0.1861 & \textbf{0.1742} & 0.1871 & 0.1746 & 0.1865 & 0.1778 \\
14 & Quantile & 0.1966 & 0.1794 & 0.1943 & 0.1788 & 0.1881 & 0.1784 & 0.1980 & 0.1807 \\
15 & Equidistant & 0.1913 & 0.1769 & 0.1857 & 0.1744 & 0.1861 & 0.1759 & 0.1870 & 0.1772 \\
15 & Quantile & 0.1927 & 0.1790 & 0.1876 & 0.1774 & 0.1877 & 0.1762 & 0.1891 & 0.1789 \\
16 & Equidistant & 0.1907 & 0.1778 & 0.1860 & 0.1747 & 0.1875 & 0.1762 & 0.1871 & 0.1771 \\
16 & Quantile & 0.1972 & 0.1790 & 0.1915 & 0.1786 & 0.1926 & 0.1771 & 0.1929 & 0.1808 \\
17 & Equidistant & 0.1905 & 0.1787 & 0.1860 & 0.1746 & 0.1858 & 0.1770 & 0.1864 & \textbf{0.1766} \\
17 & Quantile & 0.1941 & 0.1787 & 0.1858 & 0.1778 & 0.1892 & 0.1770 & 0.1891 & 0.1785 \\
18 & Equidistant & 0.1903 & 0.1785 & \textbf{0.1857} & 0.1750 & 0.1869 & 0.1773 & 0.1868 & 0.1773 \\
18 & Quantile & 0.1950 & 0.1782 & 0.1859 & 0.1766 & 0.1892 & 0.1769 & 0.1870 & 0.1795 \\
\botrule
\end{tabular*}
\footnotetext{SA: standalone spline-based method; RR: RR-enhanced variant of the same method.}
\end{table}

\section{Variability of curve-specific reconstruction errors}
\label{app:rmse-variability}

\begin{figure}[p]
\centering
\includegraphics[width=\textwidth]
{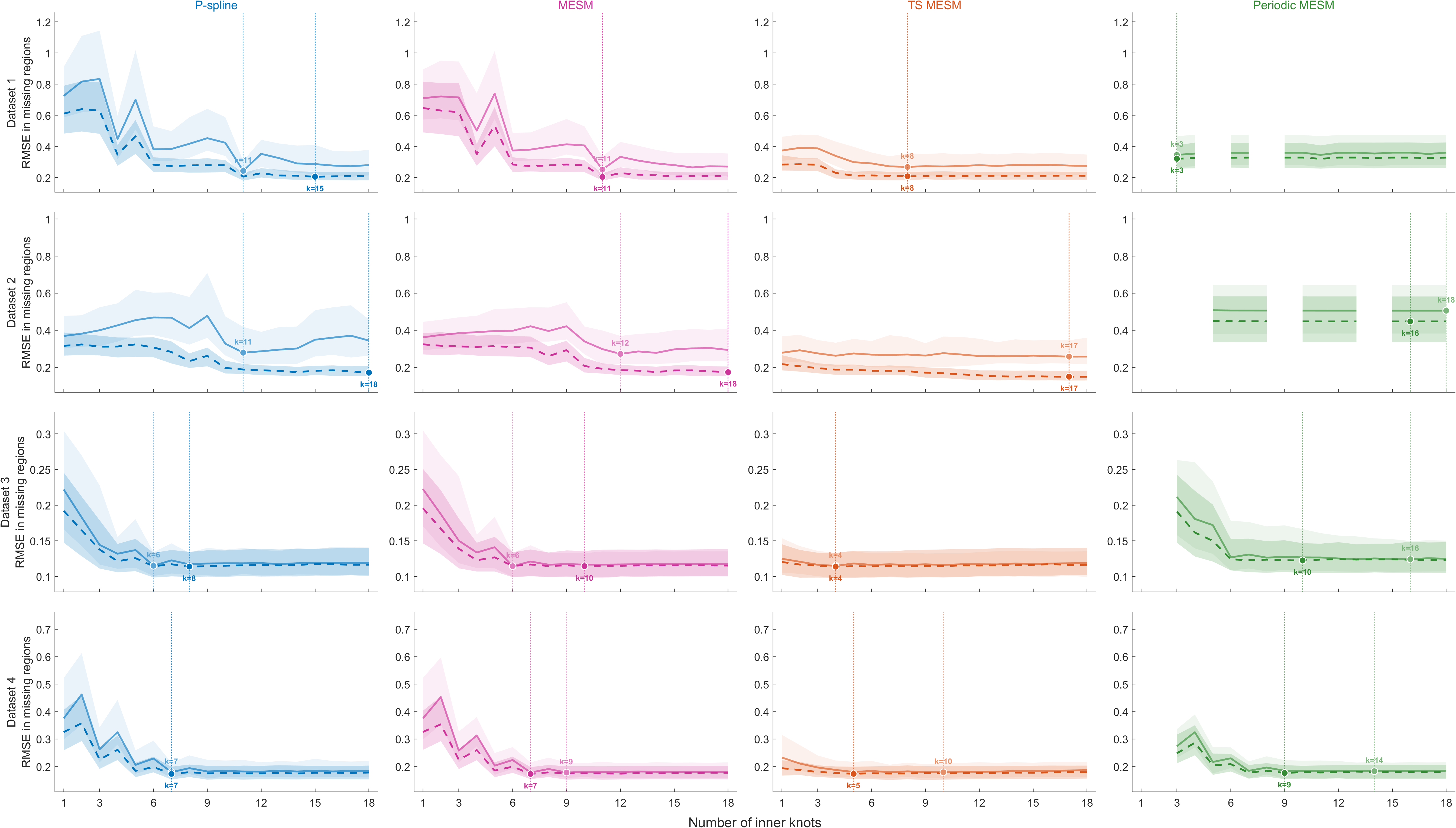}
\caption{Median reconstruction RMSE and interquartile ranges across the
affected trajectories for the equidistant observation grid with equally
spaced knots.}
\label{fig:rmse-variability-equidistant}
\end{figure}

\begin{figure}[p]
\centering
\includegraphics[width=\textwidth]
{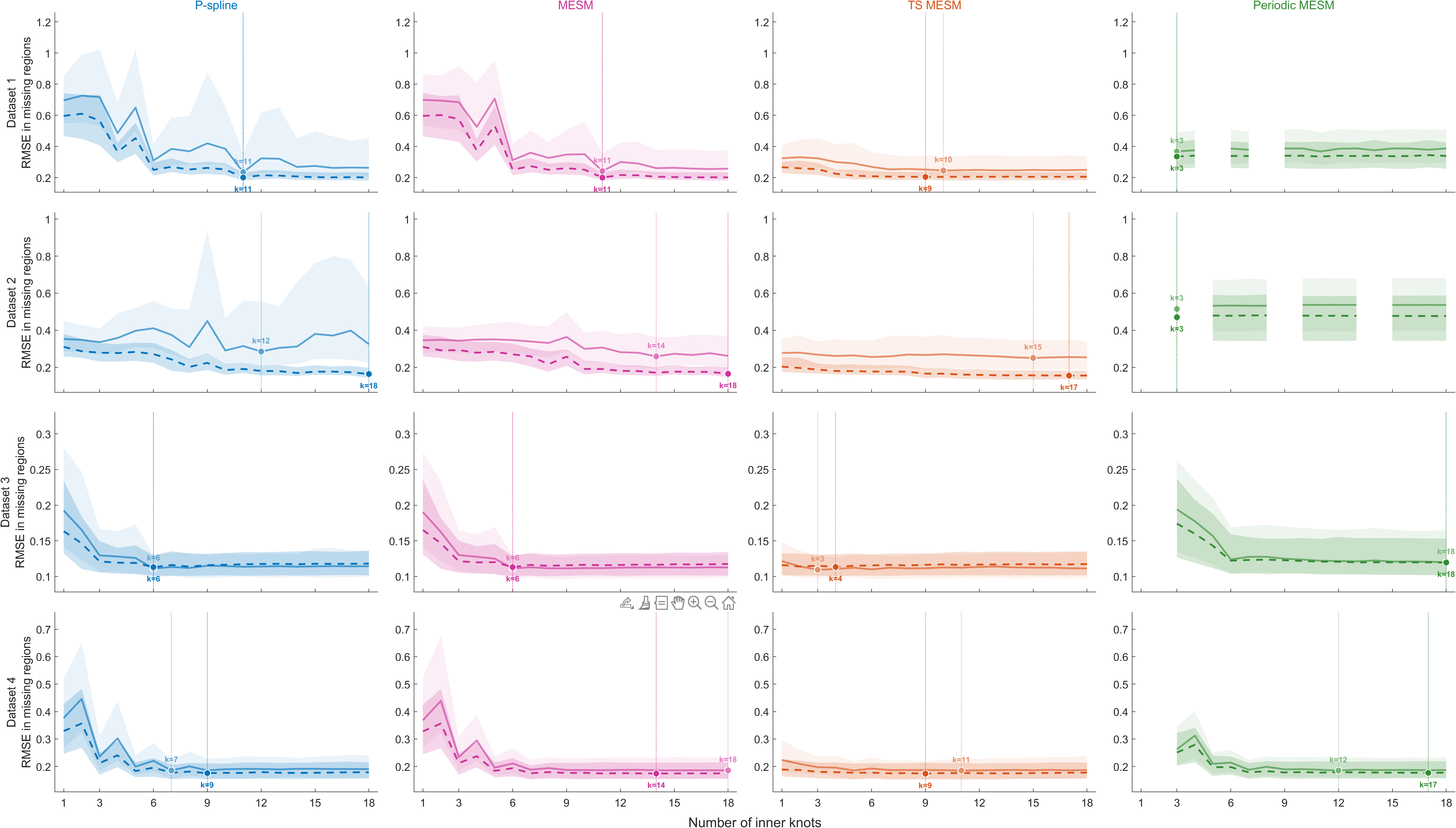}
\caption{Median reconstruction RMSE and interquartile ranges across the
affected trajectories for the non-equidistant observation grid with equally
spaced knots.}
\label{fig:rmse-variability-nonequidistant-equidistant}
\end{figure}

\begin{figure}[p]
\centering
\includegraphics[width=\textwidth]
{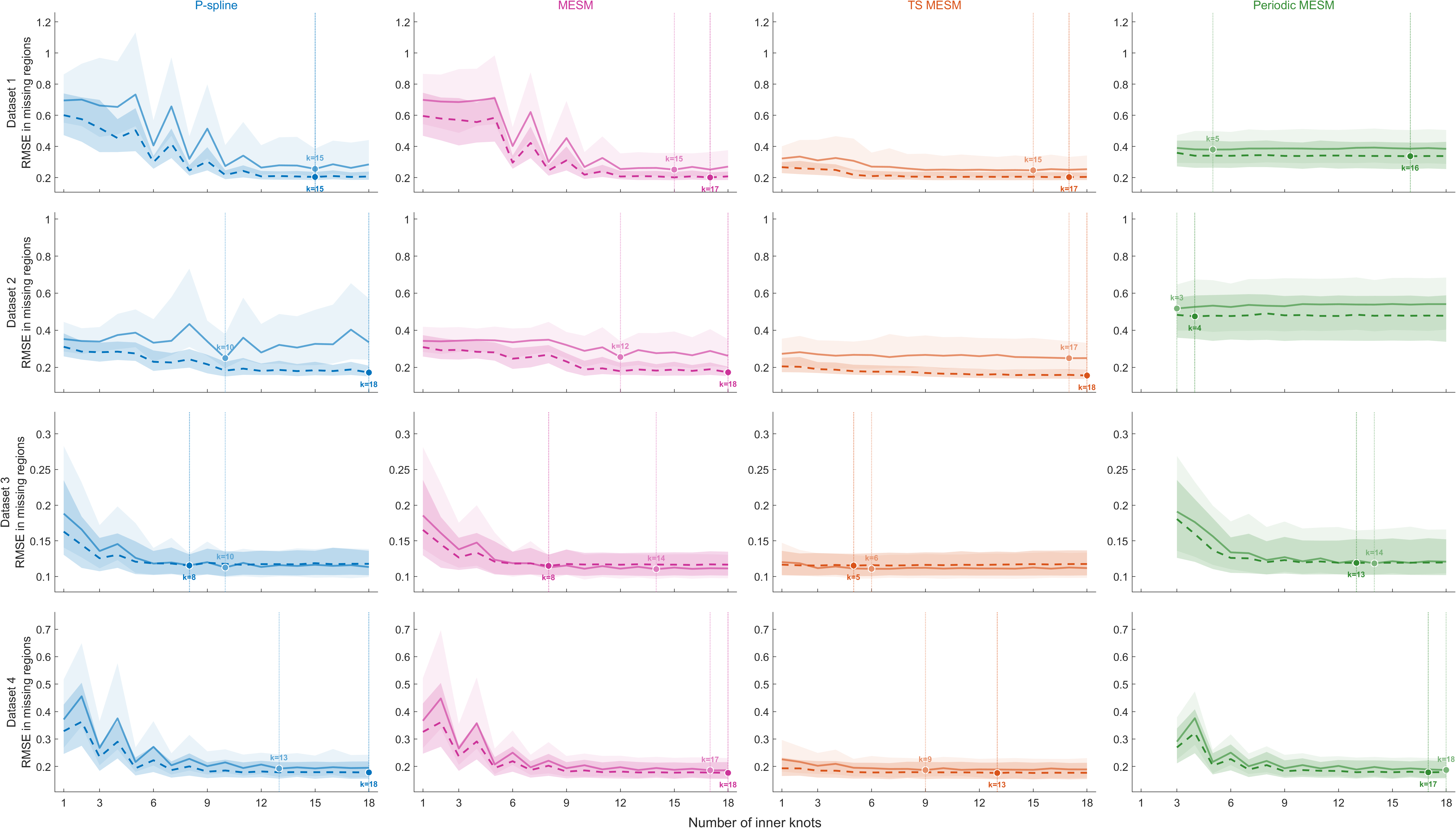}
\caption{Median reconstruction RMSE and interquartile ranges across the
affected trajectories for the non-equidistant observation grid with
quantile-based knots.}
\label{fig:rmse-variability-nonequidistant-quantile}
\end{figure}

Figures~\ref{fig:rmse-variability-equidistant}--\ref{fig:rmse-variability-nonequidistant-quantile}
complement the median RMSE tables by showing the interquartile range of the
curve-specific reconstruction errors across the affected trajectories.
Solid curves represent the standalone methods and dashed curves the
RR-enhanced variants using reliability weights. The shaded regions represent
the interquartile ranges. The points and vertical dotted lines identify the
number of inner knots yielding the lowest median RMSE for the corresponding
method and variant. The vertical-axis limits are determined from the medians
and interquartile ranges so that the typical variability remains visible;
the rare extreme errors discussed in the main text are therefore not displayed
individually.

\section{Spline basis complexity selection for the ACC data}
\label{app:real-data-knot-selection}

This appendix reports the median RMSE values obtained on the semi-synthetic ACC validation sample for the considered numbers of equally spaced inner knots. The results correspond to the non-negative standalone and RR-enhanced spline-based reconstruction methods discussed in Section~\ref{sec:acc-spline-complexity}. For periodic MESM, unavailable knot configurations are indicated by a dash; see Section~\ref{sec:periodicMESM}.

\begin{table}[h]
\centering
\setlength{\tabcolsep}{4pt}
\caption{Median reconstruction RMSE of the nonnegative smoothing methods in artificially generated gaps for the ten real-data validation curves.}
\label{tab:median-rmse-real-data-inner-knots}
\begin{tabular*}{\textwidth}{@{\extracolsep\fill}ccccccccc}
\toprule
Inner & \multicolumn{2}{@{}c@{}}{P-spline} & \multicolumn{2}{@{}c@{}}{MESM} & \multicolumn{2}{@{}c@{}}{TS MESM} & \multicolumn{2}{@{}c@{}}{Periodic MESM} \\
\cmidrule(lr){2-3}\cmidrule(lr){4-5}\cmidrule(lr){6-7}\cmidrule(lr){8-9}
knots & SA & RR & SA & RR & SA & RR & SA & RR \\
\midrule
\hline
1 & 87.6132 & 87.3237 & 75.8963 & 75.9375 & 76.2252 & 74.9021 & -- & -- \\
2 & 82.6242 & 73.6117 & \textbf{73.3777} & 73.3102 & 78.8896 & 73.8331 & 68.3984 & 68.3878 \\
3 & 85.6454 & 87.4497 & 74.7116 & 74.3099 & 75.8636 & 71.9376 & 68.0884 & 68.0937 \\
4 & 84.4586 & 83.9865 & 75.2858 & 74.6496 & 76.6276 & 71.8864 & 68.0663 & 68.0572 \\
5 & 104.9123 & 85.6182 & 75.6802 & 74.9265 & 76.7410 & 71.9794 & 68.0860 & 68.0798 \\
6 & 101.3039 & 74.7059 & 75.3466 & 74.5509 & \textbf{74.7403} & \textbf{70.9017} & 68.8027 & 68.7443 \\
7 & 90.8394 & 90.8395 & 75.6217 & 74.6363 & 76.8426 & 73.2058 & 68.0774 & 68.0721 \\
8 & 90.8336 & 90.8357 & 75.9489 & 74.8469 & 75.3500 & 72.9467 & 68.0576 & 68.0629 \\
9 & 91.3788 & 77.9303 & 76.5811 & 74.9181 & 75.6545 & 71.7909 & 68.0402 & 68.0370 \\
10 & 91.0146 & 76.8280 & 75.7960 & 74.1238 & 76.4839 & 73.3670 & 68.0606 & 68.0563 \\
11 & 81.8923 & 77.4759 & 77.7461 & 76.5134 & 76.0924 & 73.3451 & 68.0497 & 68.0457 \\
12 & 81.8903 & 78.0534 & 76.1561 & 76.9478 & 76.3354 & 73.3302 & 68.0338 & 68.0376 \\
13 & 80.0825 & 77.6321 & 78.0814 & 77.0383 & 75.7256 & 73.0642 & 68.5071 & 68.4382 \\
14 & \textbf{77.2600} & 72.1709 & 77.7140 & 74.0244 & 75.5411 & 73.3311 & 68.0606 & 68.0525 \\
15 & 78.7609 & 76.1007 & 76.6103 & 76.0462 & 75.6595 & 73.4745 & 68.0378 & 68.0297 \\
16 & 80.3187 & 70.7385 & 78.5028 & \textbf{72.7403} & 75.6997 & 73.0396 & 68.0178 & 68.0084 \\
17 & 82.1700 & 75.6778 & 78.2159 & 75.5013 & 75.6624 & 73.0665 & 68.0814 & 68.0696 \\
18 & 82.0386 & 73.2520 & 77.7753 & 74.8864 & 75.6923 & 73.4020 & 68.0427 & 68.0377 \\
19 & 78.2917 & 74.9950 & 76.6248 & 74.7125 & 75.3779 & 73.4097 & 68.0208 & 68.0125 \\
20 & 89.3343 & 72.1345 & 80.3080 & 74.9507 & 75.3270 & 73.3609 & 68.2144 & 68.1990 \\
21 & 81.7900 & 75.3631 & 77.4865 & 75.1494 & 75.3989 & 73.2545 & 68.0571 & 68.0465 \\
22 & 90.8128 & 72.3703 & 77.6472 & 75.5307 & 75.4854 & 73.5698 & 68.0387 & 68.0326 \\
23 & 89.1289 & 74.5698 & 77.2987 & 74.6120 & 75.3910 & 73.5100 & 68.0341 & 68.0255 \\
24 & 84.6674 & 75.7605 & 78.2267 & 74.8786 & 75.1814 & 73.2251 & 68.0505 & 68.0437 \\
25 & 85.4207 & 72.3232 & 77.9407 & 74.8322 & 75.2179 & 73.2462 & 68.0530 & 68.0428 \\
26 & 88.0907 & 71.5319 & 77.9503 & 75.1280 & 75.3399 & 73.3243 & 68.0739 & 68.0667 \\
27 & 94.6070 & 71.3900 & 78.0339 & 75.4252 & 75.3078 & 73.4032 & 68.0917 & 68.0797 \\
28 & 81.9425 & 72.0775 & 78.1046 & 75.0436 & 75.0986 & 73.3031 & 68.0143 & 68.0025 \\
29 & 91.6736 & 70.7519 & 78.6135 & 75.2075 & 75.1327 & 73.2226 & 68.0236 & 68.0152 \\
30 & 85.4520 & 71.7928 & 78.1412 & 75.0849 & 75.1462 & 73.5197 & 68.0396 & 68.0349 \\
31 & 84.5252 & 70.2494 & 78.1993 & 74.7354 & 75.1397 & 73.4688 & 67.9997 & 67.9872 \\
32 & 83.8819 & 71.3553 & 78.7520 & 74.9879 & 75.1030 & 73.4212 & 67.9912 & 67.9804 \\
33 & 84.8169 & 70.4829 & 78.1376 & 74.6745 & 75.1105 & 73.3798 & \textbf{67.9832} & \textbf{67.9738} \\
34 & 98.1929 & 70.8082 & 79.7242 & 74.9395 & 75.0955 & 73.4282 & 68.1365 & 68.1266 \\
35 & 84.2613 & 70.3700 & 78.1481 & 74.8335 & 75.0775 & 73.4358 & 68.0579 & 68.0486 \\
36 & 105.9067 & 70.5081 & 79.2168 & 74.7367 & 74.9892 & 73.2604 & 68.0332 & 68.0250 \\
37 & 107.4541 & 70.4439 & 78.5863 & 74.7629 & 75.0661 & 73.2759 & 68.0370 & 68.0331 \\
38 & 98.4166 & 70.3066 & 78.6823 & 74.6330 & 75.0507 & 73.3920 & 68.0287 & 68.0181 \\
39 & 99.3334 & 70.4965 & 78.9725 & 74.8164 & 74.9741 & 73.3884 & 68.0251 & 68.0134 \\
40 & 105.0583 & 70.1256 & 78.6133 & 74.4100 & 74.9260 & 73.3644 & 68.0357 & 68.0267 \\
41 & 102.5970 & 70.2232 & 79.0293 & 74.6232 & 74.9546 & 73.3380 & 68.0709 & 68.0705 \\
42 & 105.7614 & 70.3955 & 78.8541 & 74.7367 & 75.0277 & 73.4854 & 68.0335 & 68.0246 \\
43 & 116.2009 & 70.2658 & 78.9094 & 74.5366 & 74.9856 & 73.4702 & 68.0259 & 68.0166 \\
44 & 106.7600 & 70.2001 & 79.2801 & 74.6059 & 74.8828 & 73.3943 & 68.0247 & 68.0164 \\
45 & 106.6273 & 70.3247 & 78.9232 & 74.4682 & 74.8997 & 73.4560 & 68.0226 & 68.0127 \\
46 & 118.3277 & 70.3034 & 78.8377 & 74.6032 & 74.9296 & 73.3590 & 68.0201 & 68.0091 \\
47 & 98.0256 & 70.4489 & 79.4997 & 74.6292 & 74.9464 & 73.3602 & 68.0215 & 68.0126 \\
48 & 104.0672 & \textbf{69.9138} & 78.7877 & 74.3505 & 74.8686 & 73.3558 & 68.0506 & 68.0467 \\
49 & 120.6878 & 70.1380 & 79.5147 & 74.4847 & 74.9100 & 73.3592 & 68.0352 & 68.0272 \\
50 & 99.7845 & 70.3448 & 78.8574 & 74.5220 & 74.8935 & 73.4191 & 68.0303 & 68.0213 \\
51 & 117.3460 & 69.9699 & 79.4653 & 74.4061 & 74.8963 & 73.3556 & 68.0186 & 68.0076 \\
52 & 110.0659 & 70.1793 & 79.4130 & 74.4121 & 74.8703 & 73.4494 & 68.0210 & 68.0107 \\
53 & 126.6142 & 70.1475 & 79.2802 & 74.4214 & 74.8774 & 73.4365 & 68.0283 & 68.0169 \\
54 & 84.9515 & 70.0699 & 79.5833 & 74.4146 & 74.8686 & 73.4506 & 68.0436 & 68.0303 \\
55 & 118.2678 & 70.2181 & 79.1873 & 74.4427 & 74.8005 & 73.5237 & 68.0225 & 68.0192 \\
56 & 104.4785 & 70.0636 & 79.6372 & 74.3477 & 74.8197 & 73.3969 & 68.0242 & 68.0182 \\
57 & 132.1870 & 70.3610 & 79.6093 & 74.4404 & 74.8659 & 73.3718 & 68.0251 & 68.0180 \\
58 & 126.8174 & 70.1995 & 79.4034 & 74.3970 & 74.8421 & 73.3551 & 68.0167 & 68.0068 \\
\botrule
\end{tabular*}
\footnotetext{SA: standalone spline-based method; RR: RR-enhanced variant of the same method.}
\end{table}

\end{appendices}

\clearpage

\bibliography{sn-bibliography}

\end{document}